\documentclass[preprint,nopreprintline,11pt,authoryear,a4paper]{elsarticle}
\usepackage[a4paper,margin=2cm]{geometry}

\usepackage{amsmath}
\usepackage{amssymb}
\usepackage{float}
\usepackage{placeins}
\usepackage{graphicx}
\usepackage{booktabs}
\usepackage{array}
\usepackage{caption}
\usepackage[colorlinks=true,linkcolor=blue,citecolor=blue,urlcolor=blue]{hyperref}
\usepackage{lineno}
\usepackage{xcolor}
\usepackage{soul}
\newif\iftracked \ifdefined\cleanbuild\trackedfalse\else\trackedtrue\fi

\newcounter{para}[section]

\newcommand{\ithead}[1]{\par\medskip\noindent\textit{#1}\par\nopagebreak\smallskip}
\makeatletter
\renewcommand\section{\@startsection{section}{1}{\z@}{18\p@ \@plus 4\p@ \@minus 2\p@}{8\p@}{\normalfont\large\bfseries}}
\renewcommand\subsection{\@startsection{subsection}{2}{\z@}{12\p@ \@plus 4\p@ \@minus 2\p@}{6\p@}{\normalfont\bfseries}}
\renewcommand\subsubsection{\@startsection{subsubsection}{3}{\z@}{10\p@ \@plus 2\p@}{4\p@}{\normalfont\bfseries}}
\makeatother
\newif\ifshowfigs\showfigstrue
\makeatletter
\def\fs@base#1.png\@nil{#1}
\newcommand{\figmaxh}{0.85}

\makeatother

\begin{document}

\begin{frontmatter}

\title{TerraMoisture: satellite foundation-model embeddings reveal global root-zone soil moisture dynamics across space and time}

\author[itc]{Prajwal Khanal}
\author[itc]{Yijian Zeng}
\author[planet]{Joost Beckers}
\author[itc]{Jiangtao Cai}
\author[itc]{Zhongbo Su}
\affiliation[itc]{organization={Faculty of Geo-Information Science and Earth Observation (ITC), University of Twente},
            city={Enschede},
            country={The Netherlands}}
\affiliation[planet]{organization={Planet Labs},
            city={Haarlem},
            country={The Netherlands}}

\begin{abstract}
 Root-zone soil moisture regulates the exchange of water, energy and carbon between land and atmosphere. Machine-learning models are increasingly trained on in-situ observations with meteorology, maps of soil, elevation and land cover, and satellite-derived indices to estimate soil moisture. Geospatial foundation-model embeddings, learned representations of multimodal satellite imagery, offer an alternative to those maps and satellite-derived indices, but whether they carry spatial and temporal information on root-zone soil moisture is unknown. We hypothesize that per-acquisition Sentinel-1 and Sentinel-2 embeddings from TerraMind describe spatial and temporal land-surface variation useful for estimating soil moisture. Here, we present TerraMoisture, a transformer trained on 2016--2022 global in-situ observations to estimate daily soil moisture at 300\,m resolution at 0--10, 10--30 and 30--100\,cm, combining these embeddings with ERA5-Land meteorology and static and vegetation predictors. At new stations, in new years (2023--2025) and in both, the median unbiased root-mean-square error (ubRMSE) was between 0.043 and 0.049\,m$^3$\,m$^{-3}$ across depths. Bias was smaller than ERA5-Land, and at 0--10\,cm ubRMSE was lower than SMAP and GSSM and similar to SoMo.ml. Input-exchange experiments and Shapley values showed that the embeddings had the largest share, 32--34\,\%, of the contribution of five predictor groups, and carried both spatial information, overlapping with the soil, elevation and land-cover maps, and temporal information, correlated with soil moisture anomalies and registering near-surface wetting after heavy precipitation. Per-acquisition embeddings thus open an avenue for estimating soil moisture across space and time, and could be extended to land-surface fluxes such as evapotranspiration.
\end{abstract}


\end{frontmatter}

\section{Introduction}\label{sec:intro}

 Soil moisture is an Essential Climate Variable \citep{gcos2022ecv} that controls the partitioning of precipitation and net radiation at the land surface and thereby couples the water, energy and carbon cycles \citep{seneviratne2010review}. Evapotranspiration depends mainly on root-zone soil moisture, the water in the soil layer from which plants take up water. When root-zone soil moisture declines, transpiration decreases, a larger share of net radiation heats the air as sensible heat, and photosynthesis and soil respiration slow down. These land--atmosphere feedbacks amplify and prolong heatwaves and droughts, particularly in transitional regions between dry and wet climates \citep{seneviratne2010review,miralles2014megaheatwaves}. Estimates of root-zone soil moisture are therefore needed for drought monitoring, agricultural water management and weather prediction \citep{babaeian2019review}.

Despite its importance, long-term in-situ soil moisture observations remain sparse \citep{dorigo2021ismn}. Land-surface models provide continuous  estimates, but these are uncertain because of differences in the processes represented, land-surface parameters and meteorological forcing \citep{munozsabater2021era5land}. Satellite remote sensing offers spatially extensive observations that relate to soil moisture either directly or indirectly. Microwave sensors respond directly to the soil dielectric constant, which depends on water content, but sense only the upper few centimetres of the soil. Passive L-band radiometers such as SMAP retrieve soil moisture at 9--36\,km, whereas C-band synthetic aperture radar such as Sentinel-1~(S1) resolves tens of metres but is sensitive to vegetation and surface roughness \citep{das2019smap,bauer2019s1}.  Further, optical sensors relate to soil moisture indirectly through soil and vegetation condition, as wet soils are darker in the shortwave infrared wavelength and water stress reduces canopy greenness. In addition, thermal sensors observe land surface temperature, which is inversely related to soil moisture through evaporative cooling \citep{sandholt2002tvdi,carlson2007triangle}.

Machine-learning models trained on in-situ observations are increasingly used to estimate soil moisture, as they learn the relation between predictors and soil moisture from data without an explicit process description \citep{o2021somo,zhang2023glass,han2023gssm}.  These models use meteorological variables, static maps of land cover, elevation and soil properties and, in some cases, satellite observations as predictors. When satellite observations are used, they are typically hand-engineered variables selected from prior knowledge of land-surface processes, such as optical spectral indices, radar backscatter ratios and land-surface temperature.

Geospatial foundation-model embeddings offer a potential alternative to such hand-crafted satellite variables for estimating soil moisture and other land-surface variables. Embeddings are feature vectors produced by deep neural networks pretrained, without a specific target task, on large archives of unlabelled satellite imagery, often combining optical, radar and thermal observations, elevation data and text descriptions \citep{szwarcman2024prithvi,brown2025alphaearth,jakubik2025terramind}. Because many of these models are pretrained to reconstruct masked parts of the input, their embeddings are expected to encode vegetation, soil, terrain and land-use information across modalities and spatial scales. The same embeddings can therefore serve many downstream tasks, such as land-cover mapping and the estimation of crop yield and above-ground biomass \citep{marsocci2024pangaea,fang2026alphaearth,sialelli2026agb}.

For dynamic land-surface variables such as soil moisture, embeddings have rarely been tested. The most direct test to date, using optical Prithvi embeddings at 113 European surface stations, found only marginal improvements over hand-crafted features \citep{kontogiorgakis2026sm}. That study used a random forest with S1 backscatter, ERA5-Land meteorology and patch-averaged embeddings of the Sentinel-2 (S2) scene closest to each measurement date to estimate soil moisture at 5\,cm depth. A single optical scene, however, describes the land surface on one date only, whereas soil moisture depends on persistent site properties and on antecedent wetting and drying. We therefore hypothesise that time series of S1 and S2 embeddings capture both spatial and temporal information on the land surface (Figure~\ref{fig:s_embed_txson}), and test whether they carry information on soil moisture in space, in time and at depth.

Here, we combine time series of TerraMind embeddings of S1 and S2, together with static embeddings of elevation and land cover, with ERA5-Land meteorology, soil properties, solar-induced chlorophyll fluorescence and terrestrial water storage in a transformer model, TerraMoisture, that estimates daily root-zone soil moisture at 0--10, 10--30 and 30--100\,cm. A transformer is used because it processes high-dimensional embeddings from several modalities as tokens in irregular time series of varying length. The model is trained on in-situ observations from International Soil Moisture Network (ISMN) stations and eddy-covariance flux stations of AmeriFlux and the Integrated Carbon Observation System (ICOS) worldwide, and evaluated at stations not used for training (spatial hold-out, OOS), in years not used for training (temporal hold-out, OOT), and at both (spatio-temporal hold-out, OOST). To understand how the model constructs its estimates, we use input-exchange experiments and Shapley values. Specifically, we address three research questions:

\begin{itemize}
\item[RQ1:] How accurately does the model estimate daily soil moisture at 0--10, 10--30 and 30--100\,cm under spatial and temporal hold-out, and how does this accuracy compare with that of existing soil moisture products?
\item[RQ2:] Which predictors control the soil moisture estimates, and how do their contributions change with depth?
\item[RQ3:] Do time series of S1 and S2 embeddings carry spatial and temporal information on soil moisture?
\end{itemize}

\section{Data and methods}\label{sec:methods}

\subsection{In-situ soil moisture}\label{sec:insitu}

\subsubsection{Data sources}\label{sec:insitu_sources}

In-situ volumetric soil moisture (m$^3$\,m$^{-3}$) was obtained from ISMN (\citealp{dorigo2021ismn}) and supplemented with eddy-covariance stations of ICOS and AmeriFlux, where soil moisture is measured alongside surface fluxes. ISMN data were retrieved from the ISMN portal (\url{https://ismn.earth}) for all stations with records between 2014 and 2025 (2,393 stations in 65 networks, accessed 8 February 2026). The data comprise sub-daily time series, sensor installation depths and quality flags. From the ICOS Carbon Portal (\url{https://data.icos-cp.eu/portal/}), we downloaded the half-hourly FLUXNET-format Ecosystem products of the 2025 release and of the Warm Winter 2020 release (\url{https://doi.org/10.18160/2G60-ZHAK}). The Warm Winter 2020 release was used only for periods not covered by the 2025 release. For AmeriFlux, we downloaded the half-hourly FLUXNET FULLSET product (\url{https://ameriflux.lbl.gov}). Sensor depths at the flux stations were obtained from the station variable metadata, and stations without a reported depth were excluded. 

\subsubsection{Quality control}\label{sec:insitu_qc}

All processing steps are summarised in Figure~\ref{fig:s_processing}. ISMN observations flagged as good (G) or dubious (D01--D10) were kept, whereas those flagged as outside the plausible range (C) or missing (M) were discarded \citep{dorigo2013qc}. Flags D01--D03 mark days with sub-zero soil or air temperature, when the soil may be frozen. We kept these days, because removing them would leave long gaps every winter at cold-climate stations. For the flux stations, only measured half-hourly values (QC = 0) were used, thereby excluding gap-filled data, and soil moisture was converted from percent to m$^3$\,m$^{-3}$. The screened data were subsequently aggregated to daily means. For ISMN, replicate sensors at the same depth were averaged prior to aggregation, and daily means were computed only when at least six valid hourly values were available. For the flux stations, daily means were computed per sensor from a minimum of 12 valid half-hourly values. Each sensor was then assigned to one of three layers according to its lower installation depth $d$: 0--10\,cm ($0 < d \le 10$\,cm), 10--30\,cm ($10 < d \le 30$\,cm) and 30--100\,cm ($30 < d \le 100$\,cm). Sensors deeper than 100\,cm were excluded. Layer values were computed as the unweighted mean of the daily values of all sensors within the layer.

For each station, we identified the longest period without gaps exceeding seven days, using the 0--10\,cm layer for ISMN and the shallowest available layer for the flux stations, and restricted all layers to this period. Deeper layers were kept only if they covered at least 95\% of the days within the period. Stations were kept only if this period contained at least 1,095 days (three years) of data in the 2014--2025 record. After quality control, all records were restricted to 2016--2025 to match the availability of S1 and S2 imagery. Quality control left 886 stations, 838 from 31 ISMN networks, 36 from ICOS and 12 from AmeriFlux.

\subsubsection{Training and test sets}\label{sec:splits}

\begin{figure}[!htbp]\centering
\includegraphics[width=\linewidth,height=\figmaxh\textheight,keepaspectratio]{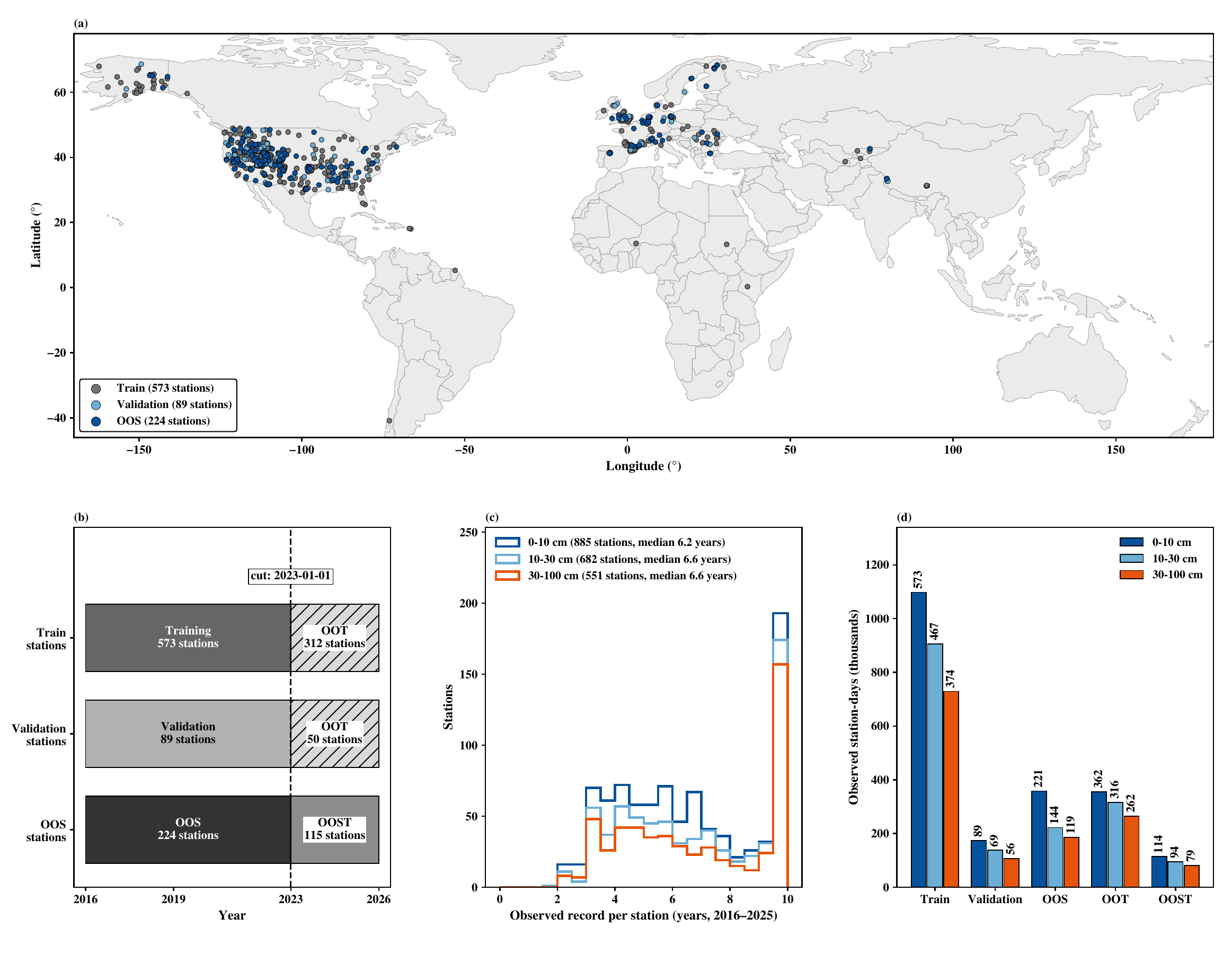}
\caption{In-situ soil moisture stations and evaluation design.\label{fig:data} Panel (a) shows the locations of the stations
in the training, validation and OOS sets. Panel (b) shows the split in time at 1 January 2023. After the cut, the training
and validation stations form OOT and the OOS stations form OOST, and the numbers give the stations in each block. Panel (c)
shows the observed record length per station within 2016--2025 in years, counting only measured days, for the 0--10, 10--30
and 30--100\,cm layers. Panel (d) shows the observed station-days per set and layer, and the numbers above the bars give the
number of stations with observations in each layer. Fewer stations are shown at 0--10\,cm than in (b), because some OOS
stations have no 0--10\,cm sensor or no observations before 2023.}\end{figure}

Of the 886 stations, 59 share a 2.24\,km TerraMind tile with one or more other stations. These stations were assigned to OOS to assess whether the model resolves soil moisture differences within a tile. To avoid spatial leakage, the remaining stations were grouped by proximity ($<$\,3\,km), and each group was assigned as a whole to training, validation or OOS, at random and stratified by climate and land cover. This gave a final split of 573 training, 89 validation and 224 OOS stations (Figure~\ref{fig:data}a). The model was trained on the 2016--2022 records of the training stations, and 2023--2025 was withheld for testing. This gave three test sets, OOS (2016--2022, 224 stations), OOT (training and validation stations in 2023--2025, 362 stations) and OOST (OOS stations in 2023--2025, 115 stations) (Figure~\ref{fig:data}b). OOT and OOST were restricted to stations with at least 365 observed days in 2023--2025.

\subsection{Predictors}\label{sec:predictors}

Table~\ref{tab:inputs} lists all predictors with their spatial and temporal resolution, temporal
coverage and the data source from which they were obtained.

\subsubsection{Geospatial foundation model embeddings}\label{sec:gfm}

Satellite imagery, elevation and land cover were encoded with TerraMind \citep{jakubik2025terramind},
a multimodal geospatial foundation model developed by IBM Research and ESA. TerraMind was pretrained
on TerraMesh \citep{blumenstiel2025terramesh}, a global dataset of more than nine million
spatio-temporally aligned samples (264\,$\times$\,264 pixels at 10\,m) of S1 backscatter (GRD
and RTC), S2 reflectance (L1C, L2A and RGB), elevation, land use/land cover, NDVI, geographic
coordinates and text captions \citep{jakubik2025terramind}. Of these modalities, we used only S1 RTC, S2 L2A,
elevation and land cover. TerraMind was pretrained with a cross-modal masked-modelling objective, in
which masked tokens of each sample are reconstructed from a random subset of the unmasked tokens of all modalities.
The resulting embeddings are therefore task-agnostic and are expected to capture surface properties
shared across modalities. We used the TerraMind 1.0 base encoder, whose pretrained weights were
obtained from the Hugging Face repository
(\url{https://huggingface.co/ibm-esa-geospatial/TerraMind-1.0-base}) and loaded with the TerraTorch
Python library \citep{gomes2025terratorch}. The encoder was used as a frozen feature extractor, so its
weights were not updated during training of the soil-moisture model.

For each station, tiles of 224\,$\times$\,224 pixels at 10\,m (2.24\,$\times$\,2.24\,km) centred on
the station were downloaded. To match the data distribution seen during pretraining, all inputs were
preprocessed following TerraMesh \citep{blumenstiel2025terramesh}. S1 RTC backscatter (VV and VH) was obtained from the Microsoft Planetary Computer
(MPC; \url{https://planetarycomputer.microsoft.com}), converted from linear units to decibels and clipped to
[$-50$, 10]\,dB. Ascending and descending passes were treated as separate time series. S2 L2A
surface reflectance was obtained from MPC for scenes with less than 75\,\% cloud cover,
and bands B01--B12 (excluding B10) were bilinearly resampled to 10\,m. Each S2 tile was
classified per pixel into land, water, snow/ice, thin cloud, thick cloud and cloud shadow with SEnSeIv2
\citep{francis2024sensei}. 
Since ESA introduced a +1000\,DN offset with processing baseline 04.00 in January 2022, this
offset was added to earlier scenes to make all scenes radiometrically consistent.
The Copernicus GLO-30 digital elevation model was obtained from the Copernicus Data Space Ecosystem
via openEO (\url{https://dataspace.copernicus.eu}) and bilinearly resampled from 30 to 10\,m. Land
cover was taken from the  Esri annual 10\,m land use/land cover maps (MPC), with its classes mapped to the ten TerraMind classes, using for each
station the map of the last year of its record (at most 2024). Each modality was standardised per band
with the means and standard deviations used in TerraMind pretraining, so that every input had the
distribution the encoder was trained on. In tiles with less than 1\,\% missing pixels,
missing values were filled from the nearest valid pixel. Tiles with more missing pixels were not
filled, and the affected patch embeddings were excluded from the model input (Section~\ref{sec:model}).

TerraMind partitions each tile into 14\,$\times$\,14 non-overlapping patches of 16\,$\times$\,16
pixels (160\,$\times$\,160\,m) and embeds each patch as a 768-dimensional token. Multi-head
self-attention in the 12 transformer layers relates each token to all others in the tile, so the final
layer embedding represents each patch in the context of the surrounding 2.24\,km. In this study, each
modality was encoded separately, and the 196 final-layer embeddings were extracted for every S1
and S2 acquisition, and once per station for elevation and land cover.

\subsubsection{Additional predictors}\label{sec:other_predictors}

Meteorological forcing, solar-induced chlorophyll fluorescence (SIF), terrestrial water storage anomalies (TWSA) and
soil properties were provided to the soil moisture model directly.

\ithead{a. Meteorological forcing}
Hourly ERA5-Land reanalysis at 0.1$^\circ$ \citep{munozsabater2021era5land}
was extracted from Google Earth Engine (\url{https://earthengine.google.com}) for the grid cell
containing each station. For coastal stations located in an ERA5-Land ocean cell, which contains no data, the mean of
all land cells within 25\,km was used instead. The hourly data were aggregated to 18 daily predictors: the daily mean,
minimum and maximum of 2\,m air temperature, 2\,m dewpoint temperature, 10\,m zonal and meridional
wind and surface pressure, and the daily totals of precipitation and of downward shortwave and
longwave radiation. Land-surface variables of ERA5-Land, such as soil moisture, soil temperature
and evaporation, were not used, so that the model did not rely on modelled land-surface states.

\ithead{b. Solar-induced chlorophyll fluorescence}
Daily TROPOMI SIF at 743--758\,nm
\citep{guanter2021troposif} was obtained from the ESA Sentinel-5P PAL data portal
(\url{https://data-portal.s5p-pal.com}). Only cloud-free Level-2B retrievals were used, and all
retrievals within 5\,km of a station were averaged. TROPOMI SIF is available from 30 April 2018. For target
days without SIF retrievals in the input window, including all days in 2016 and 2017, the SIF input
was left empty and masked.

\ithead{c. Terrestrial water storage anomalies}
Monthly TWSA (liquid-water
equivalent) from the GRACE and GRACE-FO JPL RL06 CRI mascon solution at 0.5$^\circ$
\citep{watkins2015mascons} were obtained from Google Earth Engine. Each monthly value was assigned to
the middle of its month. Months without data, including the gap between the GRACE
and GRACE-FO missions from July 2017 to May 2018, were left empty and masked.

\ithead{d. Soil properties}
Clay, sand and silt content, organic carbon content and density, bulk
density and pH at 0--30, 30--60 and 60--100\,cm depth (seven properties at three depths, 30\,m
resolution, 2020--2022 composite) were obtained from OpenLandMap-soildb
\citep{hengl2026openlandmap} for a
2.22\,$\times$\,2.22\,km window (74\,$\times$\,74 pixels of 30\,m) centred on each station. Because
the soil properties entered the model as tokens averaged around the station (Section~\ref{sec:model}),
the window did not need to match the 2.24\,km tile.

\begin{table}[!htbp]
\centering
\caption{Model inputs with their spatial and temporal resolution, period and source. The spatial
resolution is that of the product. All image inputs were resampled to a 10\,m grid over a
2.24\,km tile.}
\label{tab:inputs}
\footnotesize\setlength{\tabcolsep}{3pt}
\begin{tabular}{@{}>{\raggedright\arraybackslash}p{1.9cm}>{\raggedright\arraybackslash}p{3.5cm}>{\raggedright\arraybackslash}p{1.7cm}>{\raggedright\arraybackslash}p{1.7cm}>{\raggedright\arraybackslash}p{1.5cm}>{\raggedright\arraybackslash}p{2.4cm}@{}}
\toprule
Input & Variables & Spatial res. & Temporal res. & Period & Source (access) \\
\midrule
\multicolumn{6}{@{}l}{\textit{Encoded with TerraMind}}\\
S1 RTC & VV, VH backscatter (dB); ascending and descending & 10\,m & 6--12 days & 2016--2025 & ESA Copernicus (MPC) \\
S2 L2A & 12 surface-reflectance bands; SEnSeIv2 cloud mask & 10--60\,m & 5 days & 2016--2025 & ESA Copernicus (MPC) \\
Copernicus DEM & Elevation & 30\,m & Static & -- & ESA Copernicus (CDSE openEO) \\
Esri land cover & 10 land-cover classes & 10\,m & Annual & 2017--2024 & Esri, Impact Observatory (MPC) \\
\midrule
\multicolumn{6}{@{}l}{\textit{Direct predictors}}\\
ERA5-Land & 18 daily variables: temperature, dewpoint, wind, pressure (mean, min, max); precipitation, shortwave and longwave radiation (sums) & 0.1$^\circ$ & Hourly (daily aggregates) & 2015--2025 & ECMWF (Google Earth Engine) \\
TROPOMI SIF & SIF at 743--758\,nm & 3.5\,$\times$\,5.5\,km & Daily (cloud-free) & 2018--2025 & ESA S5P-PAL \\
GRACE, GRACE-FO & TWSA & 0.5$^\circ$ & Monthly & 2015--2025 & NASA JPL (Google Earth Engine) \\
OpenLand\-Map soildb & Clay, sand, silt, organic carbon (content, density), bulk density, pH at 3 depths & 30\,m & Static & 2020--2022 & OpenGeoHub \\
\bottomrule
\end{tabular}
\end{table}

\subsection{\texorpdfstring{Soil-moisture model}{Soil-moisture model}}\label{sec:model}

\subsubsection{Model overview}\label{sec:model_overview}

\begin{figure}[!htbp]\centering
\includegraphics[width=\linewidth,height=\figmaxh\textheight,keepaspectratio]{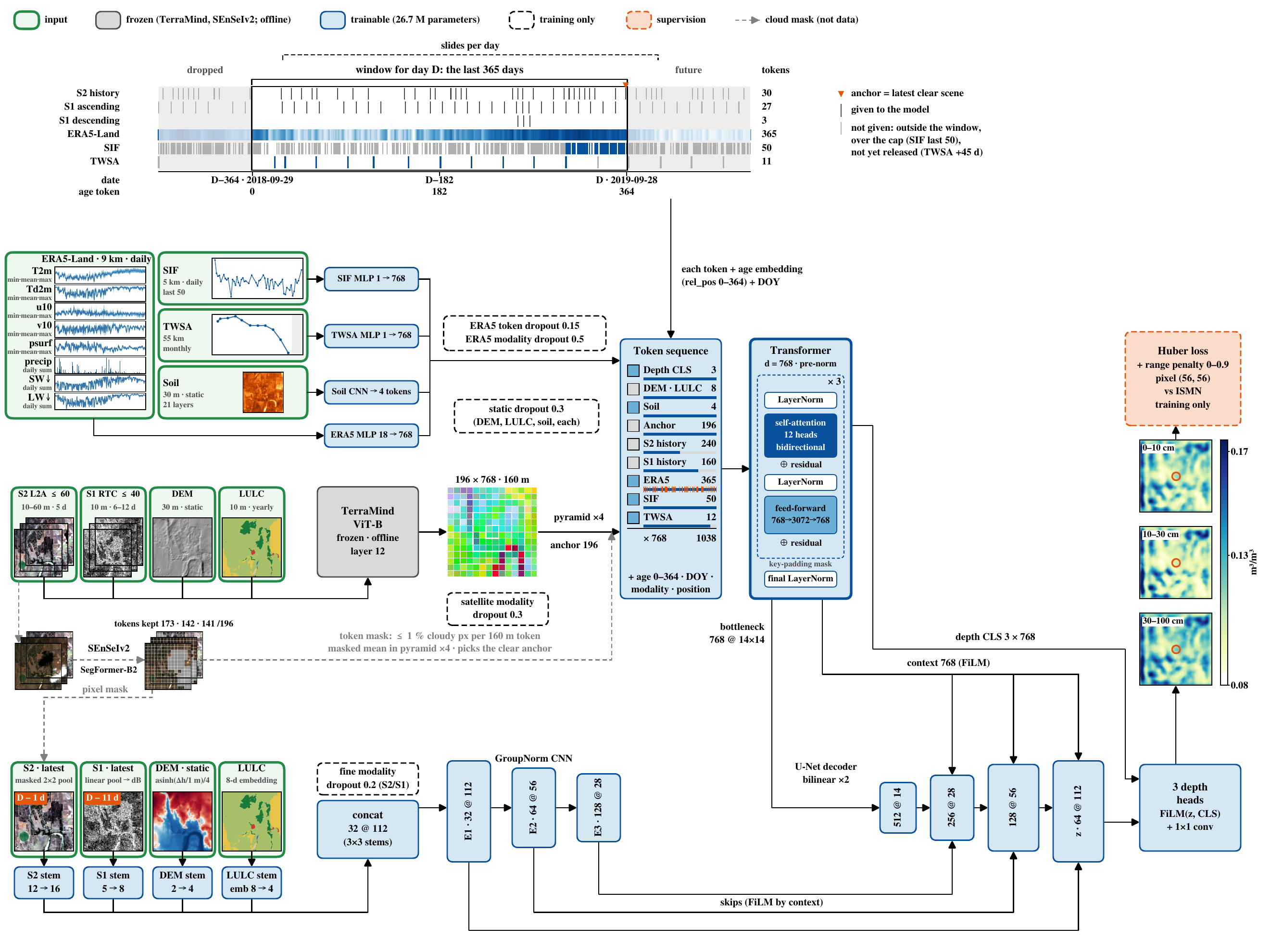}
\caption{Model architecture.\label{fig:architecture}}\end{figure}

The model, TerraMoisture,  builds on Contextformer \citep{benson2024contextformer}, which forecasts NDVI
at 20\,m from past S2 images and meteorological time series. Contextformer adds a meteorological embedding to each
image-patch embedding and applies self-attention over time within each patch. Our model estimates soil moisture on the target day rather
than forecasting it, and differs from Contextformer in five respects~(Figure~\ref{fig:architecture}). First, images are represented
by frozen TerraMind embeddings (Section~\ref{sec:gfm}). Second, ERA5-Land, SIF
and TWSA are coarser than the
2.24\,km tile,
so each value enters as a separate token, as do four soil tokens, and self-attention is applied
jointly over all tokens (Section~\ref{sec:model_input}).
Third, S1 and S2 acquisitions are irregularly spaced, so each acquisition enters at its own date and is labelled with its age in days (Section~\ref{sec:model_input}). Fourth, one learned token per depth interval (0--10, 10--30 and 30--100\,cm) attends to the full
sequence, so that each depth can weight
the predictors differently (Section~\ref{sec:model_transformer}). Fifth, a convolutional decoder combines the transformer output with
features from a 20\,m image encoder to produce one soil-moisture map per depth interval on a 20\,m
grid (Section~\ref{sec:model_decoder}).

\subsubsection{Input sequence}\label{sec:model_input}

The transformer input is a sequence of up to 1,038 tokens of dimension 768 (the TerraMind embedding
dimension) per station and target day (Figure~\ref{fig:architecture}). It comprises three depth tokens, static tokens for
elevation, land cover and soil properties, and time-varying tokens for S1, S2,
ERA5-Land, SIF and TWSA from the 365 days up to and including the target day
(age 0--364 days).  Time-varying predictors are included only
if observed on or before the target day. Each S1 and S2 acquisition is summarised by
a four-level spatial pyramid, in which its valid patch embeddings are averaged over nested windows of
2\,$\times$\,2, 6\,$\times$\,6, 10\,$\times$\,10 and 14\,$\times$\,14 patches (0.32, 0.96, 1.6 and
2.24\,km) centred on the station, so that each acquisition gives four tokens. A patch is valid if fewer than 1\,\% of its
pixels are missing or, for S2, classified as cloud or cloud shadow. Elevation and land-cover
embeddings are pooled with the same pyramid, giving four tokens each. Each daily ERA5-Land
record, SIF retrieval and monthly TWSA value forms a separate token, projected to 768 dimensions by
its own two-layer multilayer perceptron (MLP). The 21 soil maps (seven properties at three depths,
30\,m, 74\,$\times$\,74 pixels) are encoded by a convolutional neural network (CNN) of two
depthwise-separable convolution blocks into 64 features on a 60\,m grid, averaged over windows of
60\,m, 180\,m, 420\,m and 2.22\,km centred on the station, and projected to 768 dimensions, giving
four soil tokens.

In addition, the sequence includes the 196 patch embeddings of the anchor acquisition, the
latest S1 or S2 acquisition on or before the target day in which all 196 patches are valid. If no
such acquisition exists, the latest acquisition with at least one valid patch is used.
 It therefore enters the sequence twice, as four pyramid tokens and as 196 unpooled
patch embeddings. The transformer outputs of these 196 embeddings form the 14\,$\times$\,14 map at
160\,m that is passed to the decoder.

Learned embeddings are added to each token to encode its source (e.g.\ S2, S1 ascending, S1 descending or ERA5-Land), its window size and, for time-varying
tokens, its age in days before the target day (0--364). The 196 patch embeddings of the anchor acquisition also receive an embedding of their patch position. ERA5-Land, SIF and
TWSA tokens are additionally encoded with the sine and cosine of their day of
year to represent seasonality. Each time-varying predictor occupies a fixed number of positions: 60 S2 and 40 S1
acquisitions (ascending and descending together), that is 240 and 160 tokens, 365 ERA5-Land days,
50 SIF retrievals and 12 TWSA months. These limits correspond roughly to one year of S2 acquisitions
after cloud screening and one year of S1 acquisitions from one orbit direction. If more acquisitions
or retrievals fall within the window, only the most recent are kept. Unused positions and
missing records are excluded from attention by a padding mask.

\subsubsection{\texorpdfstring{Transformer encoder}{Transformer encoder}}\label{sec:model_transformer}

The token sequence is processed by a three-layer transformer encoder \citep{vaswani2017attention},
with the number of layers selected from one, two, three and six (Section~\ref{sec:tuning},
Figure~\ref{fig:s_tuning}). Each layer consists of multi-head self-attention with 12 heads and a
feed-forward network with a hidden dimension of 3,072. The self-attention and the feed-forward
network each use pre-layer normalisation and a residual connection. For regularisation, dropout with
a rate of 0.1 is applied within both, and stochastic depth \citep{huang2016stochastic} skips entire
layers during training with probabilities of 0, 0.05 and 0.1 from the first to the last layer.
Attention is masked only at padded positions, so every valid token attends to all others, and
temporal order is encoded solely by the age embeddings. The encoder produces three outputs: (i) the
196 output patch tokens of the anchor acquisition, rearranged into a
14\,$\times$\,14 feature map at 160\,m, (ii) the three output depth tokens, one per depth interval, each summarising the
sequence for its depth and conditioning the corresponding output head of the decoder, so that each
depth can respond differently to the same inputs (Section~\ref{sec:model_decoder}), and (iii) a context vector, computed as the mean of
all remaining valid output tokens, which conditions the decoder on the current state of the
predictors (Section~\ref{sec:model_decoder}).

\subsubsection{Image encoder and decoder}\label{sec:model_decoder}

Because TerraMind embeddings do not resolve finer spatial detail within a 160\,m patch, a lightweight
convolutional encoder processes the latest S2 and S1 images at 20\,m. For S2, this is the latest
scene on or before the target day, preferring a scene in which all patches are valid
(Section~\ref{sec:model_input}), with bands B02--B08, B8A, B11 and B12. For S1, it is the latest pass
on or before the target day from either orbit direction, with VV and VH backscatter (dB) and the
orbit direction. Elevation enters as relative relief,
defined as the inverse hyperbolic sine of the elevation minus the tile mean. Land cover enters  through a learned embedding of each class~at 10\,m, using the latest map before the year of
the target day. The S2 and S1 inputs are accompanied
by their fraction of valid pixels and their age in days, and the elevation input by its fraction of
valid pixels. The encoder produces feature maps at 20, 40 and 80\,m.

A U-Net-type decoder \citep{ronneberger2015unet} upsamples the 160\,m feature map of the anchor acquisition in three steps, concatenating it at each step with the encoder features of the
same resolution. Before concatenation, the encoder features are scaled and shifted channel-wise by
factors derived from the context vector, using feature-wise linear modulation
\citep[FiLM,][]{perez2018film}. The decoder weights applied to the encoder features are initialised to
zero, so that training starts from a decoder driven by the transformer output alone. The resulting
112\,$\times$\,112 feature map at 20\,m covers the 2.24\,km tile and is converted into volumetric soil
moisture (m$^3$\,m$^{-3}$) by three output heads, one per depth interval. Each head converts
the shared 20\,m features into soil moisture for one depth interval. Before conversion, the features
are modulated by the output of the corresponding depth token using FiLM, and each head is
initialised to predict the training mean of its depth interval.

\subsection{Training}\label{sec:training}

\subsubsection{Loss function}\label{sec:loss}

The model was trained by minimising the loss function $\mathcal{L}$ in Eq.~(\ref{eq:objective}),
\begin{equation}
\mathcal{L} = \frac{\sum_{(b,d)\in\mathcal{D}} w_d\,\ell_\delta\!\left(\hat{\theta}_{bd} - \theta_{bd}\right)}{\sum_{(b,d)\in\mathcal{D}} w_d}
+ \lambda\,\frac{1}{N}\sum_{i=1}^{N}\left[\operatorname{ReLU}(-\hat{\theta}_i) + \operatorname{ReLU}(\hat{\theta}_i - 0.9)\right],
\label{eq:objective}
\end{equation}
where $\hat{\theta}_{bd}$ and $\theta_{bd}$ are the estimated and observed soil moisture
(m$^3$\,m$^{-3}$) of sample $b$ and depth interval $d$ at the 20\,m pixel containing the station, and
$\mathcal{D}$ is the set of sample--depth pairs in a training batch with observations. $\ell_\delta$
is the Huber loss \citep{huber1964robust},
\begin{equation}
\ell_\delta(e) =
\begin{cases}
\tfrac{1}{2}e^{2}, & |e| \le \delta,\\[2pt]
\delta\left(|e| - \tfrac{1}{2}\delta\right), & |e| > \delta,
\end{cases}
\label{eq:huber}
\end{equation}
where $e = \hat{\theta}_{bd} - \theta_{bd}$ and $\delta = 0.05$\,m$^3$\,m$^{-3}$ is the threshold between the quadratic and
the linear part. The loss is thus quadratic for small
errors and linear for large ones, which limits the influence of outlying observations. We set $\delta$ to 0.05\,m$^3$\,m$^{-3}$, slightly above the accuracy target of 0.04\,m$^3$\,m$^{-3}$ for SMAP \citep{entekhabi2010smap}, so that errors of a typical size are penalised quadratically and only larger errors, for example from sensor faults, linearly. The depth
weights $w_d$ are inversely proportional to the number of training observations per depth interval
and normalised to sum to three (0.807, 0.978 and 1.215 for 0--10, 10--30 and 30--100\,cm), so that the
less frequently observed deeper intervals are not underweighted. Because only the station pixel is
supervised, the 20\,m grid spacing does not represent the effective resolution of the estimates
(Section~\ref{sec:resolution}). The second term is a range regulariser with weight $\lambda = 2$. It
applies a hinge penalty to estimates $\hat{\theta}_i$ outside 0--0.9\,m$^3$\,m$^{-3}$, averaged over
all $N$ pixels of the three depth maps of all samples in the batch, to keep the unsupervised pixels
physically plausible.

\subsubsection{Predictor dropout}\label{sec:dropout}

To further regularise training, we applied predictor dropout, which randomly drops entire predictors
from the input. This was intended to improve robustness to missing predictors, and it ensures that the
inputs with predictors dropped, as evaluated in the Shapley analysis (Section~\ref{sec:shapley}), lie
within the training distribution. The entire ERA5-Land series was dropped with probability 0.5, so
that the model must also estimate soil moisture without meteorological forcing. When the series was
included, each daily record was dropped independently with probability 0.15, which limits overfitting
to individual days. The TerraMind satellite tokens (history and anchor acquisition),
elevation, land cover and soil properties were each dropped independently with probability 0.3.
Dropped tokens were set to zero and masked from attention, just as missing data are. Dropped
elevation and land cover were also removed from the 20\,m image encoder, in which either the S2 or
the S1 image, chosen at random, was additionally removed with probability 0.2. SIF and TWSA were never
dropped because they are already sparse (at most 50 retrievals and 12 monthly values).
During validation and testing, all available predictors were used.

\subsubsection{\texorpdfstring{Training details and hyperparameter tuning}{Training details and hyperparameter tuning}}\label{sec:implementation}\label{sec:tuning}

Training station records range from about 1 to 7 years, so each epoch used a fresh random sample of
180 observed days per station to prevent long-record stations from dominating the loss. We trained the
model with AdamW \citep{loshchilov2019adamw} at a learning rate of $2\times10^{-4}$ and a batch size of 512 on four
NVIDIA H100 GPUs. Training ran for at most 10 epochs, with a linear learning-rate warm-up over the
first 200 steps, after which the learning rate was halved when the validation error did not decrease
for two epochs. The number of transformer layers, the weight decay and the static-predictor dropout
were tuned on the validation stations by varying one setting at a time and comparing the validation
error, defined as the ubRMSE averaged over the three depth intervals, at epoch 10 (Figure~\ref{fig:s_tuning}). Three
transformer layers gave the lowest error of 0.0488\,m$^3$\,m$^{-3}$, compared with 0.0510, 0.0494 and 0.0500\,m$^3$\,m$^{-3}$ for one, two and six layers (Figure~\ref{fig:s_tuning}a, b). Increasing
the weight decay from 0.05 to 0.3 did not lower the validation error~(0.0493\,m$^3$\,m$^{-3}$), so
0.05 was kept (Figure~\ref{fig:s_tuning}c). Static-predictor dropout increased the
validation error. With a dropout of 0.3 and the range penalty, as used in the final model, the error
at epoch 10 was 0.0512\,m$^3$\,m$^{-3}$, compared with 0.0488\,m$^3$\,m$^{-3}$ without
static-predictor dropout and range penalty (Figure~\ref{fig:s_tuning}d). We nevertheless kept it,
because the Shapley analysis used to interpret the model (Section~\ref{sec:shapley}) requires a model
trained with predictor dropout. The final model was selected at epoch 9, where its validation error
was lowest (Figure~\ref{fig:s_tuning}e, f).

\subsection{Evaluation}\label{sec:evaluation}\label{sec:references}

We evaluated the model on the OOS, OOT and OOST sets (Section~\ref{sec:splits}). For each station
and depth interval, the metrics were computed on the days with in-situ observations, and stations
with fewer than five such days were excluded. The main metric is the unbiased root-mean-square error
(ubRMSE), the root-mean-square error after the mean of the estimates and the mean of the observations
have been removed:
\begin{equation}
\mathrm{ubRMSE} = \sqrt{\frac{1}{n}\sum_{t=1}^{n}\left[\left(\hat{\theta}_t - \overline{\hat{\theta}}\right) - \left(\theta_t - \overline{\theta}\right)\right]^{2}},
\label{eq:ubrmse}
\end{equation}
where $\hat{\theta}_t$ and $\theta_t$ are the estimated and observed soil moisture on day $t$ and $n$
is the number of observed days. The ubRMSE was computed per station and summarised as the median
across stations. The bias (mean of $\hat{\theta}_t - \theta_t$), the RMSE, the Pearson correlation
($R$), the Nash--Sutcliffe efficiency (NSE) and the anomaly NSE are given in the Supplement
(Table~\ref{tab:metrics}, Figure~\ref{fig:s_metrics}).

We compared the model with two reference estimates and three global soil moisture products
(Tables~\ref{tab:references} and \ref{tab:refest}). The first reference is the station
climatology, the day-of-year mean of each station's observations in 2016--2022, smoothed with a
31-day moving window. Days of the year observed in fewer than three years were set to the station
mean. Because the climatology requires observations before 2023, it was evaluated on OOT and OOST
only. At OOST, it is based on each station's own earlier record, which the model has not seen. The
second reference is ERA5-Land soil moisture at the grid cell containing the station, with each depth
interval computed as the thickness-weighted mean of the overlapping layers (0--7, 7--28 and
28--100\,cm). Because the model uses ERA5-Land meteorology as input, this comparison shows the gain over a land-surface model driven by the same weather. The global products are the SMAP Level-3 Enhanced product, Version 6 \citep{oneill2023smapl3e}, (9\,km, top 5\,cm), GSSM
(1\,km, top 5\,cm; \citealp{han2023gssm}) and SoMo.ml (0.25$^\circ$, 0--10 and 10--30\,cm;
\citealp{o2021somo}). SMAP and GSSM were compared with the 0--10\,cm observations. Although the products represent grid cells of 1\,km to 0.25$^\circ$ and the observations represent single points, we included them because they are the global soil moisture estimates otherwise available at a site, and the comparison shows how the model performs relative to them. For SMAP, we used
the morning retrieval where it had recommended quality and the afternoon retrieval otherwise. Since
GSSM and SoMo.ml were trained on ISMN observations, the OOS stations may have been part of their
training data. The three products were compared on OOS in 2016--2019, the period covered by all of
them, and SMAP also on OOT and OOST. Within each test set, all estimates were evaluated on the same
station-days. For the comparison across depths, only stations with at least 30 observed days at all
three depths were used. Because coarse-resolution estimates give one value for all stations in a
grid cell, the per-station metrics were averaged within each grid cell before the median was taken
over grid cells.

To test whether the TerraMind embeddings carry the site information contained in static maps
independently of our model, we trained gradient-boosted regression trees (GBRT) with four sets of
predictors (Table~\ref{tab:refest}), using the HistGradientBoostingRegressor of scikit-learn
\citep{pedregosa2011sklearn}. All GBRT models received the same dynamic predictors: the 18 daily
ERA5-Land variables, precipitation sums over 1 to 365 days, 7- and 30-day means of air temperature,
solar and thermal radiation and dew-point depression, the day of year, and the latest SIF and TWSA
values with their age. The site maps are the soil properties, elevation, land-cover class and
K\"oppen--Geiger climate class at the station. The embeddings are the mean of each station's S1 and
S2 TerraMind embeddings over all acquisitions before 2023, together with the elevation and
land-cover embeddings, each reduced to 20 principal components fitted on the training stations. The
four sets are the dynamic predictors alone, with site maps, with embeddings, and with both. For each
predictor set and depth interval, a separate GBRT was trained on the 2016--2022 observations of the
training stations. The model with the lowest validation ubRMSE was used.

All
pairwise comparisons, between the model and the references and among the GBRT variants, were tested
with a paired station bootstrap, in which the per-station differences in each metric were resampled
with replacement ($n = 2000$, $\alpha = 0.05$, CI = 95\,\%).

\subsection{Model interpretation}\label{sec:shapley}

To quantify the model's sensitivity to each input, we performed an input-exchange experiment on the
OOS set, replacing one input at a time while keeping all other inputs unchanged. The input was taken
either (i) from another station on a day within the same 15-day window of the year, preserving
seasonality but removing spatial information, or (ii) from the same station on a day at least 60 days
apart in day of year, preserving spatial information but removing temporal information. Changes in
ubRMSE were tested with the paired station bootstrap (Section~\ref{sec:evaluation}).

We then decomposed each estimate into predictor contributions using Shapley values
\citep{shapley1953value,lundberg2017shap} to identify the dominant predictors and how their
contributions vary with depth and time. The Shapley value of a predictor group is the weighted average
difference between the model estimates with and without that group, taken over all combinations of
the other groups. Following SHAPformer \citep{hertel2026shapformer}, Shapley values were computed
exactly by evaluating all combinations, with removed groups excluded through the attention mask
instead of being replaced with values from other samples. This avoids input combinations unseen
during training.

Since the number of model evaluations grows as $2^n$ with the number of players $n$, the analysis was
restricted to five predictor groups: ERA5-Land, the combined Sentinel-1 and Sentinel-2 TerraMind
embeddings, elevation, land cover and soil properties. These match the groups removed independently by
predictor dropout (Section~\ref{sec:dropout}), so the model is trained to estimate soil moisture without
each of them. The remaining inputs, SIF, TWSA and the 20\,m image-encoder inputs,
changed the ubRMSE by less than 2\,\% at every depth in the
input-exchange experiment, so they were not removed in the Shapley analysis. We adopted the SHAPformer code
(\url{https://github.com/KIT-IAI/SHAPformer}), with three modifications, namely (i) each player is a
predictor group rather than a single input variable, (ii) a group is removed exactly as in predictor
dropout, and (iii) Shapley values are computed separately for each depth interval.

\section{Results}\label{sec:results}

\subsection{Accuracy in spatial and temporal hold-out validation (RQ1)}

\begin{figure}[!htbp]\centering
\includegraphics[width=\linewidth,height=\figmaxh\textheight,keepaspectratio]{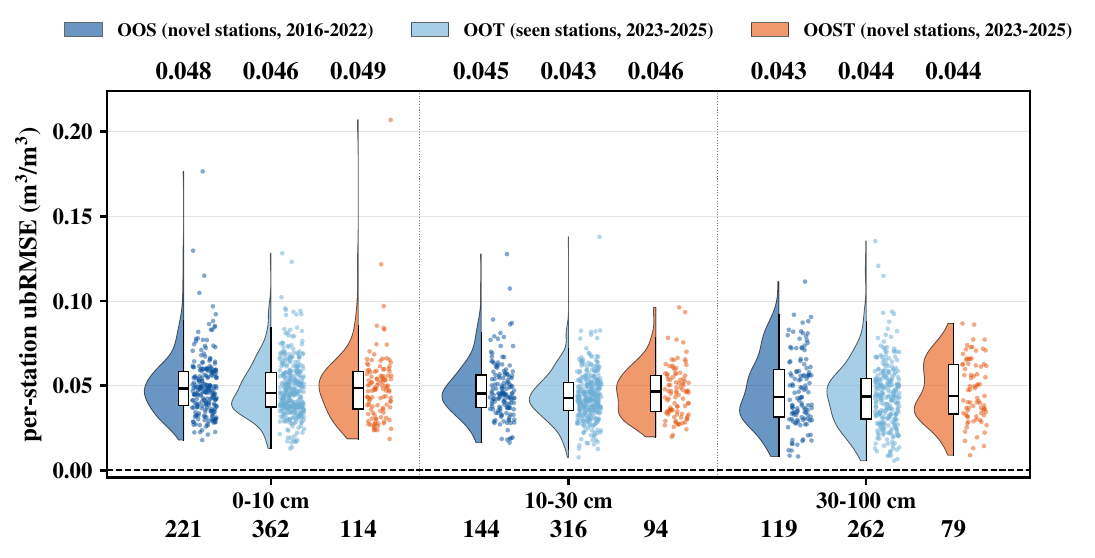}
\caption{Per-station ubRMSE at 0--10, 10--30 and 30--100\,cm for the spatial (OOS),
temporal (OOT) and spatio-temporal (OOST) hold-out sets. Each raincloud~plot shows the density (left),
the median and interquartile range (box) and one dot per station (right). The numbers above each plot give the median and the numbers below give the number of stations. The dashed line marks the ideal value.\label{fig:ubrmse}}\end{figure}

Performance was similar across depths and hold-out sets, with median ubRMSE between 0.043 and 0.049\,m$^3$\,m$^{-3}$
(Figure~\ref{fig:ubrmse}). The comparison between the hold-out sets, however, was confounded by differences in station composition. Stations of the
Snow Telemetry network (SNOTEL), located at high elevations in the western United States where snow
dominates the water balance, had the largest errors at all depths and in all sets (Figure~\ref{fig:s_network}). Because they
made up 63--74\,\% of the OOT stations but only 29--47\,\% of the OOS stations, depending on depth (Table~\ref{tab:s_snotel}a),
they inflated the median ubRMSE of OOT relative to OOS. When SNOTEL and non-SNOTEL stations were evaluated
separately, the median ubRMSE was 0.004--0.009\,m$^3$\,m$^{-3}$ higher in OOS than in OOT. In contrast, errors did not increase from OOS to OOST.

Although the median ubRMSE did not increase with depth, the model reproduced temporal dynamics less
accurately at depth, especially in OOS. Observed soil moisture varied less temporally at deeper layers compared to the surface (Table~\ref{tab:metrics}), so a similar
ubRMSE corresponds to a larger error relative to the observed variability. In OOS, the median
ratio of ubRMSE to the observed standard deviation increased from 0.70 at 0--10\,cm to 0.91 at 30--100\,cm.
Correlation and anomaly NSE decreased with depth accordingly, and more strongly in OOS than in OOT (Figure~\ref{fig:s_metrics}; Table~\ref{tab:metrics}).

The mean bias across stations was close to zero in all sets (Table~\ref{tab:metrics}; Figure~\ref{fig:s_metrics}b), indicating no systematic wet or
dry tendency, as positive and negative station biases largely cancelled. The magnitude of the bias at
individual stations, however, was larger in OOS than in OOT (Table~\ref{tab:references}). In OOS,
the squared bias accounted for about 40\,\% of the mean squared error at 0--30\,cm and about 66\,\% at
30--100\,cm, whereas in OOT more than 80\,\% of the error came from the unbiased component (ubRMSE$^2$)
(Table~\ref{tab:metrics}; Figure~\ref{fig:s_metrics}e). The model therefore transferred temporal dynamics to new stations more reliably than
the station-specific mean level, which likely depends on local soil and installation conditions not
captured adequately by the available predictors.

Across climate zones in the OOS set, errors at 30--100\,cm were highest in continental climates and lowest
in arid and temperate climates, whereas differences near the surface were small (Figure~\ref{fig:s_kg}). Across
land-cover classes in the OOS set, errors at 30--100\,cm were highest under forest and lowest under shrubland, savanna~and other land cover
(Figure~\ref{fig:s_igbp}). Both patterns are confounded with the monitoring network, as most continental and forest
stations belong to SNOTEL (Table~\ref{tab:s_snotel}b). When SNOTEL stations were excluded, errors at 30--100\,cm no longer
differed between climate or
land-cover classes (Table~\ref{tab:s_snotel}b). The elevated errors of continental and forest stations therefore reflect
the SNOTEL network, within which the effects of snow, mountain terrain and sensor installation cannot be
separated. Among the other networks, FMI and TxSON had the lowest errors at 0--10\,cm and Berlin at 10--100\,cm (Figure~\ref{fig:s_network}). The ranking of networks
was similar in OOS and OOT, indicating that soil moisture in some networks, such as SNOTEL, is inherently difficult to estimate
regardless of whether their stations were used in training.

\subsection{Comparison with reference estimates and global soil moisture products (RQ1)}\label{sec:refcomp}

\begin{table}[H]
\centering
\caption{Median ubRMSE and absolute bias ($|$bias$|$), both in m$^3$\,m$^{-3}$, and squared Pearson correlation ($r^2$) of TerraMoisture and the reference estimates for OOS, OOT and OOST. Within each set, all estimates were evaluated on the same station-days, and metrics were averaged within grid cells before the median was taken over grid cells. Numbers below each set give the number of grid cells. An asterisk marks a significant difference from TerraMoisture (paired bootstrap over grid cells, $n = 2000$, $\alpha = 0.05$). Bold marks the best value within a set, and equal values are both bold. Panel (a) includes only stations observed at all three depths. Panel (b) is restricted to 0--10\,cm and to the days on which all products have a value, and uses SoMo.ml grid cells for OOS and SMAP grid cells for OOT and OOST. The estimates represent different soil depths. SMAP and GSSM represent the top 5\,cm and SoMo.ml 0--10 and 10--30\,cm, and the ERA5-Land layers were thickness-weighted to the three target depths. Tables~\ref{tab:references_all}--\ref{tab:products_supp} give the results on all stations at each depth, further metrics and further product comparisons.}
\label{tab:references}
\small\setlength{\tabcolsep}{4pt}
\resizebox{\linewidth}{!}{%
\begin{tabular}{@{}llrrrrrrrrr@{}}
\toprule
 & & \multicolumn{3}{c}{ubRMSE} & \multicolumn{3}{c}{$|$bias$|$} & \multicolumn{3}{c}{$r^2$} \\
\cmidrule(lr){3-5}\cmidrule(lr){6-8}\cmidrule(l){9-11}
Set & Estimate & 0--10 & 10--30 & 30--100 & 0--10 & 10--30 & 30--100 & 0--10 & 10--30 & 30--100 \\
\midrule
\multicolumn{11}{@{}l}{\textit{(a) All depths}} \\
OOS, 2016--2022 & TerraMoisture & \textbf{0.050} & \textbf{0.045} & 0.043 & \textbf{0.035} & \textbf{0.038} & \textbf{0.065} & \textbf{0.56} & 0.53 & \textbf{0.42} \\
(101) & ERA5-Land & 0.055$^{*}$ & \textbf{0.045} & \textbf{0.042} & 0.121$^{*}$ & 0.109$^{*}$ & 0.098$^{*}$ & 0.49$^{*}$ & \textbf{0.55} & 0.41 \\
\addlinespace
OOT, 2023--2025 & TerraMoisture & \textbf{0.047} & \textbf{0.044} & \textbf{0.043} & \textbf{0.019} & 0.018 & 0.018 & \textbf{0.63} & \textbf{0.63} & \textbf{0.57} \\
(238) & ERA5-Land & 0.066$^{*}$ & 0.055$^{*}$ & 0.050$^{*}$ & 0.115$^{*}$ & 0.109$^{*}$ & 0.115$^{*}$ & 0.43$^{*}$ & 0.47$^{*}$ & 0.44$^{*}$ \\
 & Station climatology & 0.059$^{*}$ & 0.053$^{*}$ & 0.046$^{*}$ & \textbf{0.019} & \textbf{0.016} & \textbf{0.014}$^{*}$ & 0.42$^{*}$ & 0.46$^{*}$ & 0.47$^{*}$ \\
\addlinespace
OOST, 2023--2025 & TerraMoisture & \textbf{0.050} & 0.047 & 0.043 & 0.038 & 0.038 & 0.064 & \textbf{0.63} & \textbf{0.63} & \textbf{0.52} \\
(68) & ERA5-Land & 0.054$^{*}$ & \textbf{0.045} & 0.049$^{*}$ & 0.118$^{*}$ & 0.101$^{*}$ & 0.105$^{*}$ & 0.60$^{*}$ & 0.59 & 0.45 \\
 & Station climatology & 0.063$^{*}$ & 0.055$^{*}$ & \textbf{0.040} & \textbf{0.024}$^{*}$ & \textbf{0.018}$^{*}$ & \textbf{0.015}$^{*}$ & 0.46$^{*}$ & 0.45$^{*}$ & 0.46 \\
\midrule
\multicolumn{11}{@{}l}{\textit{(b) Surface layer (0--10\,cm), comparison with global soil moisture products}} \\
OOS, 2016--2019 & TerraMoisture & 0.044 & -- & -- & \textbf{0.034} & -- & -- & 0.56 & -- & -- \\
(66) & SMAP L3E & 0.052$^{*}$ & -- & -- & 0.040 & -- & -- & 0.43$^{*}$ & -- & -- \\
 & GSSM & 0.050$^{*}$ & -- & -- & 0.035 & -- & -- & 0.39$^{*}$ & -- & -- \\
 & SoMo.ml & \textbf{0.042} & -- & -- & 0.063$^{*}$ & -- & -- & \textbf{0.62}$^{*}$ & -- & -- \\
\addlinespace
OOT, 2023--2025 & TerraMoisture & \textbf{0.043} & -- & -- & \textbf{0.021} & -- & -- & \textbf{0.62} & -- & -- \\
(213) & SMAP L3E & 0.059$^{*}$ & -- & -- & 0.044$^{*}$ & -- & -- & 0.30$^{*}$ & -- & -- \\
\addlinespace
OOST, 2023--2025 & TerraMoisture & \textbf{0.041} & -- & -- & \textbf{0.033} & -- & -- & \textbf{0.56} & -- & -- \\
(47) & SMAP L3E & 0.054$^{*}$ & -- & -- & 0.051$^{*}$ & -- & -- & 0.38$^{*}$ & -- & -- \\
\bottomrule
\end{tabular}}
\end{table}

The model was evaluated against in-situ observations alongside two reference estimates available at all
three depths, the station climatology (OOT and OOST) and ERA5-Land (OOS, OOT and OOST) (Table~\ref{tab:references}a). Because the station
climatology is derived from each station's own pre-2023 observations, it reproduces the station's mean
seasonal cycle by construction and therefore provides a stringent benchmark. The model nevertheless achieved
a significantly lower ubRMSE at all depths in OOT and at 0--30\,cm in OOST, together with a higher $r^2$ at
every depth. It thus captured anomalies from the mean seasonal cycle, except at 30--100\,cm in OOST. Its
absolute bias was comparable to that of climatology in OOT but larger in OOST, where no station observations
are available to the model. A further comparison with ERA5-Land showed that the model reduced the absolute
bias significantly at every depth and in every set. This improvement reflects a systematic wet bias in
ERA5-Land, with a median bias of +0.09 to +0.12\,m$^3$\,m$^{-3}$. The model also achieved a significantly
lower ubRMSE at 0--10\,cm in all sets and at every depth in OOT. Below 10\,cm in OOS and OOST, however, the
ubRMSE of the two estimates differed by at most 0.006\,m$^3$\,m$^{-3}$, and the difference was significant
only at 30--100\,cm in OOST. At these depths, the advantage of the model over ERA5-Land therefore lay mainly
in the mean level rather than in the temporal dynamics.

In addition, we compared the model with three global soil moisture products, SMAP L3E, GSSM and SoMo.ml, at
0--10\,cm over their common temporal coverage (Table~\ref{tab:references}b). In OOS (2016--2019), the ubRMSE
of the model was significantly lower than that of SMAP L3E and GSSM and statistically indistinguishable from
that of SoMo.ml. SoMo.ml yielded a significantly higher $r^2$ and, at 10--30\,cm, a lower ubRMSE
(Table~\ref{tab:products_supp}c), but a larger absolute bias, likely because its training targets were
rescaled to the mean and variability of ERA5 soil moisture \citep{o2021somo}. 
However, SoMo.ml and GSSM were also trained on ISMN data, so some OOS stations may have been part of their training data. The further comparison with SMAP provided an independent comparison, in which the model had a significantly lower ubRMSE (0.044 and 0.041 against 0.052 and 0.054\,m$^3$\,m$^{-3}$), a smaller absolute bias and a higher $r^2$ than SMAP in OOS and OOST.
All results were robust to evaluating each product over its full period and to including all SMAP
retrievals (Table~\ref{tab:products_supp}a, b).

\subsection{\texorpdfstring{Predictor contributions by depth (RQ2)}{Predictor contributions by depth (RQ2)}}\label{sec:res_rq2}

\subsubsection{\texorpdfstring{Input exchange}{Input exchange}}\label{sec:res_ablation}

\begin{figure}[H]\centering
\includegraphics[width=\linewidth,height=\figmaxh\textheight,keepaspectratio]{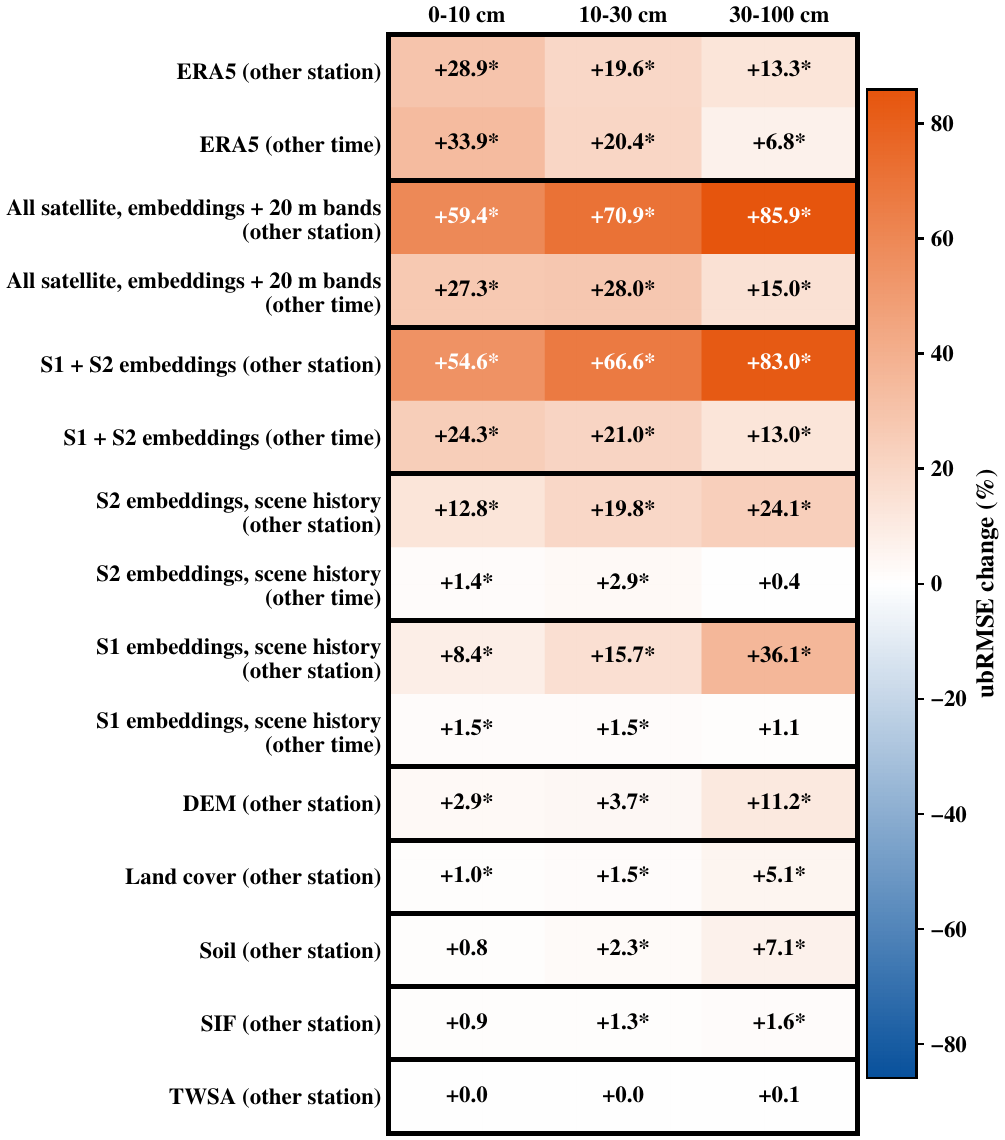}
\caption{Sensitivity of the model to the exchange of each predictor at the OOS stations. Bars show the median
change in ubRMSE, in \%, at 0--10, 10--30 and 30--100\,cm. In the spatial exchange (other station), a predictor was
replaced by that of another OOS station on a day in the same fixed 15-day window of the year. In the temporal
exchange (other time), it was replaced by that of the same station on a day more than 60 days apart in day of year.
DEM, land cover, soil properties, SIF and TWSA were exchanged only spatially. Embeddings denote the TerraMind
embeddings at 160\,m, and 20\,m bands denote the Sentinel-1 and Sentinel-2 bands at 20\,m used in the decoder. For
S1 and S2, only the embeddings of the scene history were exchanged, and the most recent complete acquisition was
kept. Asterisks indicate ubRMSE changes that are at least 1\,\% and significant according to a paired station
bootstrap ($n = 2000$, $\alpha = 0.05$).\label{fig:ablation}}\end{figure}

The sensitivity of the model to each predictor, expressed as the median increase in ubRMSE upon spatial or
temporal exchange of that predictor, is shown in Figure~\ref{fig:ablation}. 

Spatial and temporal exchange of ERA5-Land degraded the estimates at all depths, indicating that the model depends
on station- and time-specific meteorological forcing, although the relative effect of the two exchanges varied with
depth. At 0--10\,cm, the increase in ubRMSE caused by temporal exchange of ERA5-Land was greater than that caused by spatial exchange (34\,\% compared with 29\,\%), whereas at 10--30\,cm the two increases were equal (20\,\%).  At 30--100\,cm, the ranking reversed, with spatial exchange increasing the ubRMSE about twice as much
as temporal exchange (13\,\% against 7\,\%). 

Exchanging the S1 and S2 embeddings had the largest effect of any predictor on the soil moisture estimates.
Spatial exchange increased the ubRMSE by 55, 67 and 83\,\% at 0--10, 10--30 and 30--100\,cm, and temporal exchange
by 24, 21 and 13\,\%, so that the effect of spatial exchange increased with depth, whereas that of temporal exchange
decreased. Spatial exchange of the embeddings accounted for nearly all of the effect of exchanging all satellite
inputs. Although satellite data entered the model through three pathways, (i) pooled TerraMind embeddings of the
Sentinel-1 and Sentinel-2 acquisition history, processed by the transformer, (ii) the 196 patch embeddings of the
most recent complete acquisition, which form the 160\,m feature map passed to the decoder, and (iii) 20\,m
Sentinel-1 and Sentinel-2 bands, processed by the convolutional image encoder, exchanging the 20\,m bands changed
the ubRMSE by at most 1.4\,\%. The model therefore relied mainly on the TerraMind embeddings rather than on the
20\,m bands to estimate soil moisture. 

In contrast, exchanging the scene history of a single sensor (S1 or S2) had a much smaller effect than the joint exchange of both
sensors (S1 and S2) and the most recent complete acquisition. Under spatial exchange, the single-sensor effects summed to only
21--60\,\%, compared with 55--83\,\% jointly, and under temporal exchange they remained below 3\,\%, compared with
13--24\,\%. This might be because the S1 and S2 embeddings carry partly redundant information on the land surface, so that the unexchanged history of the other sensor and the most recent complete acquisition compensated for the exchanged history.

The static predictors (elevation, land cover and soil properties) do not vary over time and were
therefore exchanged only spatially. Their exchange increased the ubRMSE by 1--3\,\% at 0--10\,cm and by 5--11\,\% at
30--100\,cm (Table~\ref{tab:s_ablation}). 
This small effect might be because the TerraMind embeddings already encode the site properties that the
static predictors describe, a redundancy quantified with pairwise Shapley interactions in Section~\ref{sec:res_site}.

Although SIF and TWSA carry information relevant to soil moisture, through vegetation
photosynthesis and water storage, exchanging either changed the ubRMSE by less than 2\,\% at every
depth. 

\subsubsection{Shapley values}\label{sec:res_shapley}

The input-exchange experiment quantifies the mean increase in error when one input group is replaced, but not how the model constructs individual estimates. We therefore decomposed each daily estimate into predictor-group contributions using Shapley values (Section~\ref{sec:shapley}). Because the number of model evaluations doubles with each additional group, the analysis was restricted to ERA5-Land meteorology, the S1 and S2 embeddings, elevation, land cover and soil properties, the five groups whose exchange changed the ubRMSE by more than 2\,\% at any depth (Figure~\ref{fig:ablation}). SIF, TWSA and the 20\,m bands were included in all combinations as part of the reference. The resulting Shapley values identify which groups determine the estimated soil moisture at each depth and how their contributions vary over time.

\begin{figure}[H]\centering
\includegraphics[width=0.72\linewidth]{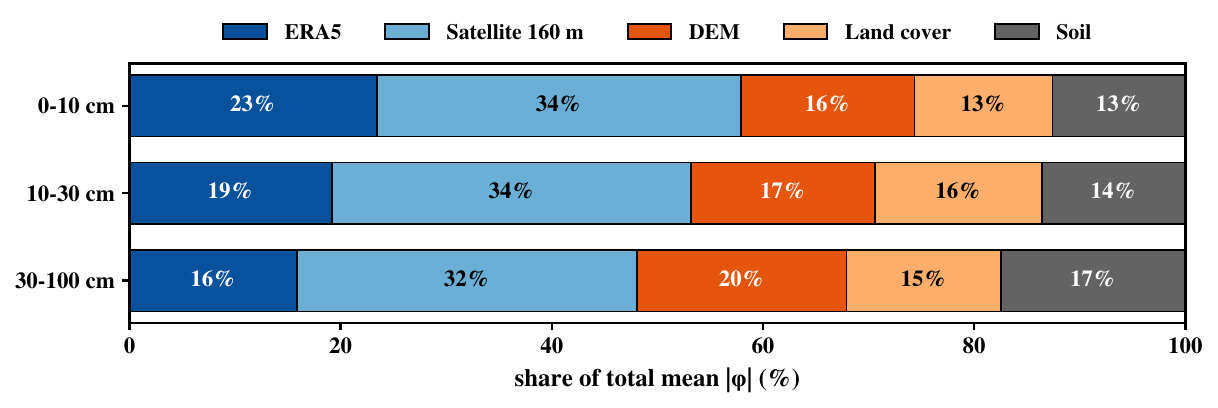}
\caption{Contribution of each predictor group to the estimated soil moisture in OOS at 0--10, 10--30 and
30--100\,cm. Each bar shows the mean absolute Shapley value ($|\varphi|$) of a group, averaged first over the days of
each station and then over stations, as a share of the sum over the five groups. Meteorology is ERA5-Land and the
satellite group is the S1 and S2 embeddings at 160\,m.\label{fig:shap_share}}
\end{figure}

The Shapley attribution reproduced the depth dependence observed in the input-exchange experiment (Figure~\ref{fig:shap_share}). The satellite embeddings accounted for the largest share of the total mean absolute Shapley value at all depths (32--34\,\%), and their absolute contribution increased from 0.037\,m$^3$\,m$^{-3}$ at 0--10\,cm to 0.048\,m$^3$\,m$^{-3}$ at 30--100\,cm (Table~\ref{tab:s_shap_abs}). The share of meteorology declined from 23\,\% to 16\,\%, whereas its absolute contribution remained approximately constant at 0.024\,m$^3$\,m$^{-3}$, indicating that this decline reflects the growing contributions of the other groups rather than a weaker meteorological influence. Between 0--10 and 30--100\,cm, the absolute contributions of elevation and soil properties increased from 0.018 to 0.029\,m$^3$\,m$^{-3}$ and from 0.014 to 0.026\,m$^3$\,m$^{-3}$, raising their shares from 16\,\% to 20\,\% and from 13\,\% to 17\,\%, respectively. The share of land cover varied little, between 13\,\% and 16\,\%.

The three static groups together received 42, 47 and 52\,\% of the attribution at 0--10, 10--30 and 30--100\,cm, higher than their effect in the input exchange (1--11\,\%, Figure~\ref{fig:ablation}). The two methods differ in how they attribute information shared between a static group and the embeddings. When a static group was replaced in the input exchange, the embeddings stayed in the model and supplied the shared information, so the error changed little. The Shapley values, by contrast, also average over combinations without the embeddings, in which only the static group can supply this information, and therefore divide the shared part between the two groups. The large static share therefore indicates redundancy between the static groups and the embeddings, consistent with the input-exchange results and quantified in Section~\ref{sec:res_site}. 

\subsubsection{Shapley values at individual stations}\label{sec:res_shap_sites}

\begin{figure}[H]\centering
\includegraphics[width=\linewidth]{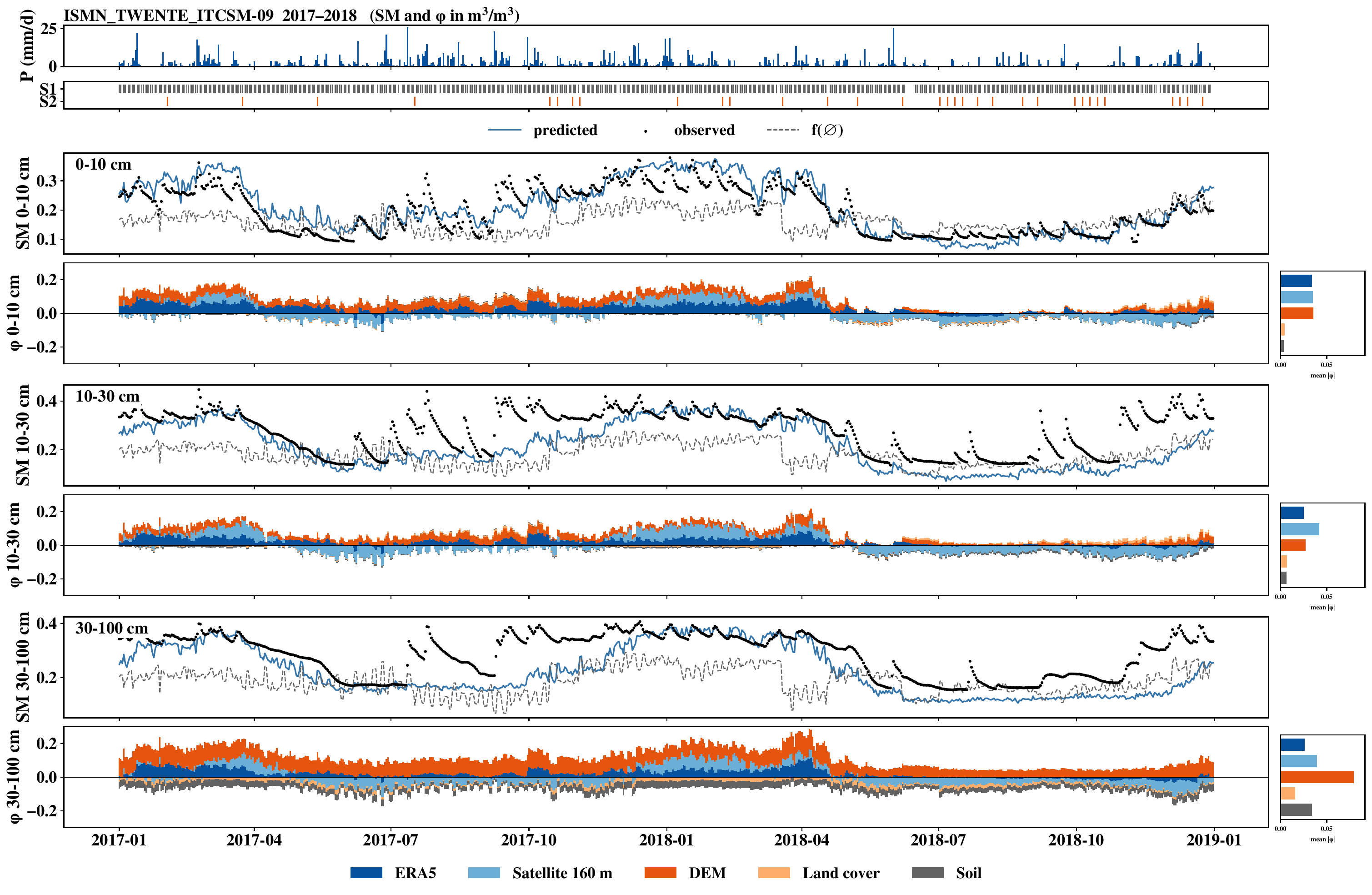}
\caption{Estimated and observed soil moisture and the Shapley values of the five predictor groups at the 
station ITCSM-09 in Twente, the Netherlands (OOS), in 2017 and 2018. The top panel shows daily precipitation and the dates of valid
S1 and S2 scenes. The dashed line marks the estimate with no predictor group, $f(\varnothing)$. The bars on the right show the mean $|\varphi|$ of each group over the two years.\label{fig:shap_twente}}
\end{figure}

Individual stations illustrate how the model combines the predictor groups into daily estimates. We show three stations from contrasting climates, the humid temperate station ITCSM-09 in Twente, the Netherlands (Figure~\ref{fig:shap_twente}), the semi-arid station Kyle Canyon in Nevada, USA (Figure~\ref{fig:s_kyle}), and the snow-dominated SNOTEL station Burts Miller Ranch in Utah, USA (Figure~\ref{fig:s_station_bad}). The model reproduced the observed dynamics at ITCSM-09 ($r$ = 0.78--0.88, ubRMSE = 0.039--0.054\,m$^3$\,m$^{-3}$) and Kyle Canyon ($r$ = 0.66--0.78, ubRMSE = 0.028--0.035\,m$^3$\,m$^{-3}$), but missed several rewetting peaks at 10--30 and 30--100\,cm at ITCSM-09. At Burts Miller Ranch, it performed poorly ($r \le 0.53$, ubRMSE = 0.066--0.130\,m$^3$\,m$^{-3}$, dry bias of 0.16--0.29\,m$^3$\,m$^{-3}$).

At ITCSM-09, meteorology, the satellite embeddings and elevation contributed about equally at 0--10\,cm, while the embeddings contributed most at 10--30\,cm and elevation dominated at 30--100\,cm. The static groups gained weight with depth but acted in opposite directions. Elevation raised the estimate at all depths, whereas land cover and soil properties lowered it, most strongly at 30--100\,cm. At every depth, meteorology increased the estimate in the wet winter and spring and contributed little in the dry summer, whereas the embeddings followed a seasonal cycle, increasing it in winter and decreasing it in summer.  At Kyle Canyon, meteorology increased the estimate only after individual rain events, whereas the embeddings decreased it for most of the year, reflecting the persistently low soil moisture at the site. The embeddings thus contributed primarily a seasonal cycle at ITCSM-09 and a nearly constant negative offset at Kyle Canyon. This is consistent with the understanding of soil moisture dynamics in these two climatic regimes. In humid climates, soil moisture follows the seasonal balance between precipitation and evapotranspiration, whereas in semi-arid climates, high atmospheric evaporative demand keeps it low between precipitation pulses. Further, at Burts Miller Ranch, observed soil moisture remained nearly constant at about 0.40\,m$^3$\,m$^{-3}$ from January to June at 0--30\,cm and throughout the year at 30--100\,cm, whereas the model estimate followed precipitation and spring snowmelt. The embeddings and elevation lowered the estimate throughout the year, resulting in a dry bias at every depth. The constant observations likely reflect saturated soil beneath the snowpack, a condition that neither the meteorological forcing nor the embeddings resolve.

\subsection{\texorpdfstring{The S1 and S2 TerraMind embeddings as spatial and temporal predictors (RQ3)}{The S1 and S2 TerraMind embeddings as spatial and temporal predictors (RQ3)}}\label{sec:res_rq3}

\subsubsection{\texorpdfstring{Spatial predictor}{Spatial predictor}}\label{sec:res_site}

The effect of spatial exchange of the S1 and S2 embeddings on the ubRMSE exceeded that of temporal exchange at every depth, and the difference between them increased with depth (Figure~\ref{fig:ablation}). The embeddings therefore relate to site-specific information, such as terrain, soil and land cover, which primarily control soil moisture in deeper layers through drainage, water retention and root water uptake, whereas near-surface soil moisture responds to daily meteorological conditions. The pairwise Shapley interactions, which measure the fraction of the joint contribution of two predictor groups that is shared between them, further support this interpretation. The embeddings shared 48--50\,\% of their joint contribution with elevation and 32--37\,\% with land cover and soil properties, whereas ERA5-Land shared 10--20\,\% with any static group (Figure~\ref{fig:s_int}).

To further test whether the embeddings carry the site information of the static maps independently of our model, we trained GBRT with and without site maps and embeddings (Table~\ref{tab:trees}), which confirmed the overlap found in the pairwise Shapley interactions. Adding the embeddings to meteorology reduced the ubRMSE from 0.049, 0.047 and 0.046 to 0.046, 0.044 and 0.039\,m$^3$\,m$^{-3}$ at 0--10, 10--30 and 30--100\,cm, which is 64--94\,\% of the reduction achieved with the site maps. Adding both the embeddings and the site maps gave no additional improvement over the site maps alone.

\begin{table}[!htbp]
\centering
\caption{Median ubRMSE (m$^3$\,m$^{-3}$) at 0--10, 10--30 and 30--100\,cm of gradient-boosted regression trees (GBRT) in OOS, trained with the same dynamic predictors and with or without site maps and embeddings. The dynamic predictors are daily ERA5-Land variables and indicators derived from them, the day of year, SIF and TWSA. The site maps are the soil properties, elevation, land-cover class and K\"oppen--Geiger climate class at the station. The embeddings are the station mean of the S1 and S2 TerraMind embeddings before 2023, together with the elevation and land-cover embeddings, each reduced to 20 principal components. Asterisks mark a significant difference after adding one input (paired station bootstrap, $n = 2000$, $\alpha = 0.05$). Each value in the right column is compared with the value to its left, which tests the embeddings, and the value in the lower-left cell with the value above it, which tests the site maps.}
\label{tab:trees}
\small\setlength{\tabcolsep}{6pt}
\begin{tabular}{@{}lcc@{}}
\toprule
 & Without embeddings & With embeddings \\
\midrule
Without site maps & 0.049 / 0.047 / 0.046 & 0.046$^{*}$ / 0.044$^{*}$ / 0.039$^{*}$ \\
With site maps & 0.044$^{*}$ / 0.042$^{*}$ / 0.039$^{*}$ & 0.044 / 0.043 / 0.039 \\
\bottomrule
\end{tabular}
\end{table}

\subsubsection{\texorpdfstring{Temporal predictor}{Temporal predictor}}\label{sec:res_temporal}

Temporal exchange of the embeddings increased the ubRMSE by 24\,\% at 0--10\,cm and 13\,\% at 30--100\,cm, less than spatial exchange, but reduced the correlation almost as much as spatial exchange (Table~\ref{tab:s_ablation}), showing that the embeddings also carry temporal information. At ITCSM-09, the embedding contribution followed the seasons and changed sign (Figure~\ref{fig:shap_twente}), and the timing of this sign change differed between years. In 2017, the embedding contribution was negative from about April to September. During the 2018 drought, it turned negative in May and remained negative until the end of the year, reflecting the prolonged dry period and the late rewetting of the soil. The embeddings therefore carried information on the evolving land-surface state beyond static site characteristics.

\begin{table}[H]
\centering
\caption{Median partial correlation in OOS between Shapley value anomalies ($\varphi'$) and observed
soil-moisture anomalies ($\theta'$), each controlling for the Shapley value anomalies of the other predictor groups.
Anomalies are deviations from the station climatology, the 31-day running mean of the day-of-year means. Met denotes
meteorology (ERA5-Land), sat the satellite embeddings and static the sum of the Shapley values of elevation, land cover
and soil. The static inputs do not vary over time, so $\varphi'_{\mathrm{static}}$ arises from interactions only and
serves as a check. An asterisk marks a significant correlation (station bootstrap, $n = 2000$, $\alpha = 0.05$). The
number of stations is 181, 112 and 92 at 0--10, 10--30 and 30--100\,cm.}
\label{tab:shap_anom}
\small
\begin{tabular}{@{}lccc@{}}
\toprule
Partial correlation & 0--10\,cm & 10--30\,cm & 30--100\,cm \\
\midrule
Meteorology: $r(\varphi'_{\mathrm{met}},\,\theta' \mid \varphi'_{\mathrm{sat}},\,\varphi'_{\mathrm{static}})$ & 0.45$^{*}$ & 0.40$^{*}$ & 0.29$^{*}$ \\
Satellite embeddings: $r(\varphi'_{\mathrm{sat}},\,\theta' \mid \varphi'_{\mathrm{met}},\,\varphi'_{\mathrm{static}})$ & 0.25$^{*}$ & 0.14$^{*}$ & 0.08$^{*}$ \\
Static groups: $r(\varphi'_{\mathrm{static}},\,\theta' \mid \varphi'_{\mathrm{met}},\,\varphi'_{\mathrm{sat}})$ & 0.02 & 0.04 & 0.00 \\
\bottomrule
\end{tabular}
\end{table}

To test whether the temporal variation of the embedding contribution follows the observed soil moisture beyond a single station, we computed, at all OOS stations, the partial correlation between the anomalies of each group's Shapley values and the observed soil moisture anomalies, controlling for the other groups (Table~\ref{tab:shap_anom}). The partial correlation of the embeddings (0.25, 0.14 and 0.08 at 0--10, 10--30 and 30--100\,cm) was lower than that of meteorology (0.45, 0.40 and 0.29), but nevertheless significant at all depths, and decreased with depth in both cases.

To directly test whether the embeddings carry temporal information, we examined how they respond to individual wetting events, which the precipitation forcing already signals to the model. We tested this at the same OOS stations by comparing two sets of heavy-precipitation days: days with an S1 acquisition one to three days after the rain, and days with no new acquisition. For each set, we computed the Shapley values of meteorology and the satellite embeddings, and their pairwise Shapley interaction, which quantifies the information the two share. Dry days with and without a new image served as a reference without rain. Heavy-precipitation days were days with precipitation above the 90th percentile of the station's days with more than 1\,mm, and dry days were days with less than 1\,mm on every day from ten days before to five days after. The selection of the days and the computation are described in Section~\ref{supp:event}. After heavy precipitation, the embedding contribution increased when a new S1 image followed the rain and stayed at the pre-event level without a new image (Figure~\ref{fig:s_event_split}b). Relative to dry days, the new image increased the embedding contribution by 0.016\,m$^3$\,m$^{-3}$ at 0--10\,cm (Figure~\ref{fig:s_event_split}i). The embeddings thus responded to the wetting of the near-surface soil. This information was redundant with the precipitation forcing, as the information shared by the two groups increased by 0.007\,m$^3$\,m$^{-3}$ (Figure~\ref{fig:s_event_split}d, i). At 10--30 and 30--100\,cm, a new image after heavy precipitation changed neither the embedding contribution nor the shared information significantly (Figure~\ref{fig:s_event_split}i).

\subsection{Effective spatial resolution}\label{sec:resolution}

\begin{figure}[H]\centering
\includegraphics[width=\linewidth]{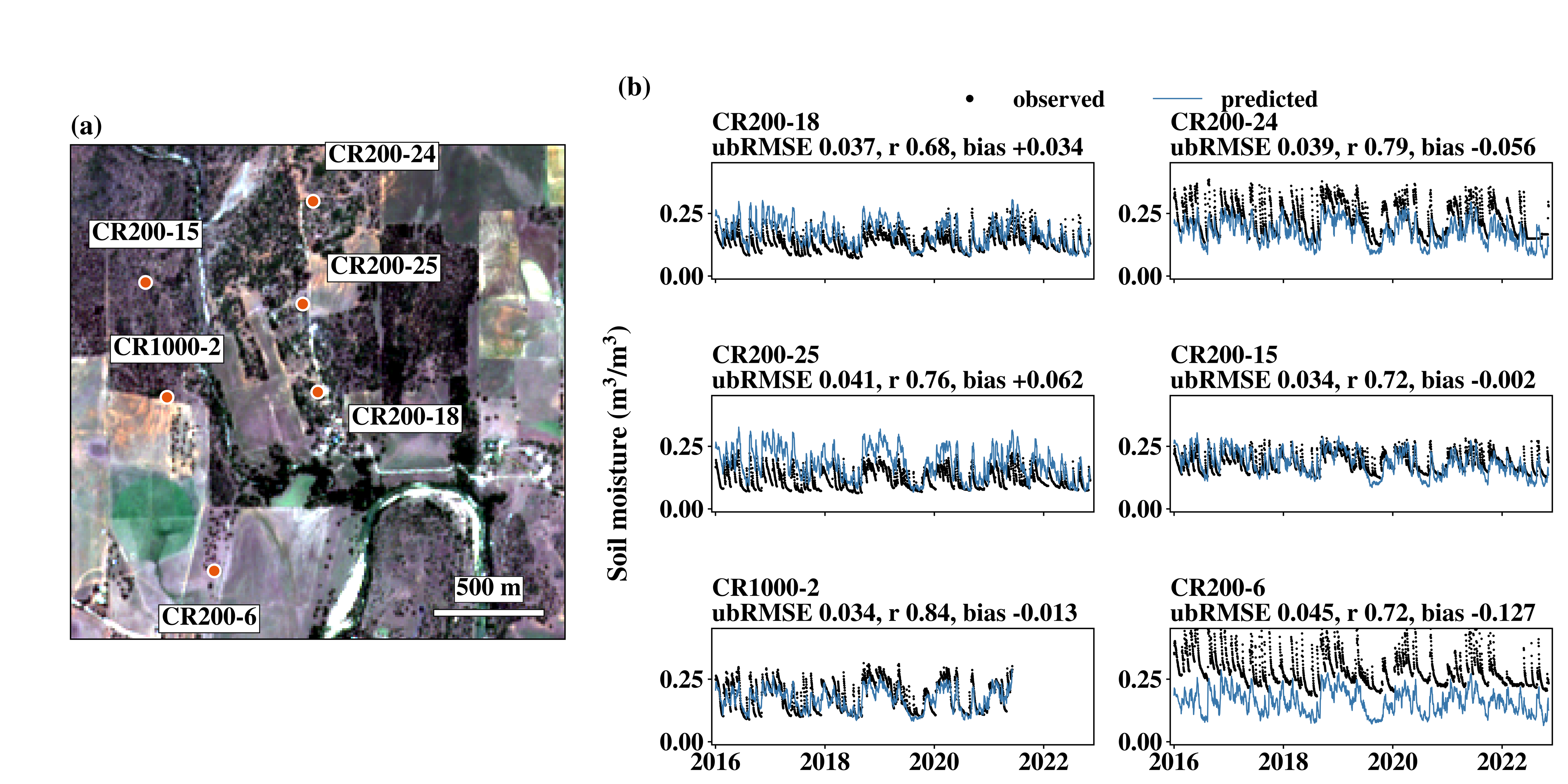}\\[2mm]
\includegraphics[width=\linewidth]{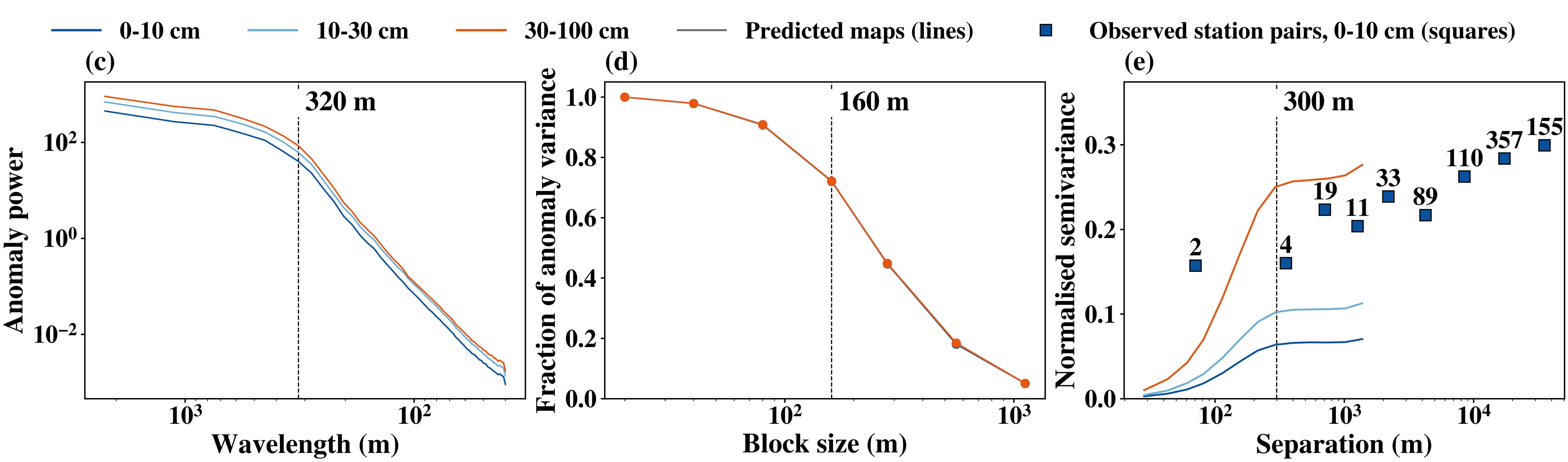}
\caption{Predicted soil moisture within input tiles of the TxSON network in central Texas. (a) S2 true-colour image of the tile around station CR200-18 on 14 July 2018. The orange dots mark the stations. (b) Soil moisture at 0--10\,cm at the stations in (a), 2016--2022. The blue line represents the predicted and the black dots the observed soil moisture. The numbers above each panel give the ubRMSE (m$^3$\,m$^{-3}$), the correlation ($r$) and the bias (m$^3$\,m$^{-3}$), computed on observed days. (c--e) Spatial structure of the daily anomaly maps of all TxSON tiles with OOS stations. An anomaly map is the predicted map of a day minus the time-mean map of the tile. The line colour marks the depth. (c) Radially averaged power spectrum. (d) Fraction of the anomaly variance that remains after averaging the map over square blocks. The lines of the three depths overlap. (e) Normalised semivariance as a function of the distance between two points. The lines represent the predicted maps and the squares the observed anomalies at pairs of stations at 0--10\,cm. The number above each square is the number of station pairs in the distance bin. The dashed lines mark the 320\,m wavelength, twice the 160\,m grid spacing of the embeddings, in (c), the 160\,m block of one embedding grid cell in (d), and the 300\,m separation at which the semivariance of the predicted maps levels off in (e).\label{fig:txson}}
\end{figure}

Although the model produces soil moisture on a 20\,m grid, the nominal grid spacing of a map does not indicate the finest scale at which it carries spatial information \citep{brocca2024actual}. Most predictors are coarser than the output grid, with the embeddings at 160\,m, the soil properties at 30\,m and the meteorological forcing at about 9\,km. We therefore determined the effective resolution of the maps from their spatial structure and compared it with in-situ observations. The test was carried out at the TxSON network in Texas, the only network with several stations within one 2.24\,km input tile. Of its 30 OOS stations, 27 share a tile with at least one other station, with up to six stations per tile spaced 405--936\,m apart (Figure~\ref{fig:txson}). For each TxSON tile, daily 20\,m maps were estimated for 2016--2022, and the values at all station pixels were extracted.

Figure~\ref{fig:txson} shows the tile around station CR200-18 (30.25$^\circ$\,N, 98.70$^\circ$\,W, central Texas), whose six stations lie within a single 2.24\,km input tile. At all six stations, the estimates captured the temporal wetting and drying well, with correlations of 0.68--0.84 and ubRMSE of 0.034--0.045\,m$^3$\,m$^{-3}$ at 0--10\,cm. The mean level, however, varied more among the observed than among the estimated series, resulting in biases from $-$0.127\,m$^3$\,m$^{-3}$ at CR200-6, the consistently wettest station, to +0.062\,m$^3$\,m$^{-3}$ at CR200-25. The estimates therefore reproduced the temporal dynamics but underestimated the spatial contrast in mean soil moisture within the tile.

To determine the effective spatial resolution, we applied three analyses to daily anomaly maps, obtained by removing the time-mean map of each tile, so that only the day-to-day spatial pattern was analysed (Figure~\ref{fig:txson}c--e). The radially averaged power spectrum shows how the anomaly variance is distributed across spatial wavelengths (Figure~\ref{fig:txson}c). Block averaging shows the fraction of anomaly variance retained when the map is averaged over square blocks from 20\,m to the full tile (Figure~\ref{fig:txson}d). The normalised semivariogram shows how the difference between two points increases with their separation (Figure~\ref{fig:txson}e), and was compared with the semivariogram of observed anomalies at pairs of TxSON stations.

The anomaly power decreased steeply at wavelengths below about 300\,m, averaging over 160\,m and 560\,m blocks retained 72\% and 18\% of the anomaly variance, and the semivariance increased up to a separation of about 300\,m before levelling off. We therefore take 300\,m as the effective spatial resolution of the maps. This scale is close to 320\,m, the shortest wavelength that the 160\,m embedding grid can represent, because one wave needs at least one high and one low grid cell. The station observations, however, could not confirm this structure. Within a tile, the estimated contrast between points was about three times smaller than observed, with a normalised semivariance of 0.07 compared with 0.16--0.22 at 0--10\,cm (Figure~\ref{fig:txson}e). Moreover, averaging the estimated map over the whole tile, or averaging the 20\,m inputs before estimation, changed the ubRMSE at the stations by less than 0.001\,m$^3$\,m$^{-3}$. With a single dense network and fewer than 20 station pairs per distance bin below 1.6\,km, the 300\,m effective resolution therefore describes the structure of the maps, not a verified accuracy at that scale. As noted by \citet{brocca2024actual}, verifying fine-scale soil moisture products requires denser in-situ networks than are currently available.

\section{Discussion}\label{sec:discussion}

We estimated soil moisture at 0--10, 10--30 and 30--100 cm from TerraMind embeddings of S1, S2, elevation and land cover, combined with ERA5-Land meteorological forcing, soil properties, SIF and TWSA. The estimates reproduced the temporal dynamics of the observed soil moisture better than the station climatology. Compared with the global products, at 0--10\,cm they had a lower ubRMSE than ERA5-Land, SMAP and GSSM and a ubRMSE similar to that of SoMo.ml. Previous studies reported only marginal improvements from foundation-model embeddings for soil moisture estimation \citep{kontogiorgakis2026sm}, and most geospatial foundation models scarcely exploit temporal information \citep{marsocci2024pangaea}. In contrast, our results indicate that the embeddings encode both spatial and temporal information relevant to soil moisture. The spatial information was site-specific and largely redundant with the static predictors. The temporal information, although weaker than the spatial information, was correlated with soil moisture anomalies at all depths, most strongly near the surface, and registered the surface wetting after heavy precipitation.

\subsection{\texorpdfstring{Depth dependence of the predictor contributions}{Depth dependence of the predictor contributions}}\label{sec:disc_depth}

 The relative effect of temporal and spatial exchange of the ERA5-Land predictors on the ubRMSE reversed between the 0--10\,cm surface layer and the 30--100\,cm deeper layer, with temporal exchange having the larger effect in the surface layer and spatial exchange in the deeper layer. This reversal reflects the depth-dependent response of soil moisture to the meteorological forcing. Near-surface soil moisture responds to individual precipitation and evaporation events within days to weeks, so replacing the timing of these events, as temporal exchange did, removed the information the model needed. Deeper soil moisture integrates the forcing over weeks to months through infiltration, drainage and root water uptake, so its dynamics depend on the long-term local climate, that is, the balance between precipitation and evaporative demand, which only spatial exchange replaced. The meteorological Shapley values support this interpretation, as their partial correlation with the observed soil moisture anomalies decreased with depth, whereas their absolute contribution to the soil moisture estimates remained constant across depths. The ERA5-Land predictors thus provided the model with the timing of precipitation and evaporation events in the surface layer and the long-term balance between precipitation and evaporative demand in the deeper layer.

Further, the increasing effect of the static inputs with depth is consistent with the stronger control of soil texture, topographic position and land-cover type on water storage and drainage in deeper layers, whereas near-surface soil moisture mainly follows recent weather. While SIF and TWSA are physically related to soil moisture through vegetation water stress and terrestrial water storage, their exchange had a small effect on the ubRMSE. This  might be because the relevant vegetation and water-storage information is already captured by the S1 and S2 embeddings and by ERA5-Land. In addition, TWSA is gridded at 0.5$^\circ$ but has an effective spatial resolution of about 300\,km \citep{watkins2015mascons}, too coarse to represent conditions at the station, and with its monthly temporal resolution it possibly could not have added information on daily soil moisture variability.

\subsection{\texorpdfstring{Embeddings as spatial and temporal predictors}{Embeddings as spatial and temporal predictors}}\label{sec:disc_site}\label{sec:disc_temporal}

Unlike for the ERA5-Land predictors, the effect of spatial exchange of the S1 and S2 embeddings on the ubRMSE exceeded that of temporal exchange in all three layers (Figure~\ref{fig:ablation}). The effect of spatial exchange increased from the 0--10\,cm surface layer to the 30--100\,cm deeper layer, similar to the contribution of the static inputs to the soil moisture estimates, whereas the effect of temporal exchange decreased, similar to that of the ERA5-Land predictors. The pairwise Shapley interactions further indicate that the embeddings shared similar information with the static inputs, with the highest overlap with elevation, followed by land cover and soil properties (Figure~\ref{fig:s_int}). A GBRT model, trained independently of the transformer, confirmed this overlap. Adding the embeddings to the meteorological predictors reduced the ubRMSE nearly as much as adding the site maps of soil properties, elevation, land cover and climate class. Adding the embeddings to a model that already included the site maps did not reduce the ubRMSE further (Table~\ref{tab:trees}). This overlap of the S1 and S2 embeddings with elevation and land cover is expected from TerraMind's pretraining, which learned to generate missing modalities, including elevation and land cover, from available ones such as S1 and S2, so that the S1 and S2 embeddings encode information on these site properties. Similar overlaps were reported for the annual embeddings of other geospatial foundation models, as land cover and elevation explained about half of the variance of AlphaEarth embeddings \citep{vanderplas2026neureo}.

Beyond this spatial information, the embeddings contributed to the temporal variability of the estimates, as the anomalies of their Shapley values were significantly correlated with the observed soil moisture anomalies in all three layers, although this correlation decreased with depth (Table~\ref{tab:shap_anom}). The heavy-precipitation event test confirmed this temporal information for individual events, as a new S1 acquisition after heavy precipitation increased the contribution of the embeddings to the estimated soil moisture in the surface layer, but not in the 10--30 and 30--100\,cm layers (Figure~\ref{fig:s_event_split}), consistent with the penetration depth of S1 C-band radar of a few centimetres.

Additionally, the Shapley values at individual stations showed both types of information. At the semi-arid station Kyle Canyon, the embeddings decreased the estimated soil moisture for most of the year, reflecting the site-specific, persistently dry soil moisture conditions, whereas at the humid station ITCSM-09 in Twente, their contribution followed the seasonal cycle and the prolonged dry anomaly of the 2018 drought (Figure~\ref{fig:shap_twente}). These results show that the embeddings encoded spatial information that contributed to the estimates at all depths and temporal information that contributed primarily to the surface layer, which contrasts with previous studies that reported limited value of geospatial foundation models for soil moisture estimation.

 The added value of the embeddings for land-surface process applications depends on three design choices: the embedding, the model with its representation of the embeddings, and the training design. First, the embeddings used here were computed for each S1 and S2 acquisition, which allowed them to register the surface wetting after heavy precipitation. Annual embedding products such as AlphaEarth Foundations \citep{brown2025alphaearth} and TESSERA \citep{feng2025tessera} may add complementary information but summarise a full year of observations and may therefore not resolve within-year changes. Second, the GBRT received a single station-mean embedding reduced to 20 principal components and could therefore use the embeddings only as spatial information, whereas the transformer received the embedding of every acquisition in the preceding year and could also use their changes over time. The GBRT further took soil moisture memory from hand-crafted indicators such as precipitation sums over 1--365 days, whereas the transformer learned it from both the daily meteorology and the sequence of satellite embeddings. Third, because ERA5-Land is nearly continuous whereas satellite acquisitions are irregular and often cloud-affected, a model can fit the temporal dynamics from meteorology alone and use the embeddings as auxiliary information, as the GBRT did. To prevent this, every predictor group was randomly removed during training of the transformer, so that the model also had to estimate soil moisture with missing information, for instance from the embeddings and static predictors alone when the meteorology was absent. This training design might have led the transformer to learn temporal information from the embeddings, whereas the GBRT was never trained with a predictor group missing. \citet{kontogiorgakis2026sm} also trained a random forest with daily ERA5-Land variables over a lookback window of up to 20 days, including the ERA5-Land soil water content at 0--7\,cm, which provided soil moisture memory, and with embeddings of Prithvi, a different geospatial foundation model, averaged over the image patch, without removing any predictor group during training, so that the model was never forced to learn from the sparse satellite embeddings. They further tested whether the embeddings added skill beyond spectral indices derived from the same satellite imagery. Thus, conclusions on the value of foundation-model embeddings for land-surface processes such as soil moisture depend on the embedding, the model and the training design.

\subsection{\texorpdfstring{Limitations}{Limitations}}\label{sec:disc_caveats}

Our interpretation of how the model exploits the embeddings relies largely on Shapley values, which warrant caution in two respects. First, Shapley values characterise how the model utilises its predictors and can be evaluated against physical understanding, such as the increasing contribution of site information and the decreasing share of ERA5-Land meteorology with depth, but they do not quantify the degree to which each process controls soil moisture. A meteorological share of 16--23\,\% therefore does not imply that weather accounts for only this fraction of soil moisture variability. Second, Shapley values require model evaluations with predictor groups absent, and their values depend on how absence is defined \citep{covert2021removal}. Here, absence was implemented by setting the tokens of a group to zero and masking them from attention, as in predictor dropout, so that every combination of groups corresponded to an input state encountered during training. Since ERA5-Land was dropped with a probability of 0.5 and the embeddings and each static predictor with 0.3, the model learned to compensate for the absence of each group to a different extent, and the Shapley shares therefore partly reflect these training choices.

Further limitations concern the spatial mismatch between the point observations and the pixel estimates, issues regarding frozen and snow-covered soils, and the spatial coverage of the training stations. The model was trained and evaluated against in-situ sensors, which measure soil moisture at a single point, whereas each estimate represents an area of about 300\,m by 300\,m, within which soil moisture varies with soil, vegetation and topography. The ubRMSE therefore includes the representativeness error of the point observations with respect to the pixel average and the errors of the sensors, in addition to the error of the model \citep{crow2012upscaling, gruber2020validation}. The largest errors occurred at snow-dominated mountain stations, many of them in the SNOTEL network, where the effects of snow, elevation, climate and the sensors could not be separated. Two issues might have limited the estimates at these stations: (a) in-situ sensors measure only the liquid water content, so the observed soil moisture decreased when the soil froze \citep{dorigo2013qc}, which the model could not reproduce from its predictors, and (b) the S1 and S2 embeddings might represent snow or frozen ground rather than the soil moisture underneath. The training stations are concentrated in North America and Europe, and we did not evaluate the estimates in regions with few or no stations, such as the tropics, Africa and large parts of Asia.

\subsection{Applicability of TerraMind embeddings}\label{sec:disc_applic}

 Our results point to three practical advantages of geospatial foundation-model embeddings for land-surface applications such as soil moisture estimation. First, the embeddings simplify the use of satellite data as predictors, because they replace the retrieval steps usually needed to derive soil moisture from S1 backscatter, such as correcting for vegetation and surface roughness, normalising the incidence angle or applying change detection, as well as the choice of spectral indices from S2, and require only analysis-ready inputs such as the S1 RTC and S2 L2A products. Because their information overlaps with that of the site maps, they could also substitute for soil, elevation and land-cover maps where these are unavailable. Second, the embeddings enable spatial downscaling. In this study, the meteorological forcing was identical for all locations within an ERA5-Land grid cell of about 9 km, so any spatial variation of the estimates within a cell came from the embeddings or the site maps, and the estimated maps resolved soil moisture patterns down to about 300 m. Third, per-acquisition embeddings allow changes of the land surface to be tracked over time, provided that the model is designed and trained to use them.

\section{Outlook}\label{sec:outlook}

Four directions for future research emerge from this study. First, the time-varying land-surface information in per-acquisition embeddings may also benefit the estimation of processes coupled to soil moisture, in particular evapotranspiration and carbon uptake. Training the same framework on eddy-covariance flux observations would test whether the embeddings add information beyond meteorology for these fluxes. Second, a systematic comparison of geospatial foundation-model embeddings is needed to determine whether embeddings that summarise observations over different time scales provide complementary information for soil moisture and other dynamic land-surface variables. Such a comparison should include per-acquisition embeddings, embeddings of monthly image time series such as OlmoEarth \citep{herzog2025olmoearth}, and annual products such as AlphaEarth Foundations \citep{brown2025alphaearth} and TESSERA \citep{feng2025tessera}, and should test at which time scales, from individual acquisitions to seasons and years, each type adds information beyond meteorology and static maps. Third, foundation models that incorporate additional observations could improve both the temporal and the spatial representation of soil moisture \citep{yu2026ecohydro}. Passive microwave observations respond directly to near-surface soil moisture and may better capture its temporal dynamics, whereas fine-resolution land surface temperature from ECOSTRESS (about 70\,m), which reflects evaporative cooling, may resolve soil moisture variability at finer spatial scales \citep{fisher2020ecostress}. Fourth, the spatial detail of fine-resolution soil moisture estimates, including those presented here, remains difficult to verify. This requires denser in-situ networks or spatially distributed reference data, for example from cosmic-ray neutron sensors with footprints of a few hundred metres or from airborne campaigns, as also noted by \citet{brocca2024actual}. Such data exist but are dispersed across individual networks and campaigns. Compiling them into a harmonised database, as ISMN has done for point observations, would enable the systematic evaluation of fine-scale soil moisture estimates.

\section{Conclusions}\label{sec:conclusions}

 In this study, we estimated daily root-zone soil moisture at 0--10, 10--30 and 30--100\,cm with TerraMoisture, a transformer trained on global in-situ observations. The model combines per-acquisition TerraMind embeddings of S1, S2, elevation and land cover with ERA5-Land meteorology, soil properties, SIF and TWSA. Accuracy was similar at new stations (OOS), in new years (OOT) and at new stations in new years (OOST), with a median ubRMSE between 0.043 and 0.049\,m$^3$\,m$^{-3}$ across depths and sets. At all depths, the estimates had a smaller bias than ERA5-Land, and at 0--10\,cm they had a lower ubRMSE than ERA5-Land, SMAP and GSSM and a ubRMSE similar to that of SoMo.ml. Unlike previous studies that reported only marginal gains from foundation-model embeddings for soil moisture, input-exchange experiments and Shapley values showed that the embeddings carried both spatial and temporal information relevant to soil moisture estimation. We argue that the extent to which the information in the embeddings is exploited depends on the choice of embedding, the model employed and the training design. The input-exchange experiments and Shapley values indicated that the information the model derived from meteorology changed with depth, from the timing of precipitation and evaporation events, which control wetting and drying in the 0--10\,cm layer, to the long-term balance between precipitation and evaporative demand, which controls soil moisture dynamics in the 30--100\,cm layer. Further, the contribution of elevation, land cover and soil properties increased with depth. This is consistent with deeper soil moisture being buffered against short-term weather and controlled by the long-term climate, soil texture, topography and land cover through water storage and drainage. The spatial information of the embeddings overlapped with soil, elevation and land-cover maps, so the embeddings could substitute for such maps where these are unavailable. The temporal information was weaker than the spatial information but significantly correlated with soil moisture anomalies, mostly near the surface, and registered near-surface wetting after heavy precipitation. This is consistent with the sensitivity of S1 C-band backscatter to the water content of the near-surface soil and the canopy. Foundation-model embeddings describe both site properties and temporal changes in the land-surface state, and might benefit the estimation of other land-surface variables, such as evapotranspiration.

\section*{Data availability}

The in-situ soil moisture observations are available from ISMN (\url{https://ismn.earth}), ICOS (\url{https://www.icos-cp.eu}) and AmeriFlux (\url{https://ameriflux.lbl.gov}). ERA5-Land is available from the Copernicus Climate Data Store, the S1 RTC and S2 L2A products from the Microsoft Planetary Computer, TROPOSIF from ESA and the GRACE/GRACE-FO mascons from NASA JPL.

\section*{Code availability}

The TerraMoisture code for model training and inference is available at \url{https://github.com/prajzwal08/terramoisture}. The scripts used to prepare the input data are included for reference. The repository also provides a sample dataset with the trained model weights and a Google Colab notebook (\url{https://colab.research.google.com/github/prajzwal08/terramoisture/blob/main/notebooks/01_sample_data.ipynb}) that runs the model on the sample data. An interactive dashboard that shows the estimated and observed soil moisture at the Dutch in-situ stations is available at \url{https://terramoisture.streamlit.app}.

\section*{CRediT authorship contribution statement}
\textbf{Prajwal Khanal}\,: Conceptualization, Methodology, Software, Formal analysis, Investigation, Data curation, Visualization, Writing (original draft). \textbf{Yijian Zeng}\,: Conceptualization, Supervision, Writing (review \& editing). \textbf{Joost Beckers}\,: Supervision, Writing (review \& editing). \textbf{Jiangtao Cai}\,: Writing (review \& editing). \textbf{Zhongbo Su}\,: Conceptualization, Supervision, Writing (review \& editing).

\section*{Declaration of competing interest}
The authors declare no known competing financial interests or personal relationships that could have appeared to influence the work reported in this paper.

\section*{Acknowledgements}
This work is supported by the Netherlands Organisation for Scientific Research (NWO), WUNDER project (\url{https://doi.org/10.61686/NFMNQ33870}). The computations were carried out on the Dutch national supercomputer Snellius, supported by SURF (grant EINF-17723, MultiModal deep learning of soil moisture, water, energy and carbon fluxes at high spatial resolution). We thank Ashok Dahal and Sagun Rupakheti (University of Twente) for discussions that helped shape the model architecture.

\section*{Declaration of generative AI usage}
During the preparation of this work the authors used Claude Code to write and debug code for data processing, model training, evaluation and figures, and to improve the grammar and structure of the text. The authors designed the study, directed and verified all code and results, and take full responsibility for the content of the publication.

\bibliographystyle{elsarticle-harv}
\bibliography{refs}

\clearpage
\section*{Supplementary material}\label{supp:start}
\newcounter{suppsec}
\renewcommand{\thesuppsec}{S\arabic{suppsec}}
\renewcommand{\thefigure}{\thesuppsec.\arabic{figure}}
\renewcommand{\thetable}{\thesuppsec.\arabic{table}}
\renewcommand{\theHfigure}{supp.\thefigure}
\renewcommand{\theHtable}{supp.\thetable}
\newcommand{\suppsection}[2]{\FloatBarrier\refstepcounter{suppsec}\subsection*{\thesuppsec\quad #1}\label{#2}%
  \setcounter{figure}{0}\setcounter{table}{0}}
\showfigstrue

\suppsection{TerraMind embeddings of a TxSON tile}{supp:embed}
{\renewcommand{\figmaxh}{0.68}\begin{figure}[!htbp]\centering
\includegraphics[width=\linewidth,height=\figmaxh\textheight,keepaspectratio]{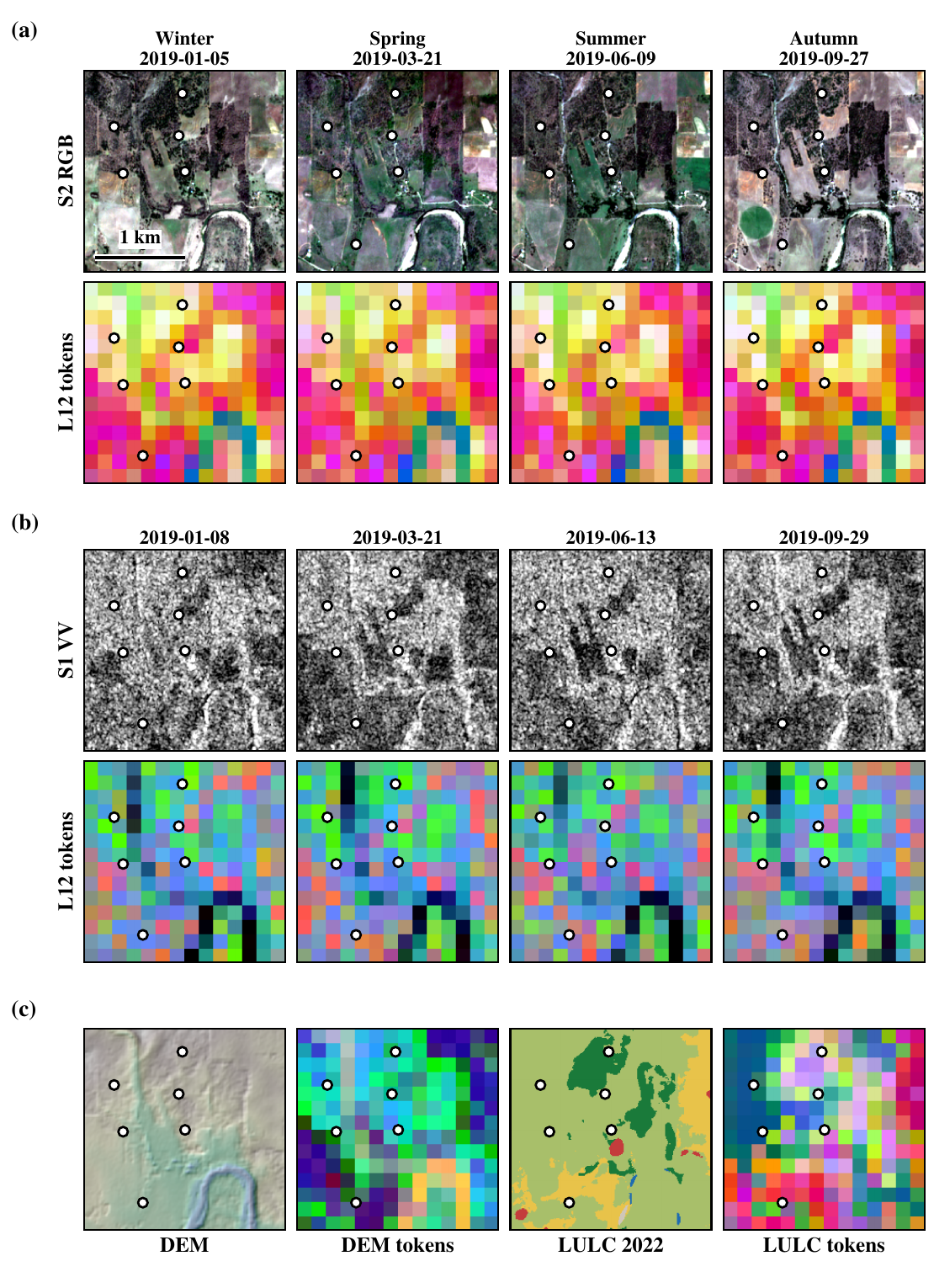}
\caption{TerraMind embeddings of the input tile around station CR200-18 at the TxSON network in central Texas. (a) S2 true-colour images on four dates in 2019 and the final-layer embeddings of the same acquisitions. (b) S1 VV backscatter of the ascending pass closest to each S2 date and its embeddings. (c) Elevation and land-cover maps and their embeddings. Each embedding map shows the 160\,m patches of the tile. The 768 dimensions of each patch embedding were reduced to three by a principal component analysis (PCA) and shown as red, green and blue. One PCA was fitted per row across all its maps, so colours can be compared within a row but not between rows. Each map was centred on its own mean, so the colours show differences between patches within the tile on that date. The white dots mark the stations.\label{fig:s_embed_txson}}\end{figure}}

\suppsection{Station data and station sets}{supp:stations}

\begin{figure}[!htbp]\centering
\includegraphics[width=\linewidth,height=\figmaxh\textheight,keepaspectratio]{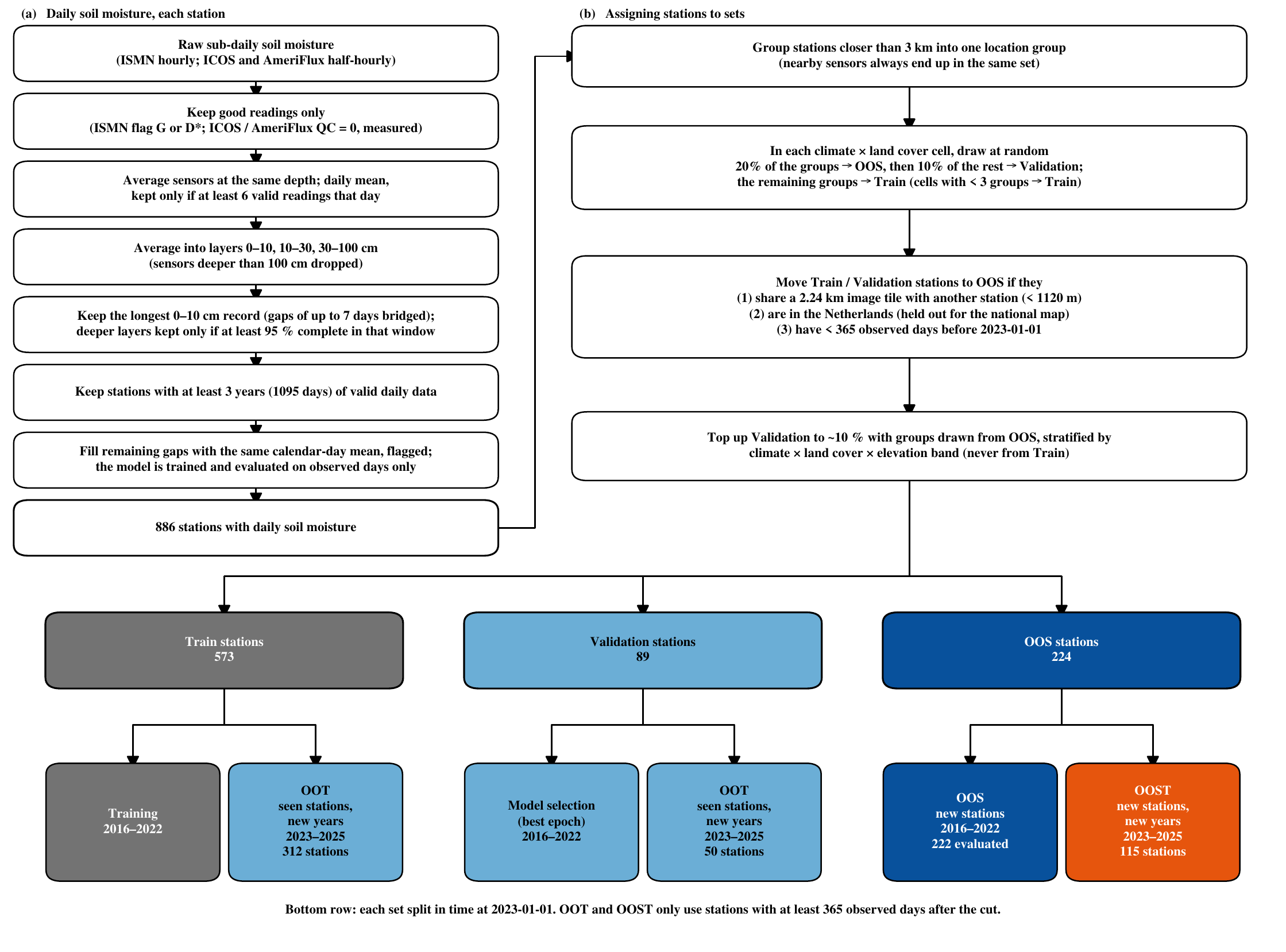}
\caption{Processing of the in-situ soil moisture observations and assignment of stations to sets.
(a) Quality control, daily aggregation, depth layers, record trimming and gap filling applied to each
station. (b) Grouping of stations within 3\,km, stratified random assignment to the training,
validation and spatial hold-out (OOS) sets, rules that move stations to the spatial hold-out set, and
the split in time at 1 January 2023 that defines the temporal (OOT) and spatio-temporal (OOST)
hold-out sets.\label{fig:s_processing}}\end{figure}

\begin{figure}[!htbp]\centering
\includegraphics[width=\linewidth,height=\figmaxh\textheight,keepaspectratio]{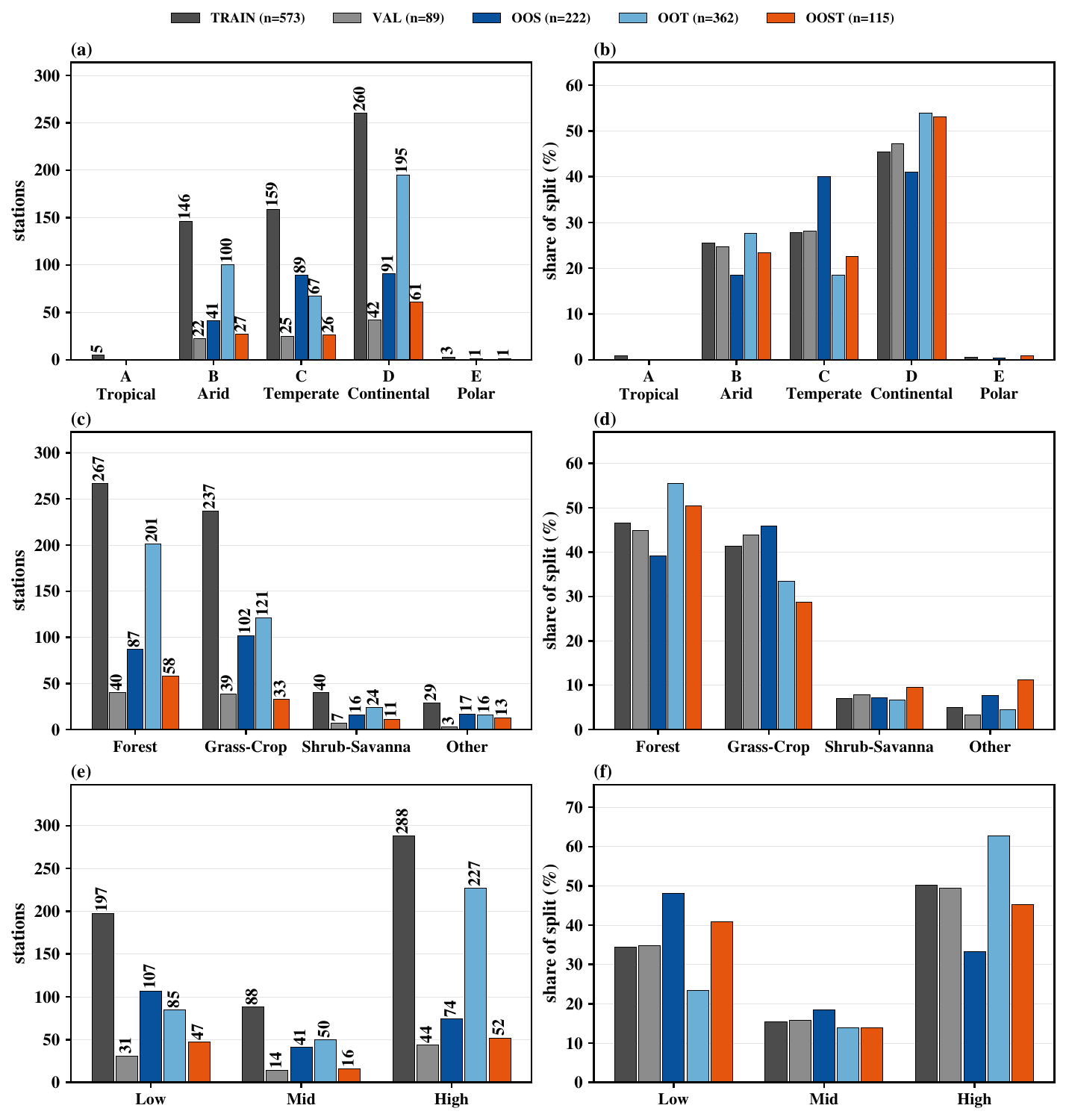}
\caption{Representativeness of the station sets. Panels (a, c, e) show the number of stations and panels
(b, d, f) the share of each set by K\"oppen climate class (a, b), grouped IGBP land-cover class (c, d) and
elevation class (e, f), for the training (TRAIN), validation (VAL), spatial hold-out (OOS), temporal
hold-out (OOT) and spatio-temporal hold-out (OOST) sets. The elevation classes are low (below 500\,m),
mid (500--1500\,m) and high (1500\,m and above).}\end{figure}

\suppsection{Model training}{supp:training}

\begin{figure}[!htbp]\centering
\includegraphics[width=\linewidth,height=\figmaxh\textheight,keepaspectratio]{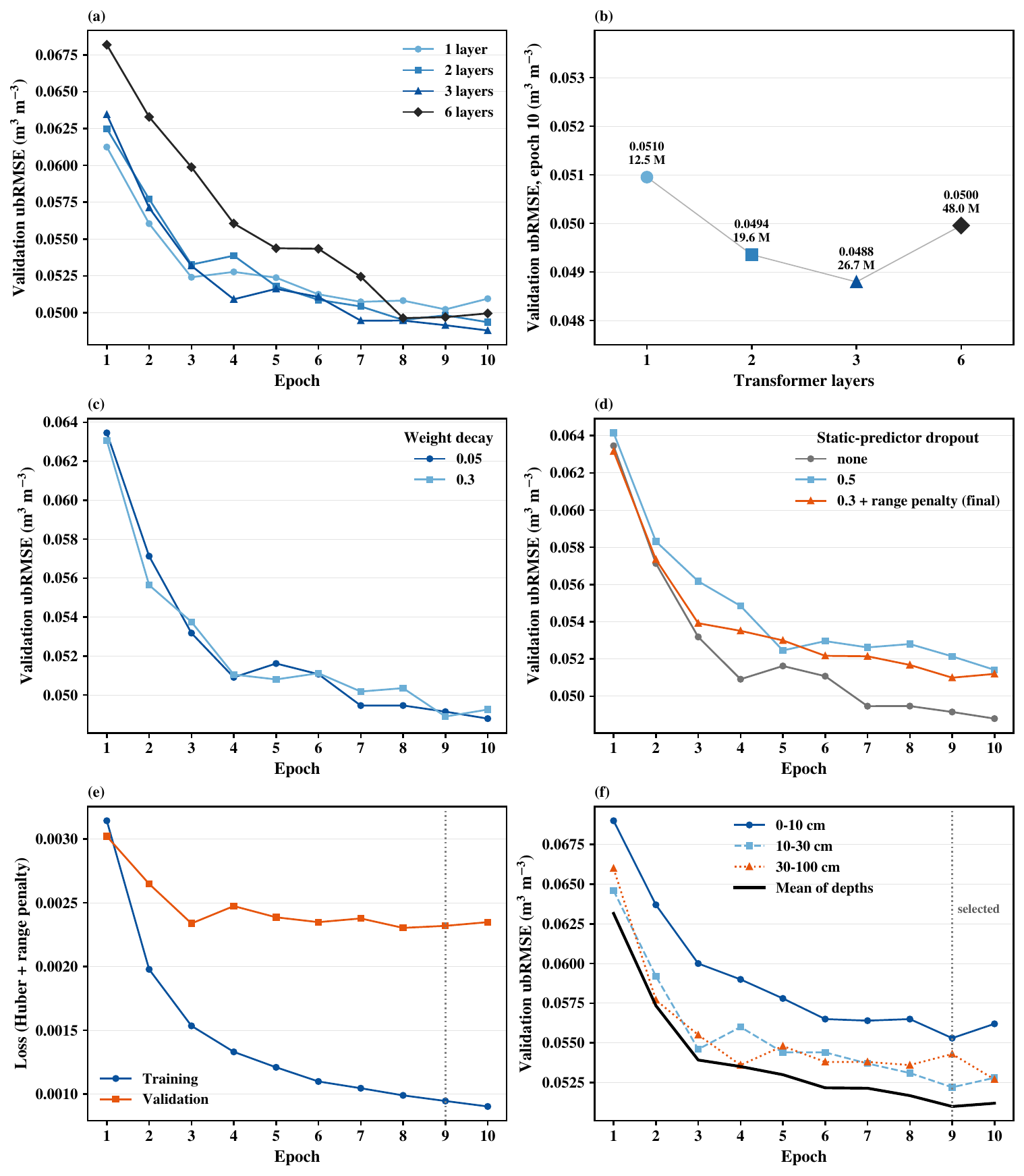}
\caption{Hyperparameter tuning and training of the final model. Panels (a), (c) and (d) show the
validation unbiased RMSE, averaged over the three depths, per epoch for one, two, three and six
transformer layers (a), for a weight decay of 0.05 and 0.3 (c), and for no dropout of the static
predictors, a dropout of 0.5, and a dropout of 0.3 with the range penalty of the final model (d).
Panel (b) shows the validation unbiased RMSE at epoch 10 and the number of trainable parameters
against the number of layers. Panels (e) and (f) show the training and validation loss and the
validation unbiased RMSE per depth of the final model, and the dotted line marks the selected epoch.
The six-layer run used a learning-rate warm-up of 1000 steps instead of 200.\label{fig:s_tuning}}\end{figure}

\suppsection{Accuracy of the model}{supp:accuracy}

\begin{table}[!htbp]
\centering
\caption{Accuracy of the final model for the validation set (VAL) and the OOS, OOT and OOST hold-out sets at each depth. Stations is the number of stations and days the number of station-days. The standard deviation of the observations ($\sigma_\mathrm{obs}$), ubRMSE, squared Pearson correlation ($r^2$), NSE, anomaly NSE (NSE$_\mathrm{anom}$) and the share of the squared bias in the mean squared error (Bias$^2$/MSE) are medians across stations, and RMSE, bias and Pearson correlation ($R$) are means across stations. $\sigma_\mathrm{obs}$, RMSE, ubRMSE and bias are in m$^3$\,m$^{-3}$.}
\label{tab:metrics}
\footnotesize\setlength{\tabcolsep}{3pt}
\resizebox{\linewidth}{!}{%
\begin{tabular}{@{}llrrrrrrrrrrr@{}}
\toprule
Set & Depth (cm) & Stations & Days & $\sigma_\mathrm{obs}$ & ubRMSE & RMSE & Bias & Bias$^2$/MSE & $R$ & $r^2$ & NSE & NSE$_\mathrm{anom}$ \\
\midrule
VAL & 0--10 & 89 & 173599 & 0.082 & 0.051 & 0.074 & $-0.001$ & 0.38 & 0.75 & 0.59 & $0.24$ & $0.55$ \\
 & 10--30 & 69 & 137698 & 0.071 & 0.049 & 0.078 & $0.010$ & 0.46 & 0.73 & 0.56 & $-0.03$ & $0.49$ \\
 & 30--100 & 56 & 107110 & 0.062 & 0.050 & 0.087 & $0.015$ & 0.52 & 0.63 & 0.46 & $-0.17$ & $0.33$ \\
\addlinespace
OOS & 0--10 & 221 & 358208 & 0.068 & 0.048 & 0.075 & $-0.015$ & 0.40 & 0.72 & 0.57 & $0.09$ & $0.51$ \\
 & 10--30 & 144 & 222190 & 0.062 & 0.045 & 0.073 & $-0.001$ & 0.41 & 0.69 & 0.53 & $-0.05$ & $0.44$ \\
 & 30--100 & 119 & 185322 & 0.046 & 0.043 & 0.092 & $-0.013$ & 0.66 & 0.60 & 0.43 & $-1.46$ & $0.18$ \\
\addlinespace
OOT & 0--10 & 362 & 355556 & 0.078 & 0.046 & 0.057 & $-0.007$ & 0.15 & 0.76 & 0.64 & $0.49$ & $0.61$ \\
 & 10--30 & 316 & 315759 & 0.071 & 0.043 & 0.053 & $-0.003$ & 0.15 & 0.76 & 0.63 & $0.51$ & $0.61$ \\
 & 30--100 & 262 & 264900 & 0.063 & 0.044 & 0.055 & $-0.004$ & 0.19 & 0.70 & 0.57 & $0.37$ & $0.54$ \\
\addlinespace
OOST & 0--10 & 114 & 113820 & 0.072 & 0.049 & 0.079 & $-0.021$ & 0.40 & 0.75 & 0.62 & $0.20$ & $0.55$ \\
 & 10--30 & 94 & 94957 & 0.066 & 0.046 & 0.073 & $-0.003$ & 0.43 & 0.74 & 0.61 & $0.08$ & $0.54$ \\
 & 30--100 & 79 & 81194 & 0.059 & 0.044 & 0.092 & $-0.029$ & 0.68 & 0.67 & 0.51 & $-1.00$ & $0.34$ \\
\bottomrule
\end{tabular}}
\end{table}

\begin{figure}[!htbp]\centering
\includegraphics[width=\linewidth,height=\figmaxh\textheight,keepaspectratio]{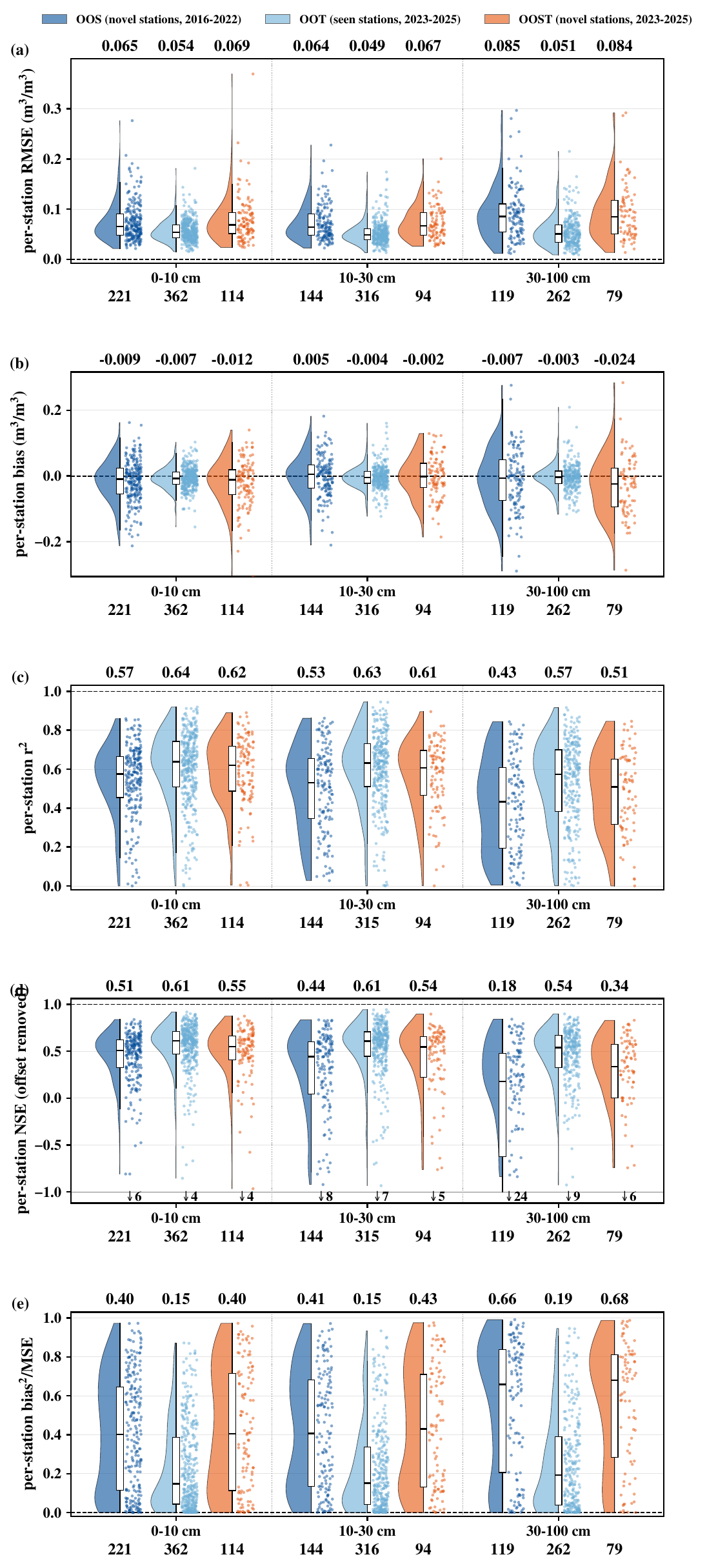}
\caption{Further accuracy metrics per station at 0--10, 10--30 and 30--100\,cm for the spatial
(OOS), temporal (OOT) and spatio-temporal (OOST) hold-out sets. The panels show the RMSE (a), the
bias (b), the squared Pearson correlation $r^2$ (c), the Nash--Sutcliffe efficiency of anomalies (d)
and the share of the squared bias in the mean squared error, bias$^2$/MSE (e), whose remainder is the
share of ubRMSE$^2$. The layout is as in Figure~\ref{fig:ubrmse}, and values below the lower axis
limit are shown at the bottom.\label{fig:s_metrics}}\end{figure}

\begin{figure}[!htbp]\centering
\begin{tabular}{@{}c@{\hspace{2mm}}c@{}}
\textbf{(a)} & \textbf{(d)}\\[-1mm]
\includegraphics[width=0.42\linewidth]{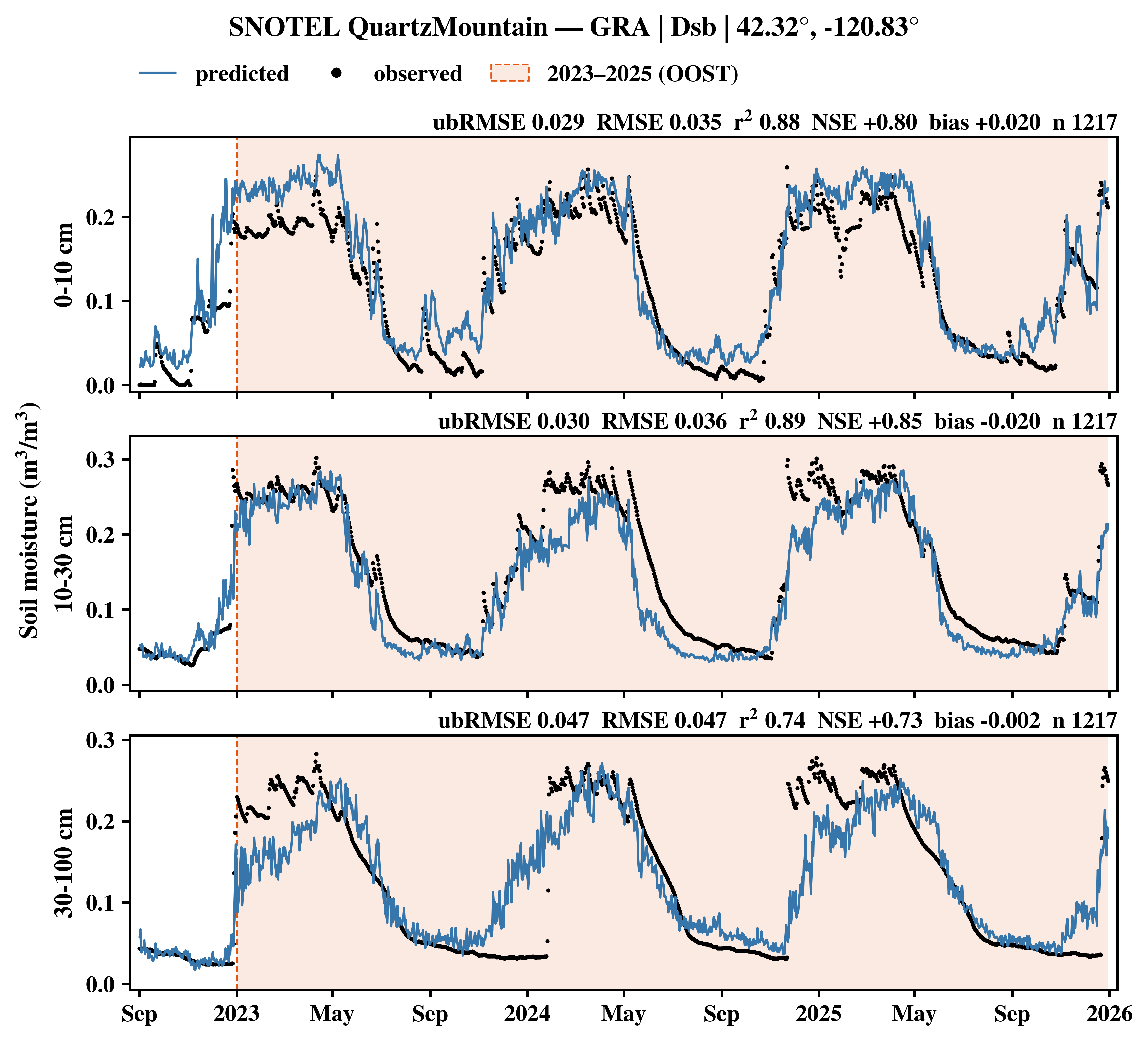} &
\includegraphics[width=0.42\linewidth]{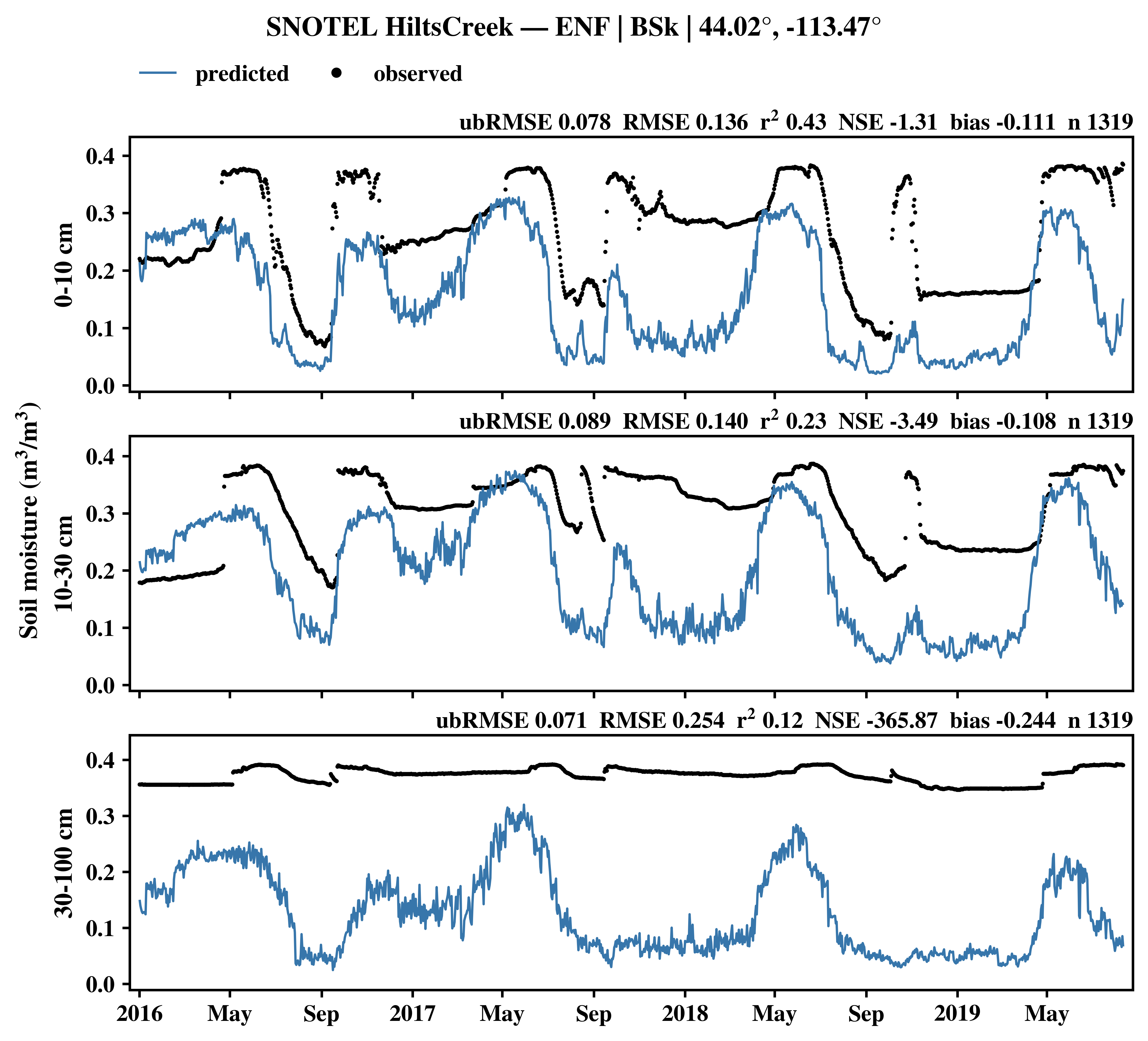}\\
\textbf{(b)} & \textbf{(e)}\\[-1mm]
\includegraphics[width=0.42\linewidth]{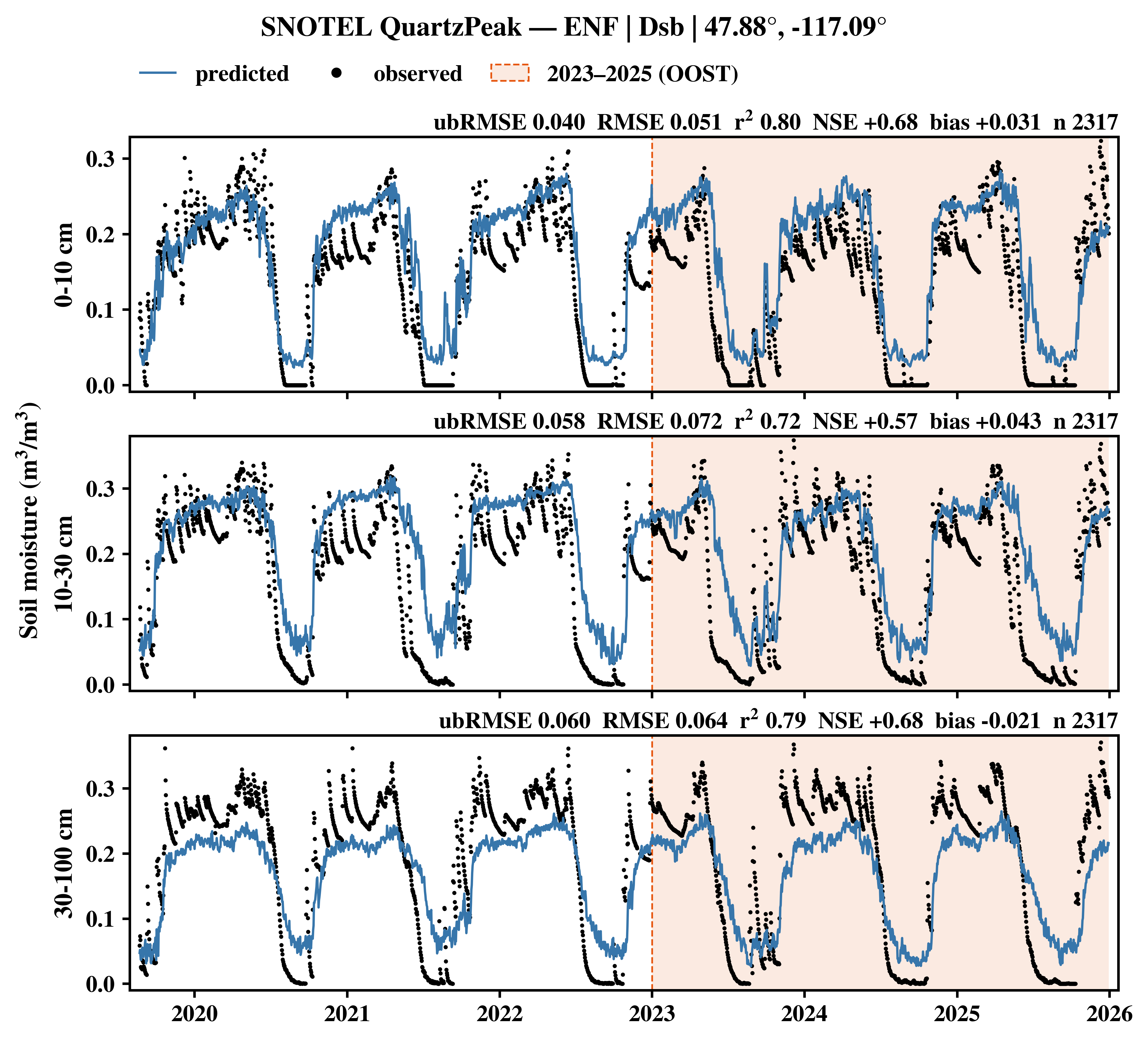} &
\includegraphics[width=0.42\linewidth]{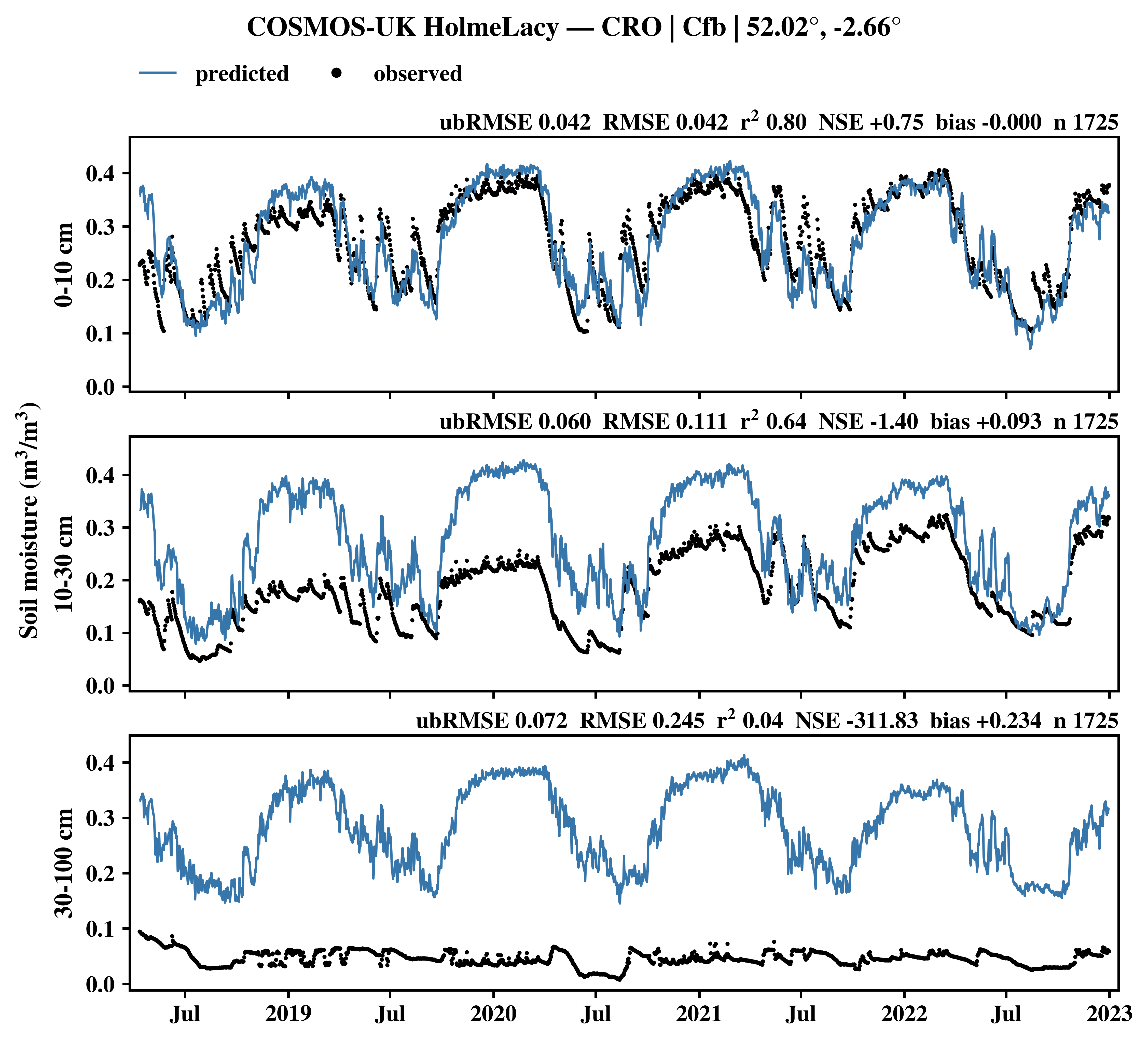}\\
\textbf{(c)} & \textbf{(f)}\\[-1mm]
\includegraphics[width=0.42\linewidth]{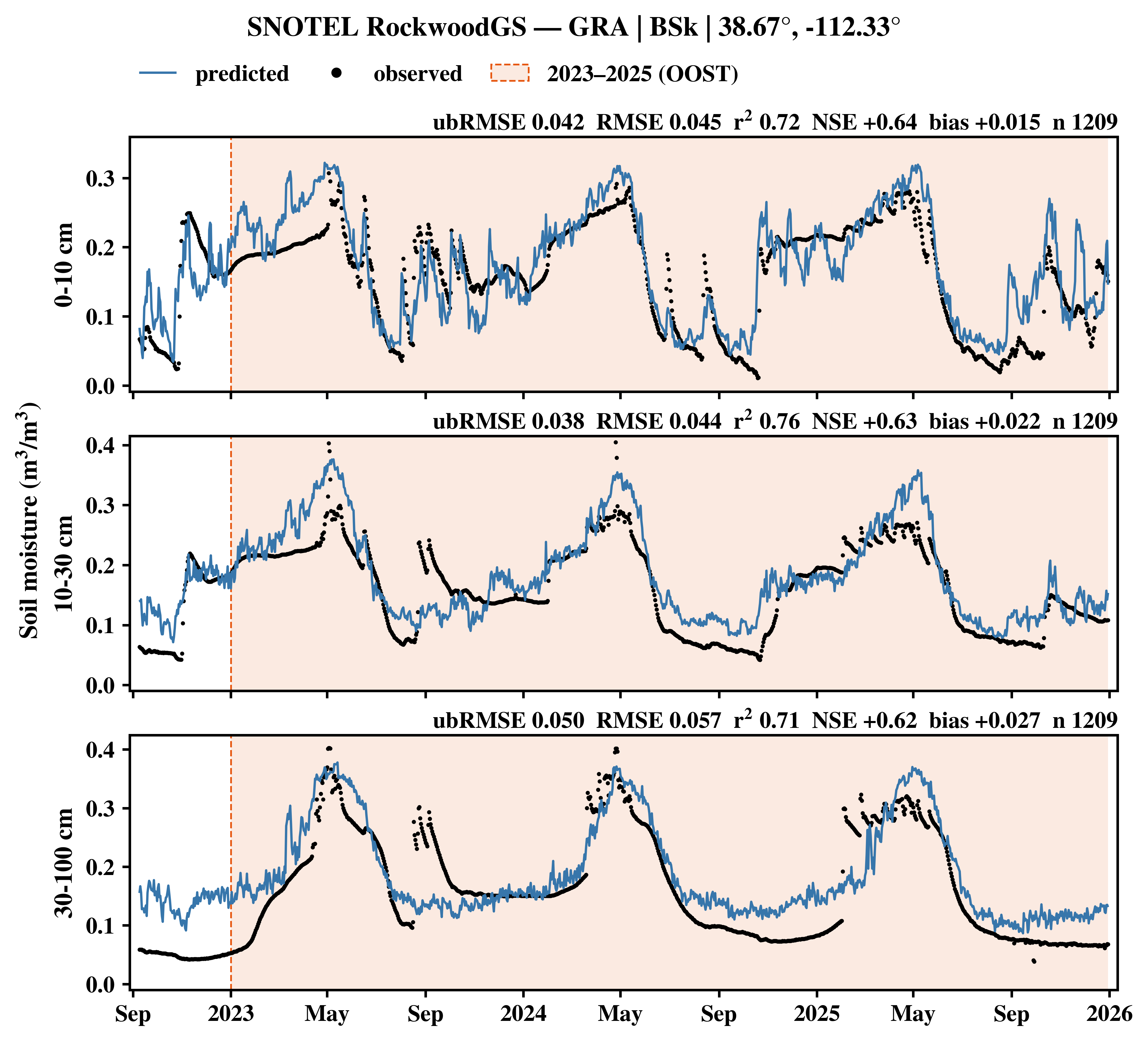} &
\includegraphics[width=0.42\linewidth]{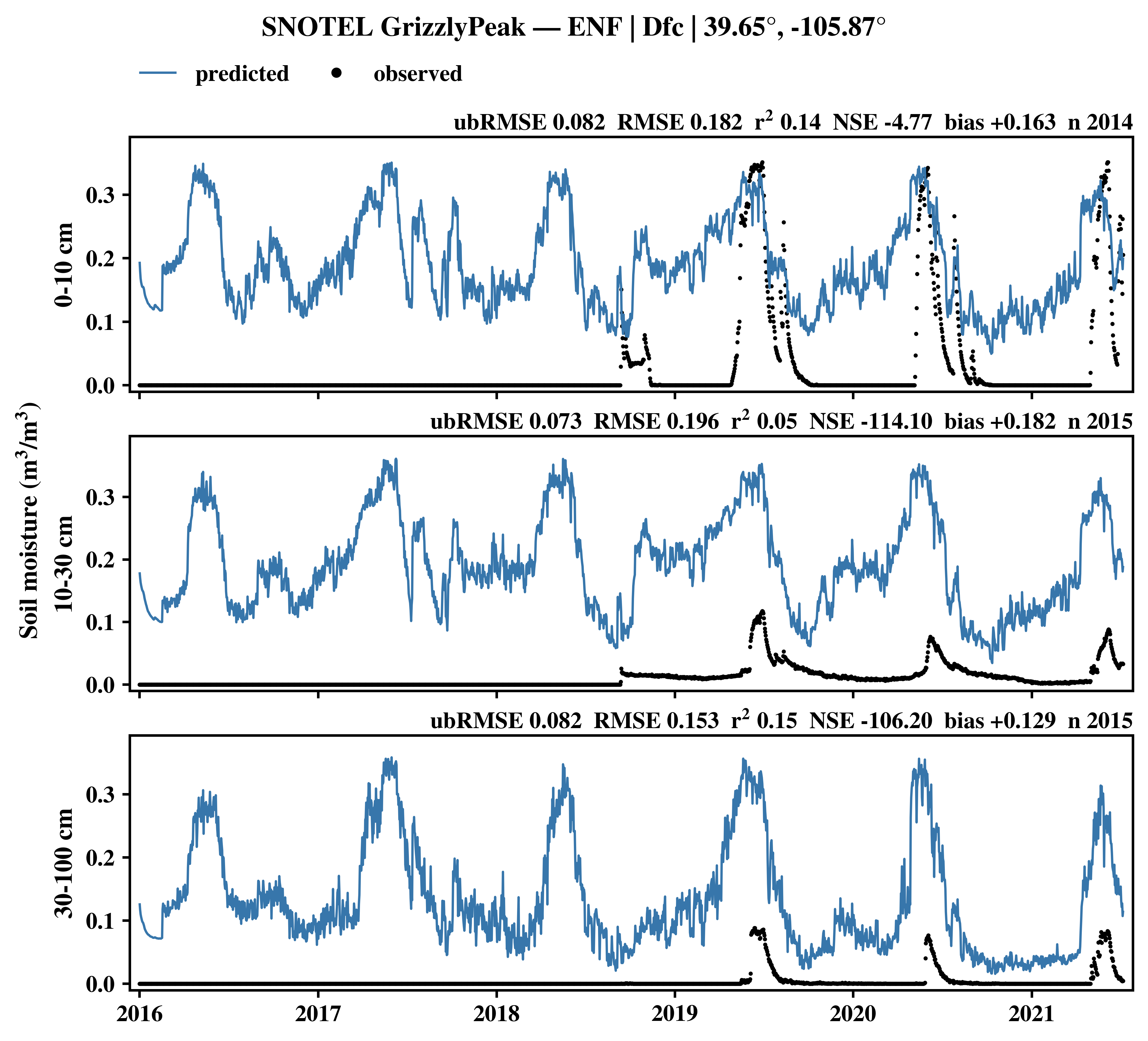}
\end{tabular}
\caption{Estimated (line) and observed (dots) soil moisture at 0--10, 10--30 and 30--100\,cm, from top to bottom in each panel, at the spatial hold-out stations with the highest (a--c) and the lowest (d--f) Nash--Sutcliffe efficiency averaged over the three depths. Only stations with at least 100 observed days at every depth were considered. The station, land cover, climate and metrics are given above each panel, and shading marks 2023--2025.}
\end{figure}

\begin{figure}[!htbp]\centering
\includegraphics[width=\linewidth,height=\figmaxh\textheight,keepaspectratio]{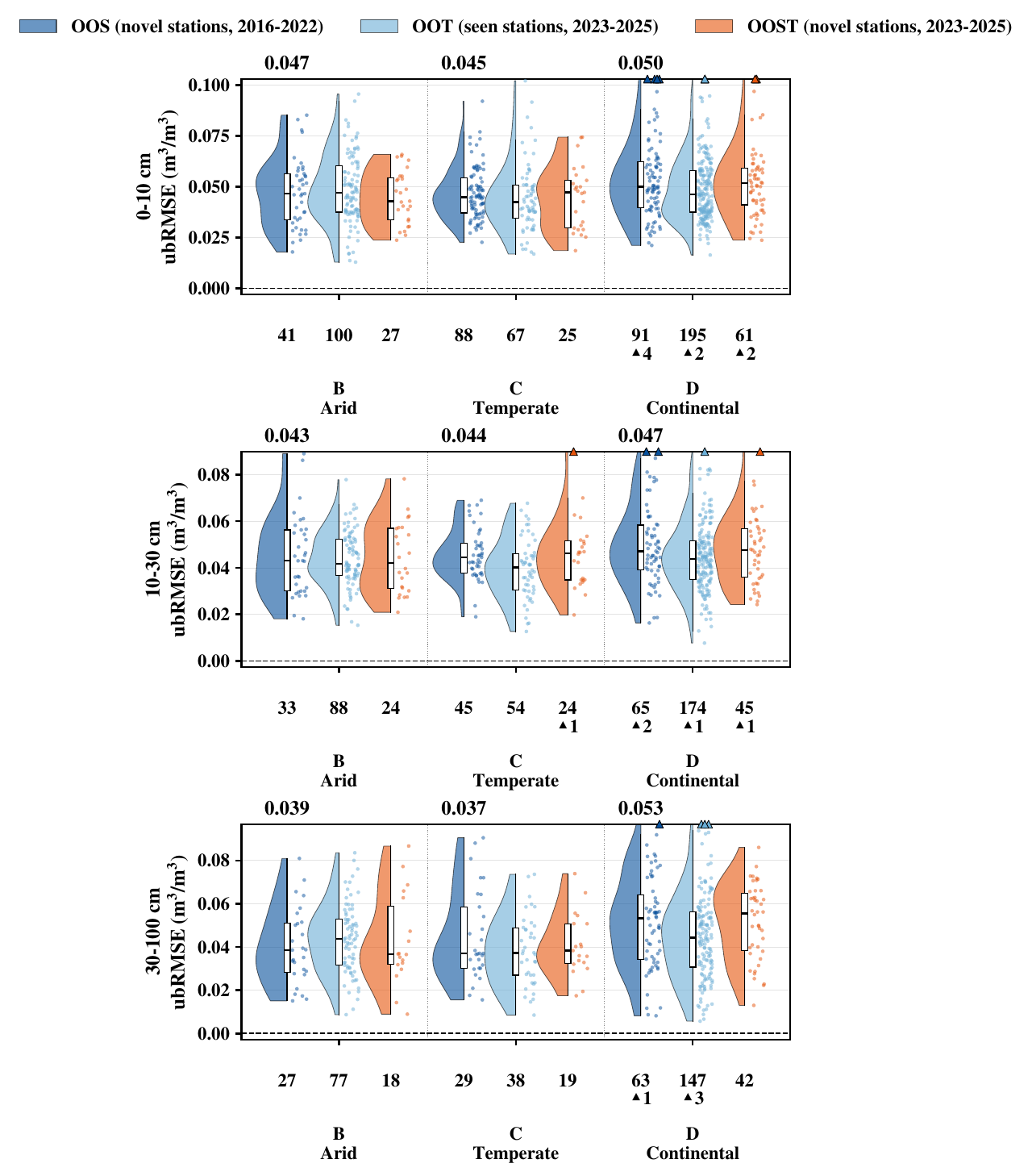}
\caption{Per-station unbiased RMSE by K\"oppen climate class (B arid, C temperate, D continental)
for the three hold-out sets, shown as raincloud plots as in Figure~\ref{fig:ubrmse}. The panels show 0--10, 10--30 and 30--100\,cm from top to bottom. The numbers above give the median in the spatial hold-out set and the numbers below the number of stations. Triangles mark stations above the axis. The polar class (E) is not shown.\label{fig:s_kg}
}\end{figure}

\begin{figure}[!htbp]\centering
\includegraphics[width=\linewidth,height=\figmaxh\textheight,keepaspectratio]{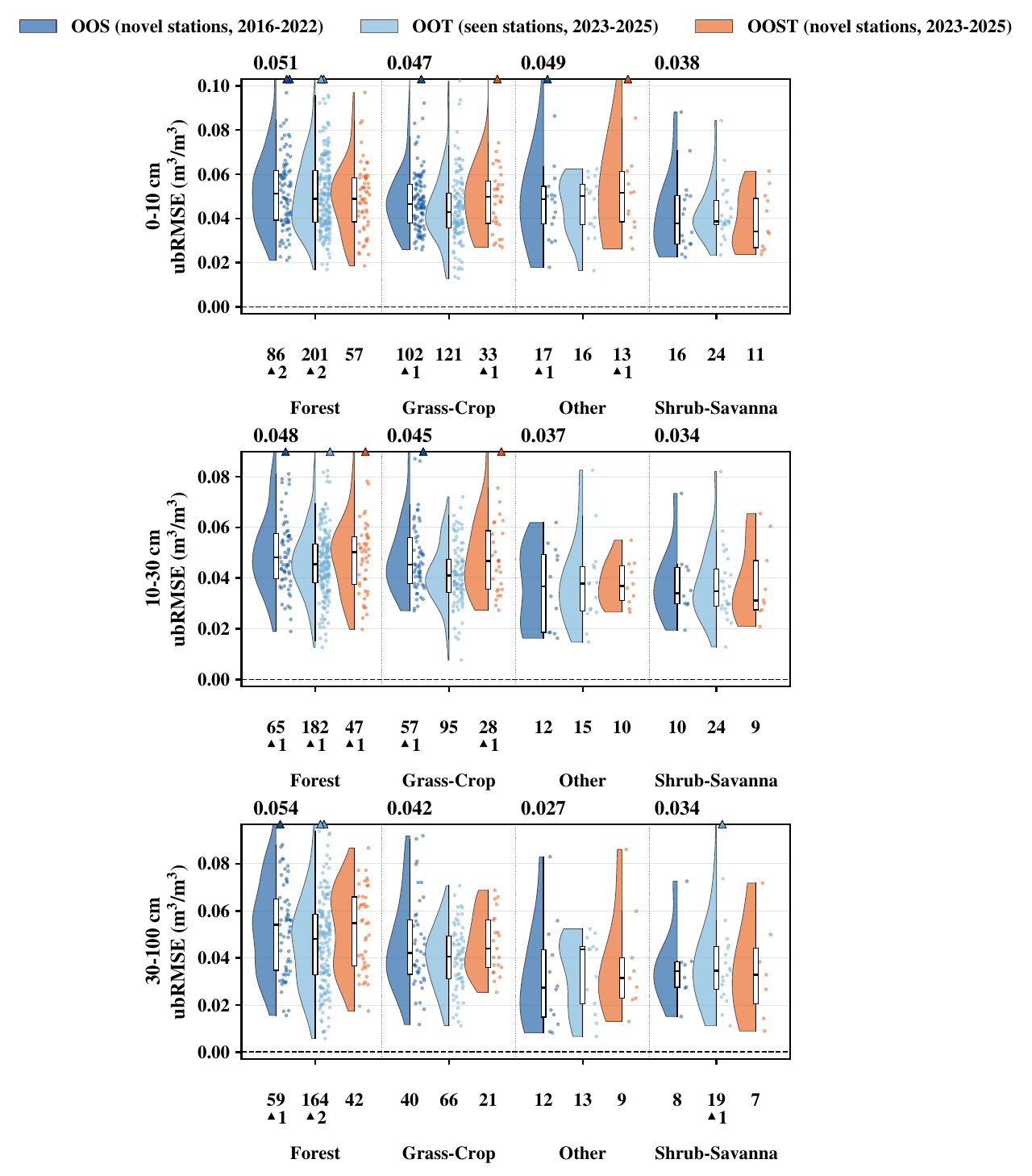}
\caption{As Figure~\ref{fig:s_kg}, but by grouped IGBP land-cover class.\label{fig:s_igbp}}\end{figure}

\begin{figure}[!htbp]\centering
\includegraphics[width=\linewidth,height=\figmaxh\textheight,keepaspectratio]{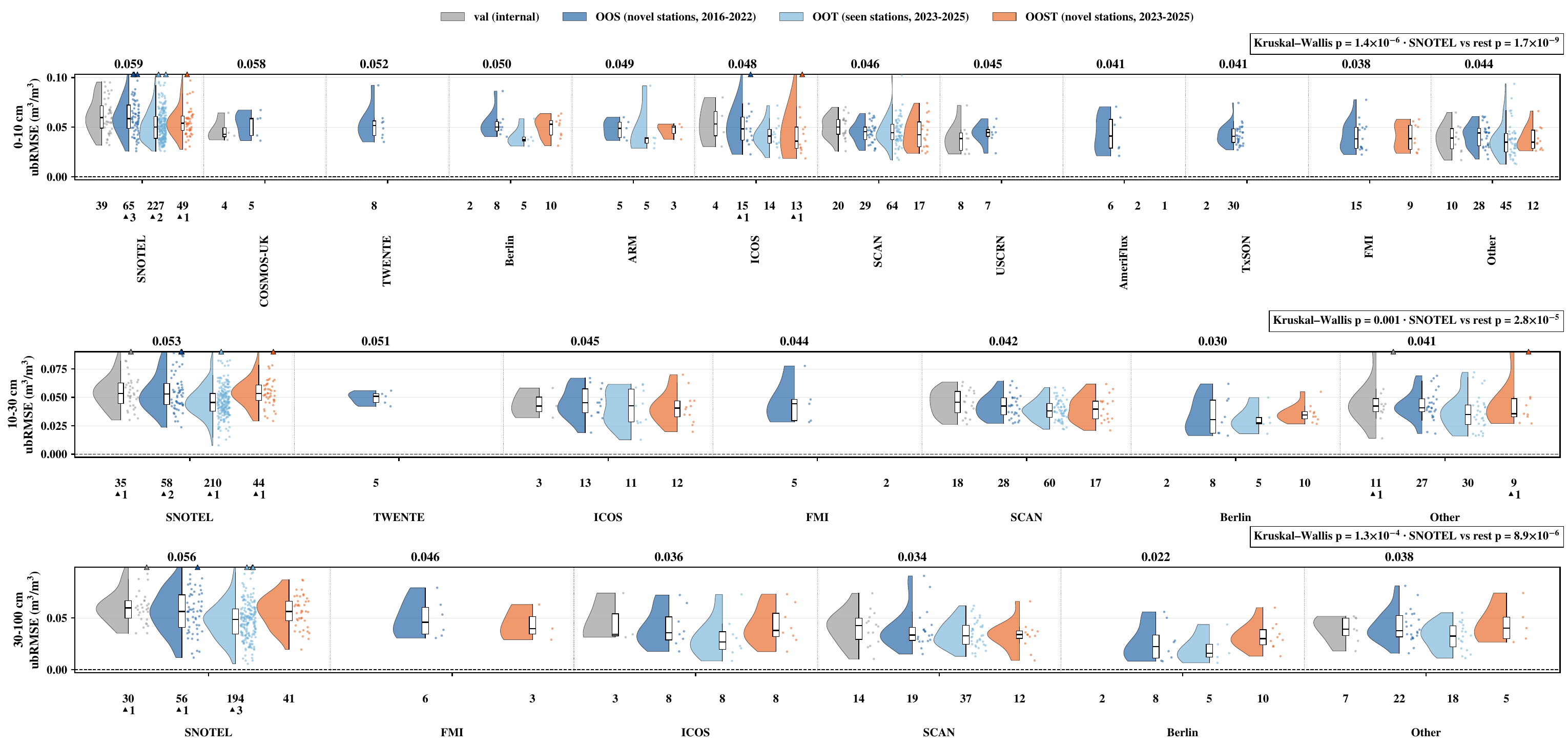}
\caption{Per-station unbiased RMSE by monitoring network for the validation set (grey) and the spatial
(OOS), temporal (OOT) and spatio-temporal (OOST) hold-out sets, at 0--10, 10--30 and 30--100\,cm
from top to bottom. Networks with at least five spatial hold-out stations at a depth are shown
separately, ordered by their median in the spatial hold-out set, which is given above each network.
The other networks are pooled as ``Other''. The numbers below give the number of stations, and
triangles mark stations above the axis. The boxes give the Kruskal--Wallis p-value across networks
and the Mann--Whitney p-value of SNOTEL against all other stations in the spatial hold-out
set.\label{fig:s_network}}\end{figure}

\begin{table}[!htbp]
\centering
\caption{Errors of the stations of the Snow Telemetry network (SNOTEL) and of all other stations.
Panel (a) gives the number of SNOTEL stations, their share of the stations and the median per-station
unbiased RMSE (ubRMSE) of SNOTEL and of all other stations, for each hold-out set and depth. Panel (b)
gives the median per-station ubRMSE in OOS by K\"oppen climate class and grouped IGBP land-cover class,
for all other stations and for SNOTEL stations, at 0--10 and 30--100\,cm, with the number of stations
in brackets. The ubRMSE is in m$^3$\,m$^{-3}$.}
\label{tab:s_snotel}
\small\setlength{\tabcolsep}{4pt}
\textbf{(a)}\\[1mm]
\begin{tabular}{@{}llrrrr@{}}
\toprule
Set & Depth (cm) & SNOTEL / all & SNOTEL share & ubRMSE SNOTEL & ubRMSE other \\
\midrule
OOS & 0--10 & 65 / 221 & 29\,\% & 0.059 & 0.045 \\
 & 10--30 & 58 / 144 & 40\,\% & 0.053 & 0.042 \\
 & 30--100 & 56 / 119 & 47\,\% & 0.056 & 0.036 \\
\addlinespace
OOT & 0--10 & 227 / 362 & 63\,\% & 0.050 & 0.039 \\
 & 10--30 & 210 / 316 & 66\,\% & 0.046 & 0.038 \\
 & 30--100 & 194 / 262 & 74\,\% & 0.048 & 0.032 \\
\addlinespace
OOST & 0--10 & 49 / 114 & 43\,\% & 0.054 & 0.042 \\
 & 10--30 & 44 / 94 & 47\,\% & 0.053 & 0.036 \\
 & 30--100 & 41 / 79 & 52\,\% & 0.056 & 0.034 \\
\bottomrule
\end{tabular}\\[3mm]
\textbf{(b)}\\[1mm]
\begin{tabular}{@{}lrrrr@{}}
\toprule
 & \multicolumn{2}{c}{0--10\,cm} & \multicolumn{2}{c}{30--100\,cm} \\
\cmidrule(lr){2-3}\cmidrule(l){4-5}
Class & Other & SNOTEL & Other & SNOTEL \\
\midrule
Arid (B) & 0.035 (24) & 0.056 (17) & 0.033 (13) & 0.048 (14) \\
Temperate (C) & 0.045 (83) & 0.055 (5) & 0.037 (24) & 0.036 (5) \\
Continental (D) & 0.047 (48) & 0.060 (43) & 0.034 (26) & 0.057 (37) \\
\addlinespace
Forest & 0.041 (35) & 0.059 (51) & 0.036 (16) & 0.056 (43) \\
Grassland and cropland & 0.046 (92) & 0.053 (10) & 0.039 (31) & 0.048 (9) \\
Shrubland and savanna & 0.033 (14) & 0.066 (2) & 0.030 (6) & 0.055 (2) \\
\bottomrule
\end{tabular}
\end{table}

\suppsection{Comparison with reference estimates and global soil moisture products}{supp:references}

Table~\ref{tab:references} in the main text uses, in panel (a), only stations with observations at all three
depths and, in panel (b), only the surface layer on station-days shared by all products. The tables in this
section give the comparisons on all stations at each depth (Table~\ref{tab:references_all}), further metrics
(Table~\ref{tab:references_supp}) and every comparison with the global products, including each product's
full period, all SMAP retrievals and 10--30\,cm (Table~\ref{tab:products_supp}).

\begin{table}[!htbp]
\centering
\caption{Reference estimates. The dynamic predictors are 18 daily ERA5-Land variables, precipitation sums
over 1, 3, 7, 30, 90, 180 and 365 days, 7- and 30-day means of temperature, shortwave and longwave
radiation and dew-point depression, the day of year, and the latest SIF and water-storage anomaly with
their age. The site maps are 21 soil properties, elevation, land-cover class and K\"oppen class at the
station. The embeddings are 20 principal components each of the Sentinel-1/2, DEM and land-cover
TerraMind embeddings. The column ``Compared with'' gives the estimate against which each estimate is
compared by per-station differences, and the column RQ3 marks the comparisons that answer research
question 3.}
\label{tab:refest}
\small\setlength{\tabcolsep}{4pt}
\begin{tabular}{@{}>{\raggedright\arraybackslash}p{3.1cm}>{\raggedright\arraybackslash}p{4.4cm}>{\raggedright\arraybackslash}p{2.9cm}>{\raggedright\arraybackslash}p{5.0cm}@{}}
\toprule
Estimate & Predictors & Compared with & Question \\
\midrule
Station climatology & Station's own observations before 2023 (day-of-year mean) & This study & Does the model capture more than the mean seasonal cycle? (new years only) \\
ERA5-Land & None (reanalysis soil moisture, layers weighted to each depth) & This study & Does the model improve on the reanalysis that drives it? \\
\addlinespace
Trees-Met & Dynamic predictors & -- & Baseline: skill from the dynamic predictors alone \\
Trees-Met+Maps & Dynamic predictors + site maps & Trees-Met; this study & What do mapped site properties add? How does the model compare with trees? \\
Trees-Met+Emb & Dynamic predictors + embeddings & Trees-Met & Do the embeddings add to the dynamic predictors? (RQ3) \\
 & & Trees-Met+Maps & Can the embeddings replace the site maps? (RQ3) \\
Trees-Met+Maps+Emb & Dynamic predictors + site maps + embeddings & Trees-Met+Maps & Do the embeddings add to the site maps? (RQ3) \\
\bottomrule
\end{tabular}
\end{table}

\begin{figure}[!htbp]\centering
\includegraphics[width=\linewidth,height=\figmaxh\textheight,keepaspectratio]{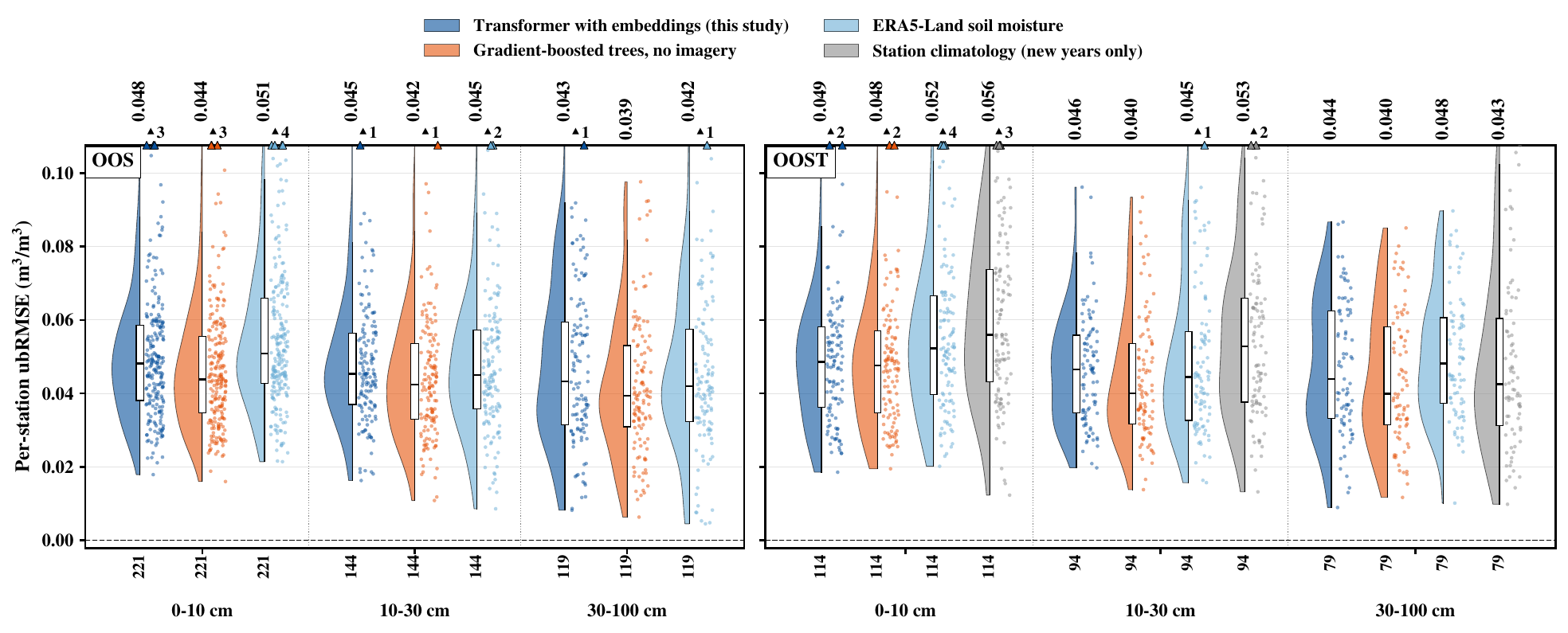}
\caption{Per-station unbiased RMSE of the model and of the reference estimates (Table~\ref{tab:refest})
in OOS (left) and OOST (right). The station climatology is shown only for OOST, as it needs the
station's own record. The numbers above give the median and the numbers below the number of stations.
Triangles mark stations above the axis.}\end{figure}

\begin{table}[!htbp]
\centering
\caption{As Table~\ref{tab:references}a, but on all stations with observations at a depth, so the stations differ
between depths. The table gives the ubRMSE, absolute bias ($|$bias$|$) and squared Pearson correlation ($r^2$)
of the model (this study) and of the reference estimates, each the median over stations, for the spatial (OOS),
temporal (OOT) and spatio-temporal (OOST) hold-out sets. The ubRMSE and $|$bias$|$ are in m$^3$\,m$^{-3}$. The
numbers under each set give the number of stations at 0--10, 10--30 and 30--100\,cm. Within a set and depth, all
estimates were evaluated on the same station-days. An asterisk marks a significant difference from this study
(95\,\% confidence interval of the median per-station difference, station bootstrap, $n = 2000$). Bold marks the
best value within a set.}
\label{tab:references_all}
\small\setlength{\tabcolsep}{4pt}
\resizebox{\linewidth}{!}{%
\begin{tabular}{@{}llrrrrrrrrr@{}}
\toprule
 & & \multicolumn{3}{c}{ubRMSE} & \multicolumn{3}{c}{$|$bias$|$} & \multicolumn{3}{c}{$r^2$} \\
\cmidrule(lr){3-5}\cmidrule(lr){6-8}\cmidrule(l){9-11}
Set & Estimate & 0--10 & 10--30 & 30--100 & 0--10 & 10--30 & 30--100 & 0--10 & 10--30 & 30--100 \\
\midrule
OOS & This study & \textbf{0.048} & \textbf{0.045} & 0.043 & \textbf{0.040} & \textbf{0.037} & \textbf{0.064} & \textbf{0.57} & \textbf{0.53} & \textbf{0.43} \\
(221/144/119) & ERA5-Land & 0.051$^{*}$ & \textbf{0.045} & \textbf{0.042} & 0.089$^{*}$ & 0.097$^{*}$ & 0.094$^{*}$ & 0.55 & \textbf{0.53} & 0.40 \\
\addlinespace
OOT & This study & \textbf{0.046} & \textbf{0.043} & \textbf{0.044} & 0.020 & 0.018 & 0.018 & \textbf{0.64} & \textbf{0.63} & \textbf{0.57} \\
(362/316/262) & ERA5-Land & 0.063$^{*}$ & 0.053$^{*}$ & 0.051$^{*}$ & 0.107$^{*}$ & 0.107$^{*}$ & 0.111$^{*}$ & 0.48$^{*}$ & 0.49$^{*}$ & 0.45$^{*}$ \\
 & Station climatology & 0.058$^{*}$ & 0.052$^{*}$ & 0.046$^{*}$ & \textbf{0.018} & \textbf{0.015} & \textbf{0.014}$^{*}$ & 0.44$^{*}$ & 0.47$^{*}$ & 0.48$^{*}$ \\
\addlinespace
OOST & This study & \textbf{0.049} & 0.046 & 0.044 & 0.041 & 0.037 & 0.068 & \textbf{0.62} & \textbf{0.61} & \textbf{0.51} \\
(114/94/79) & ERA5-Land & 0.052$^{*}$ & \textbf{0.045} & 0.048 & 0.098$^{*}$ & 0.093$^{*}$ & 0.092$^{*}$ & 0.55$^{*}$ & 0.58 & 0.46 \\
 & Station climatology & 0.056$^{*}$ & 0.053$^{*}$ & \textbf{0.043} & \textbf{0.021}$^{*}$ & \textbf{0.018}$^{*}$ & \textbf{0.014}$^{*}$ & 0.38$^{*}$ & 0.40$^{*}$ & 0.45 \\
\bottomrule
\end{tabular}}
\end{table}

\begin{table}[!htbp]
\centering
\caption{Further accuracy metrics of the model and of the reference estimates on all stations at each depth, as in
Table~\ref{tab:references_all}, for the spatial (OOS), temporal (OOT) and spatio-temporal (OOST) hold-out sets. The
table gives the mean Pearson correlation ($R$) over stations, the median anomaly NSE (NSE$_\mathrm{anom}$) and the
mean RMSE in m$^3$\,m$^{-3}$. Bold marks the best value within a set.}
\label{tab:references_supp}
\small\setlength{\tabcolsep}{3.5pt}
\resizebox{\linewidth}{!}{%
\begin{tabular}{@{}llrrrrrrrrr@{}}
\toprule
 & & \multicolumn{3}{c}{$R$} & \multicolumn{3}{c}{NSE$_\mathrm{anom}$} & \multicolumn{3}{c}{RMSE} \\
\cmidrule(lr){3-5}\cmidrule(lr){6-8}\cmidrule(l){9-11}
Set & Estimate & 0--10 & 10--30 & 30--100 & 0--10 & 10--30 & 30--100 & 0--10 & 10--30 & 30--100 \\
\midrule
OOS & This study & \textbf{0.72} & \textbf{0.69} & \textbf{0.60} & \textbf{0.51} & \textbf{0.44} & 0.18 & \textbf{0.075} & \textbf{0.073} & \textbf{0.092} \\
 & ERA5-Land & 0.69 & 0.67 & 0.59 & 0.40 & 0.39 & \textbf{0.20} & 0.125 & 0.124 & 0.124 \\
\addlinespace
OOT & This study & \textbf{0.76} & \textbf{0.76} & \textbf{0.70} & \textbf{0.61} & \textbf{0.61} & \textbf{0.54} & \textbf{0.057} & \textbf{0.053} & 0.055 \\
 & ERA5-Land & 0.63 & 0.65 & 0.62 & 0.33 & 0.39 & 0.32 & 0.147 & 0.136 & 0.144 \\
 & Station climatology & 0.61 & 0.64 & 0.63 & 0.35 & 0.41 & 0.40 & 0.067 & 0.057 & \textbf{0.054} \\
\addlinespace
OOST & This study & \textbf{0.75} & \textbf{0.74} & \textbf{0.67} & \textbf{0.55} & \textbf{0.54} & \textbf{0.34} & 0.079 & 0.073 & 0.092 \\
 & ERA5-Land & 0.68 & 0.71 & 0.65 & 0.42 & 0.47 & 0.32 & 0.135 & 0.123 & 0.122 \\
 & Station climatology & 0.58 & 0.60 & 0.61 & 0.11 & 0.10 & 0.20 & \textbf{0.070} & \textbf{0.064} & \textbf{0.058} \\
\bottomrule
\end{tabular}}
\end{table}

\begin{table}[!htbp]
\centering
\caption{Comparison of the model (this study) with ERA5-Land and three global soil moisture products at the
hold-out stations. Panel (a) compares each product with this study on the station-days the product
covers, over the full period of the product, for the spatial (OOS), temporal (OOT) and spatio-temporal (OOST)
hold-out sets. SoMo.ml and GSSM end before 2023. Panel (b) is as Table~\ref{tab:references}b for OOS, but uses
every SMAP retrieval without the quality flag. Panel (c) is as Table~\ref{tab:references}b for OOS, but at
10--30\,cm, where only ERA5-Land and SoMo.ml are available (95 grid cells). The ubRMSE and $|$bias$|$ are in
m$^3$\,m$^{-3}$. Stations within the same grid cell of the product in (a), or of SoMo.ml in (b) and (c), were
averaged, and the table gives the median over grid cells. An asterisk marks a significant difference from this
study (95\,\% confidence interval of the median per-cell difference, grid-cell bootstrap, $n = 2000$). Bold marks
the better value of each pair in (a) and the best value in (b) and (c).}
\label{tab:products_supp}
\small\setlength{\tabcolsep}{4pt}
\resizebox{\linewidth}{!}{%
\begin{tabular}{@{}lllrrrrrrr@{}}
\toprule
\multicolumn{10}{@{}l}{(a) Full period of each product, all hold-out sets} \\
 & & & & \multicolumn{2}{c}{ubRMSE} & \multicolumn{2}{c}{$|$bias$|$} & \multicolumn{2}{c}{$r^2$} \\
\cmidrule(lr){5-6}\cmidrule(lr){7-8}\cmidrule(l){9-10}
Depth & Product & Set, period & Grid cells & This study & Product & This study & Product & This study & Product \\
\midrule
0--10\,cm & ERA5-Land & OOS, 2016--2022 & 163 & \textbf{0.049} & 0.054$^{*}$ & \textbf{0.040} & 0.106$^{*}$ & \textbf{0.56} & 0.53$^{*}$ \\
 & SMAP L3E & OOS, 2016--2022 & 85 & \textbf{0.045} & 0.050$^{*}$ & \textbf{0.034} & 0.043 & \textbf{0.52} & 0.42$^{*}$ \\
 & SMAP L3E, all retrievals & OOS, 2016--2022 & 161 & \textbf{0.047} & 0.064$^{*}$ & \textbf{0.039} & 0.046$^{*}$ & \textbf{0.58} & 0.41$^{*}$ \\
 & GSSM & OOS, 2016--2020 & 158 & \textbf{0.048} & 0.055$^{*}$ & \textbf{0.044} & 0.048 & \textbf{0.58} & 0.42$^{*}$ \\
 & SoMo.ml & OOS, 2016--2019 & 118 & 0.049 & \textbf{0.048} & \textbf{0.046} & 0.087$^{*}$ & 0.59 & \textbf{0.63}$^{*}$ \\
 & ERA5-Land & OOT, 2023--2025 & 343 & \textbf{0.046} & 0.063$^{*}$ & \textbf{0.019} & 0.108$^{*}$ & \textbf{0.63} & 0.48$^{*}$ \\
 & SMAP L3E & OOT, 2023--2025 & 213 & \textbf{0.043} & 0.059$^{*}$ & \textbf{0.021} & 0.044$^{*}$ & \textbf{0.62} & 0.30$^{*}$ \\
 & SMAP L3E, all retrievals & OOT, 2023--2025 & 342 & \textbf{0.045} & 0.071$^{*}$ & \textbf{0.021} & 0.053$^{*}$ & \textbf{0.66} & 0.28$^{*}$ \\
 & ERA5-Land & OOST, 2023--2025 & 98 & \textbf{0.049} & 0.053$^{*}$ & \textbf{0.045} & 0.103$^{*}$ & \textbf{0.62} & 0.58 \\
 & SMAP L3E & OOST, 2023--2025 & 47 & \textbf{0.041} & 0.054$^{*}$ & \textbf{0.033} & 0.051$^{*}$ & \textbf{0.56} & 0.38$^{*}$ \\
 & SMAP L3E, all retrievals & OOST, 2023--2025 & 97 & \textbf{0.048} & 0.068$^{*}$ & \textbf{0.045} & 0.059$^{*}$ & \textbf{0.65} & 0.33$^{*}$ \\
\addlinespace
10--30\,cm & ERA5-Land & OOS, 2016--2022 & 130 & \textbf{0.045} & \textbf{0.045} & \textbf{0.038} & 0.097$^{*}$ & 0.53 & \textbf{0.55} \\
 & SoMo.ml & OOS, 2016--2019 & 95 & 0.047 & \textbf{0.040}$^{*}$ & \textbf{0.038} & 0.082$^{*}$ & 0.55 & \textbf{0.61}$^{*}$ \\
 & ERA5-Land & OOT, 2023--2025 & 299 & \textbf{0.043} & 0.053$^{*}$ & \textbf{0.018} & 0.108$^{*}$ & \textbf{0.63} & 0.49$^{*}$ \\
 & ERA5-Land & OOST, 2023--2025 & 85 & 0.047 & \textbf{0.045} & \textbf{0.040} & 0.093$^{*}$ & \textbf{0.61} & 0.58 \\
\midrule
\multicolumn{10}{@{}l}{(b) 0--10\,cm, 2016--2019, all SMAP retrievals, same station-days (113 grid cells)} \\
 & & & & \multicolumn{2}{c}{ubRMSE} & \multicolumn{2}{c}{$|$bias$|$} & \multicolumn{2}{c}{$r^2$} \\
\midrule
 & This study & & & \multicolumn{2}{c}{0.048} & \multicolumn{2}{c}{0.041} & \multicolumn{2}{c}{0.60} \\
 & ERA5-Land & & & \multicolumn{2}{c}{0.054$^{*}$} & \multicolumn{2}{c}{0.084$^{*}$} & \multicolumn{2}{c}{0.57} \\
 & SMAP L3E, all retrievals & & & \multicolumn{2}{c}{0.065$^{*}$} & \multicolumn{2}{c}{0.045} & \multicolumn{2}{c}{0.41$^{*}$} \\
 & GSSM & & & \multicolumn{2}{c}{0.054$^{*}$} & \multicolumn{2}{c}{\textbf{0.036}} & \multicolumn{2}{c}{0.46$^{*}$} \\
 & SoMo.ml & & & \multicolumn{2}{c}{\textbf{0.047}} & \multicolumn{2}{c}{0.086$^{*}$} & \multicolumn{2}{c}{\textbf{0.67}$^{*}$} \\
\midrule
\multicolumn{10}{@{}l}{(c) 10--30\,cm, 2016--2019, same station-days (95 grid cells)} \\
 & & & & \multicolumn{2}{c}{ubRMSE} & \multicolumn{2}{c}{$|$bias$|$} & \multicolumn{2}{c}{$r^2$} \\
\midrule
 & This study & & & \multicolumn{2}{c}{0.047} & \multicolumn{2}{c}{\textbf{0.038}} & \multicolumn{2}{c}{0.55} \\
 & ERA5-Land & & & \multicolumn{2}{c}{0.045} & \multicolumn{2}{c}{0.092$^{*}$} & \multicolumn{2}{c}{0.51} \\
 & SoMo.ml & & & \multicolumn{2}{c}{\textbf{0.040}$^{*}$} & \multicolumn{2}{c}{0.082$^{*}$} & \multicolumn{2}{c}{\textbf{0.61}$^{*}$} \\
\bottomrule
\end{tabular}}
\end{table}

\suppsection{Input exchange}{supp:exchange}

\begin{table}[!htbp]
\centering
\caption{Median change in unbiased RMSE (ubRMSE, \%) and in the correlation coefficient ($r$) at new
stations (OOS) when an input group was exchanged with that of another station (spatial) or of the same
station at another time (temporal). Changes are medians of paired station differences. The ubRMSE change
is given relative to the median baseline ubRMSE, as in Figure~\ref{fig:ablation}. For the Sentinel-1 and
Sentinel-2 scene history, the most recent complete acquisition and the other sensor were kept from the
station. All changes are significant (paired station bootstrap, $n = 2000$, $\alpha = 0.05$) except those marked n.s. The median
baseline $r$ is 0.76, 0.73 and 0.66, and the number of stations 221, 144 and 119, at 0--10, 10--30 and
30--100\,cm.}
\label{tab:s_ablation}
\small\setlength{\tabcolsep}{4pt}
\begin{tabular}{@{}llrrrrrr@{}}
\toprule
 & & \multicolumn{3}{c}{$\Delta$ubRMSE (\%)} & \multicolumn{3}{c}{$\Delta r$} \\
\cmidrule(lr){3-5}\cmidrule(l){6-8}
Input group & Exchange & 0--10 & 10--30 & 30--100 & 0--10 & 10--30 & 30--100 \\
\midrule
All satellite & spatial & 59.4 & 70.9 & 85.9 & $-$0.33 & $-$0.32 & $-$0.36 \\
 & temporal & 27.3 & 28.0 & 15.0 & $-$0.25 & $-$0.32 & $-$0.32 \\
S1 + S2 embeddings (160\,m) & spatial & 54.6 & 66.6 & 83.0 & $-$0.30 & $-$0.30 & $-$0.34 \\
 & temporal & 24.3 & 21.0 & 13.0 & $-$0.22 & $-$0.28 & $-$0.27 \\
S1 scene history & spatial & 8.4 & 15.7 & 36.1 & $-$0.05 & $-$0.07 & $-$0.16 \\
 & temporal & 1.5 & 1.5 & 1.1 n.s. & $-$0.02 & $-$0.03 & $-$0.03 \\
S2 scene history & spatial & 12.8 & 19.8 & 24.1 & $-$0.07 & $-$0.09 & $-$0.11 \\
 & temporal & 1.4 & 2.9 & 0.4 n.s. & $-$0.01 & $-$0.04 & $-$0.05 \\
S1 + S2 bands (20\,m) & spatial & 1.1 & 1.4 & 0.0 n.s. & $-$0.01 & $-$0.01 & $-$0.01 \\
\addlinespace
ERA5-Land & spatial & 28.9 & 19.6 & 13.3 & $-$0.21 & $-$0.13 & $-$0.11 \\
 & temporal & 33.9 & 20.4 & 6.8 & $-$0.33 & $-$0.21 & $-$0.17 \\
\addlinespace
Elevation & spatial & 2.9 & 3.7 & 11.2 & $-$0.02 & $-$0.02 & $-$0.05 \\
Soil & spatial & 0.8 & 2.3 & 7.1 & $-$0.00 & $-$0.01 & $-$0.03 \\
Land cover & spatial & 1.0 & 1.5 & 5.1 & $-$0.01 & $-$0.01 & $-$0.02 \\
SIF & spatial & 0.9 & 1.3 & 1.6 & $-$0.01 & $-$0.01 & $-$0.01 \\
TWSA & spatial & 0.0 & 0.0 & 0.1 n.s. & $-$0.00 & $-$0.00 n.s. & $-$0.00 \\
\bottomrule
\end{tabular}
\end{table}

\suppsection{Shapley values}{supp:shapley}

\begin{table}[!htbp]
\centering
\caption{Mean absolute Shapley value of each predictor group and its share of the total at the spatial
hold-out (OOS) stations. The mean absolute Shapley value is the mean over stations of the station mean of
$|\varphi|$, in m$^3$\,m$^{-3}$, with the interquartile range over stations in brackets. The share is the
mean absolute Shapley value of the group divided by the sum over the five groups, as in Figure~\ref{fig:shap_share}. The
number of stations is 221, 144 and 119 at 0--10, 10--30 and 30--100\,cm.}
\label{tab:s_shap_abs}
\small\setlength{\tabcolsep}{4pt}
\begin{tabular}{@{}lrrrrrr@{}}
\toprule
 & \multicolumn{3}{c}{Mean $|\varphi|$ (m$^3$\,m$^{-3}$)} & \multicolumn{3}{c}{Share (\%)} \\
\cmidrule(lr){2-4}\cmidrule(l){5-7}
Predictor group & 0--10 & 10--30 & 30--100 & 0--10 & 10--30 & 30--100 \\
\midrule
ERA5-Land meteorology & 0.025 (0.021--0.029) & 0.024 (0.019--0.028) & 0.023 (0.019--0.028) & 23 & 19 & 16 \\
S1 + S2 embeddings    & 0.037 (0.025--0.044) & 0.043 (0.028--0.053) & 0.048 (0.032--0.061) & 34 & 34 & 32 \\
Elevation             & 0.018 (0.011--0.022) & 0.022 (0.012--0.029) & 0.029 (0.016--0.041) & 16 & 17 & 20 \\
Land cover            & 0.014 (0.008--0.019) & 0.020 (0.010--0.025) & 0.022 (0.012--0.028) & 13 & 16 & 15 \\
Soil properties       & 0.014 (0.006--0.018) & 0.017 (0.007--0.024) & 0.026 (0.009--0.040) & 13 & 14 & 17 \\
\bottomrule
\end{tabular}
\end{table}

\begin{figure}[!htbp]\centering
\includegraphics[width=\linewidth,height=\figmaxh\textheight,keepaspectratio]{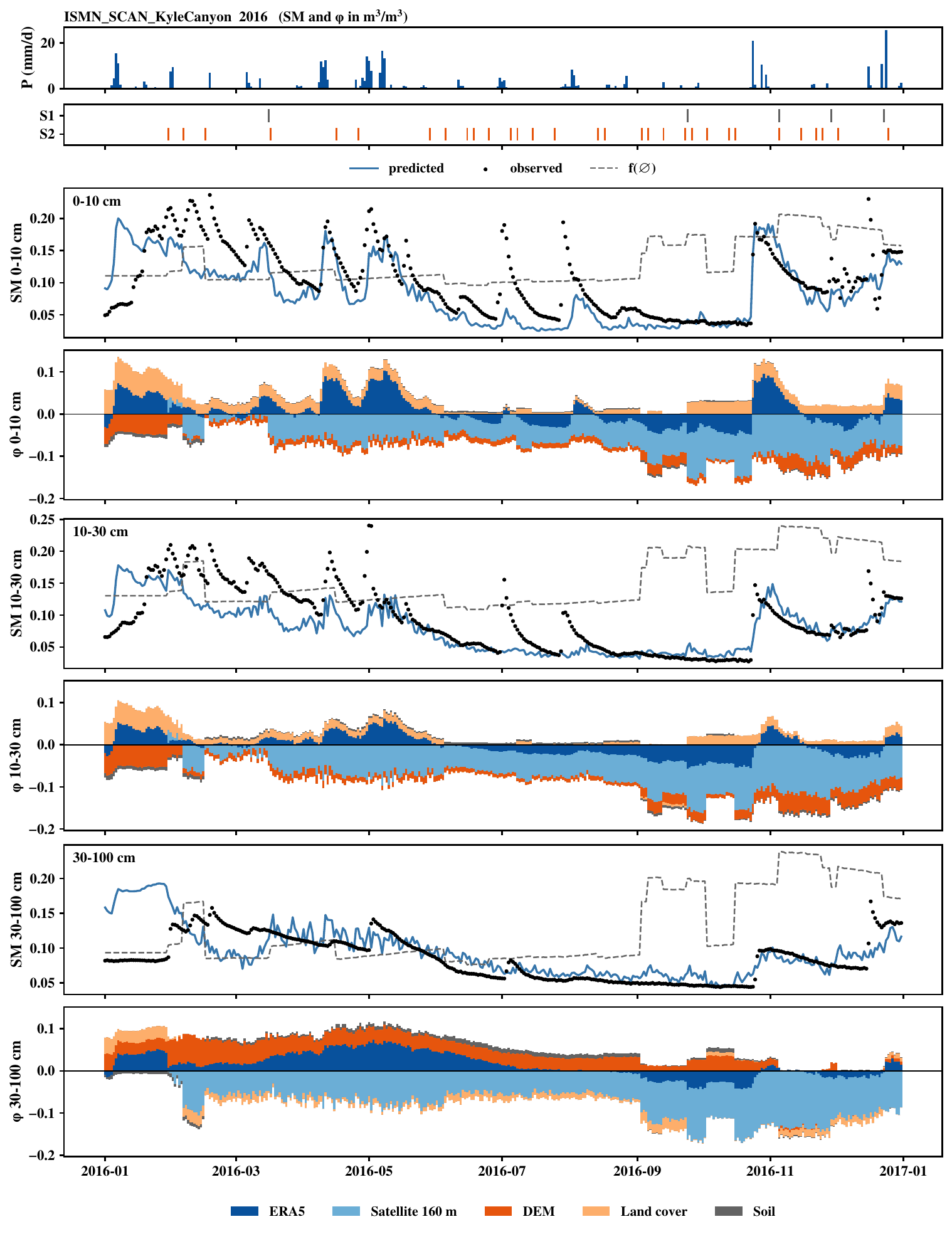}
\caption{As Figure~\ref{fig:shap_twente}, for the semi-arid SCAN station Kyle Canyon (Nevada, United States), a new
station (OOS), in 2016.\label{fig:s_kyle}}\end{figure}

\begin{figure}[!htbp]\centering
\includegraphics[width=\linewidth,height=\figmaxh\textheight,keepaspectratio]{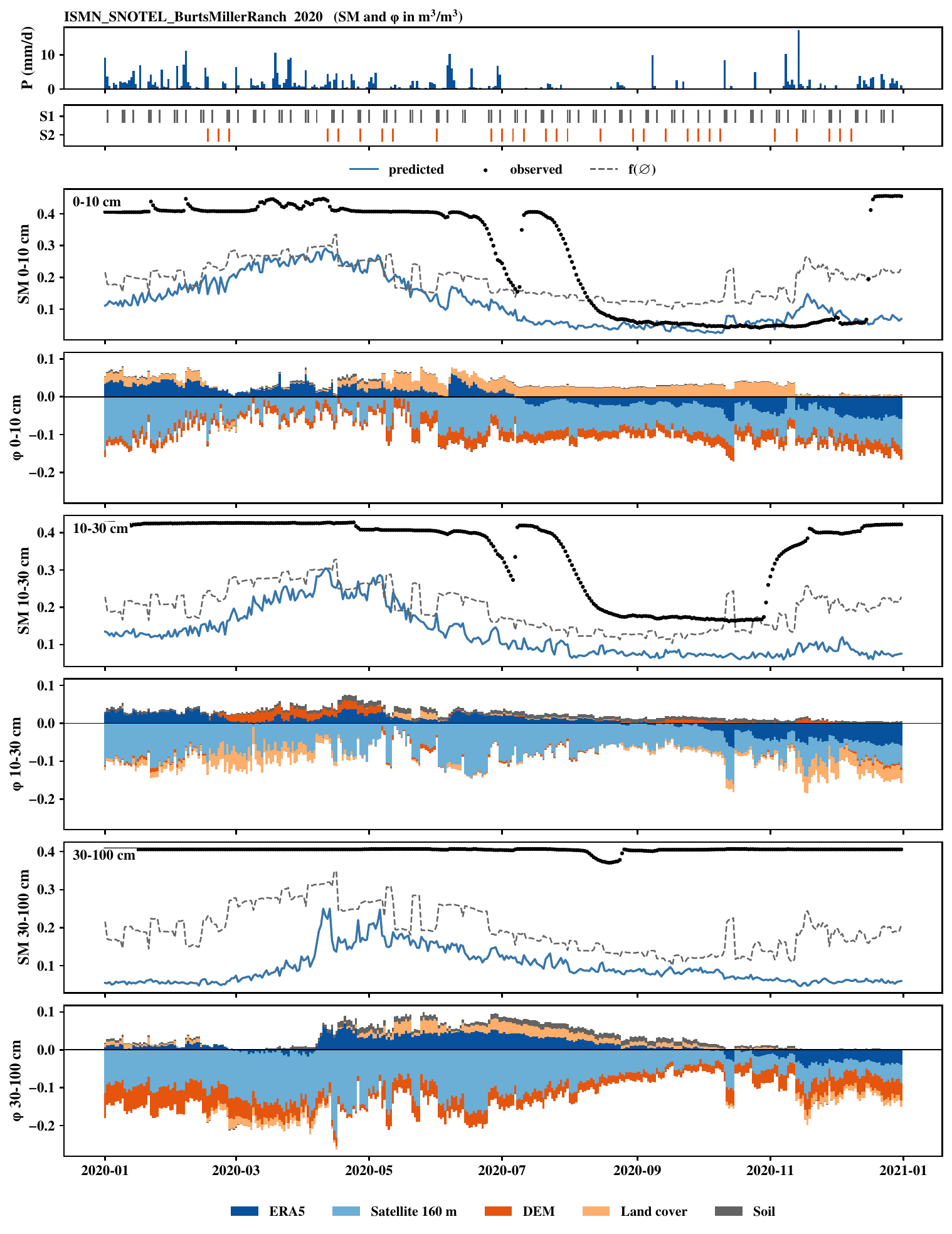}
\caption{As Figure~\ref{fig:shap_twente}, for a snow-dominated mountain station predicted poorly at all three
depths, SNOTEL Burts Miller Ranch, in 2020. The correlation was 0.53, 0.51 and 0.12 and the bias $-0.16$,
$-0.21$ and $-0.29$\,m$^3$\,m$^{-3}$ at 0--10, 10--30 and 30--100\,cm.\label{fig:s_station_bad}}\end{figure}

\suppsection{Pairwise Shapley interactions}{supp:interaction}

To test whether predictor groups share information, we also computed the pairwise Shapley interaction index from the same 32 combinations. The index of two groups is the weighted average, over all combinations of the other three groups, of the difference between their joint effect and the sum of their separate effects. Its sign depends on the direction of the joint effect. When both groups raise the estimate, a negative index means that together they raise it less than the sum of their separate effects. When both lower it, the same overlap gives a positive index. We therefore multiplied the index by minus the sign of the sum of the two Shapley values, so that positive values indicate redundancy and negative values synergy. Days on which the two groups moved the estimate in opposite directions were analysed separately, because the sum of their Shapley values does not show which effect is reduced. The signed index was averaged per station, and the median over stations was tested with the station bootstrap (Section~\ref{sec:evaluation}).

{\renewcommand{\figmaxh}{0.78}\begin{figure}[!htbp]\centering
\includegraphics[width=\linewidth,height=\figmaxh\textheight,keepaspectratio]{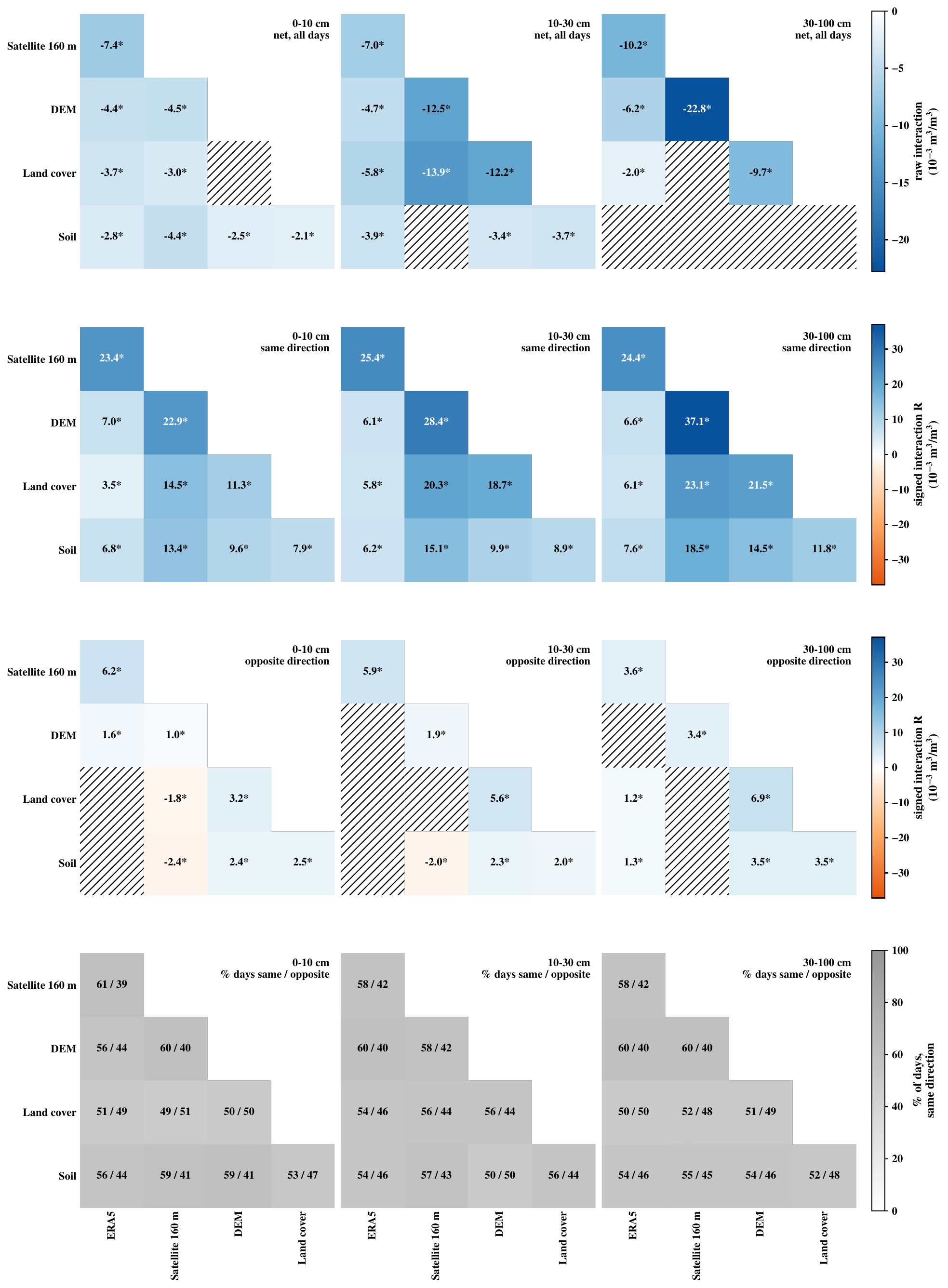}
\caption{Pairwise Shapley interaction between predictor groups in OOS at 0--10, 10--30 and 30--100\,cm. The first
row shows the raw interaction index over all days. The second row shows the signed interaction on days on which both
groups moved the estimate in the same direction, where positive values denote redundancy. The third row shows the
signed interaction on days on which the two groups moved the estimate in opposite directions, where positive values
denote a reduced net change. The fourth row shows the percentage of days with the same and with the opposite
direction. Values are medians over stations of the station mean, in $10^{-3}$\,m$^3$\,m$^{-3}$. Asterisks mark
significant differences and hatched cells differences that are not significant (station bootstrap, $n = 2000$,
$\alpha = 0.05$).\label{fig:s_int}}\end{figure}}

\suppsection{Heavy-precipitation event test}{supp:event}

After heavy precipitation, the ERA5-Land precipitation informs the model that the soil is wetting. The heavy-precipitation event test examined whether the S1 and S2 embeddings also register this wetting. A new S1 image acquired after the rain changes the embeddings, and it should shift part of the estimated wetting from meteorology to the embeddings only if the embeddings represent the wet surface. The test therefore compared, at the same stations, heavy-precipitation days followed by a new S1 image with heavy-precipitation days without a new image. Dry days with and without a new image served as a reference without rain, so that any effect of a new image that is unrelated to rain cancels.

The test used the daily Shapley values of the OOS stations at 0--10, 10--30 and 30--100\,cm, which exist on days with observed soil moisture. Daily precipitation was the ERA5-Land total precipitation at the station. The acquisition dates of the S1 and S2 images were reconstructed from the number of days since the last acquisition, an input of the model, so that images acquired on days without a soil moisture observation were also included.

Wet days were days with precipitation above the 90th percentile (p90) of the station's days with more than 1\,mm. A wet day was excluded if another day above this threshold occurred in the ten days before or the fifteen days after it, so that each window from ten days before to fifteen days after contained a single heavy-precipitation event. Dry days had less than 1\,mm on every day from ten days before to five days after, so that neither the reference period nor the response period contained rain. Days with missing precipitation did not count as dry. Dry days were taken from the calendar months in which the station's wet days occurred, so that wet and dry days covered the same seasons, and consecutive dry days were at least 16 days apart.

Each wet and dry day was assigned to an image group or a control group. The image group had an S1 image one to three days after the event, no S1 image on the event day and no S2 image from the event day to three days after. An S1 image on the event day was not used, because the ERA5-Land daily total covers the whole day and the image may have been acquired before the rain. S2 images were excluded, because clouds after rain make their availability depend on the weather. The control group had no S1 or S2 image from the event day to three days after. Events with other combinations of images were not used. This gave four groups, wet-image, wet-control, dry-image and dry-control (Table~\ref{tab:s_event_counts}).

Four quantities were analysed for each day. The meteorology contribution and the embedding contribution are the Shapley values of ERA5-Land and of the S1 and S2 embeddings, that is, the change in the estimate credited to each group. The joint contribution is their sum, the change in the estimate credited to the two groups together. It changes only if the estimate itself changes. The shared information is the pairwise Shapley interaction index of the two groups, signed so that positive values indicate redundancy (Section~\ref{supp:interaction}). It measures the part of the change that either group could produce without the other, that is, the overlap between the two groups, not the size of the change. The joint contribution therefore shows whether a new image changes the estimate, and the shared information shows whether the two groups carry the same information.

The Shapley value of a group is its marginal contribution, the change in the estimate when the group is added, averaged over all orders in which the groups can be added. Information provided by both groups is therefore divided between them, regardless of which group provided it first. Before a new image, the embeddings represent the surface before the rain, so the wetting in the estimate can only come from the precipitation forcing and is credited to meteorology. Once a new image represents the wet surface, either group alone can produce the wetting, and adding the precipitation forcing to the embeddings changes the estimate less. The wetting is then divided between the two groups. If the embeddings represented the wet surface, a new image after heavy precipitation would therefore increase the shared information and the embedding contribution, decrease the meteorology contribution by a similar amount, and leave the joint contribution unchanged.

For each station, depth and group, each quantity was averaged over the events on each day from ten days before to fifteen days after the event. An event was used only if soil moisture was observed on at least five of the ten days before and on at least two of the first three days after the event. The mean over the ten days before the event was then subtracted, so that each curve shows the change from the pre-event level. The effect of the events was the mean of this change over days one to three after the event, the period in which the image of the image group was acquired.

The effect of a new image was the within-station difference between the image group and the control group, computed separately for wet and for dry days. The wet-day difference minus the dry-day difference is the effect of a new image after heavy precipitation beyond that on dry days. It was computed only at stations with all four groups, 78, 35 and 29 stations at 0--10, 10--30 and 30--100\,cm. The median over these stations was tested with the station bootstrap ($n = 2000$, $\alpha = 0.05$), and a difference was called significant when the 95\,\% bootstrap interval excluded zero.

\begin{figure}[!htbp]\centering
\includegraphics[width=\linewidth,height=\figmaxh\textheight,keepaspectratio]{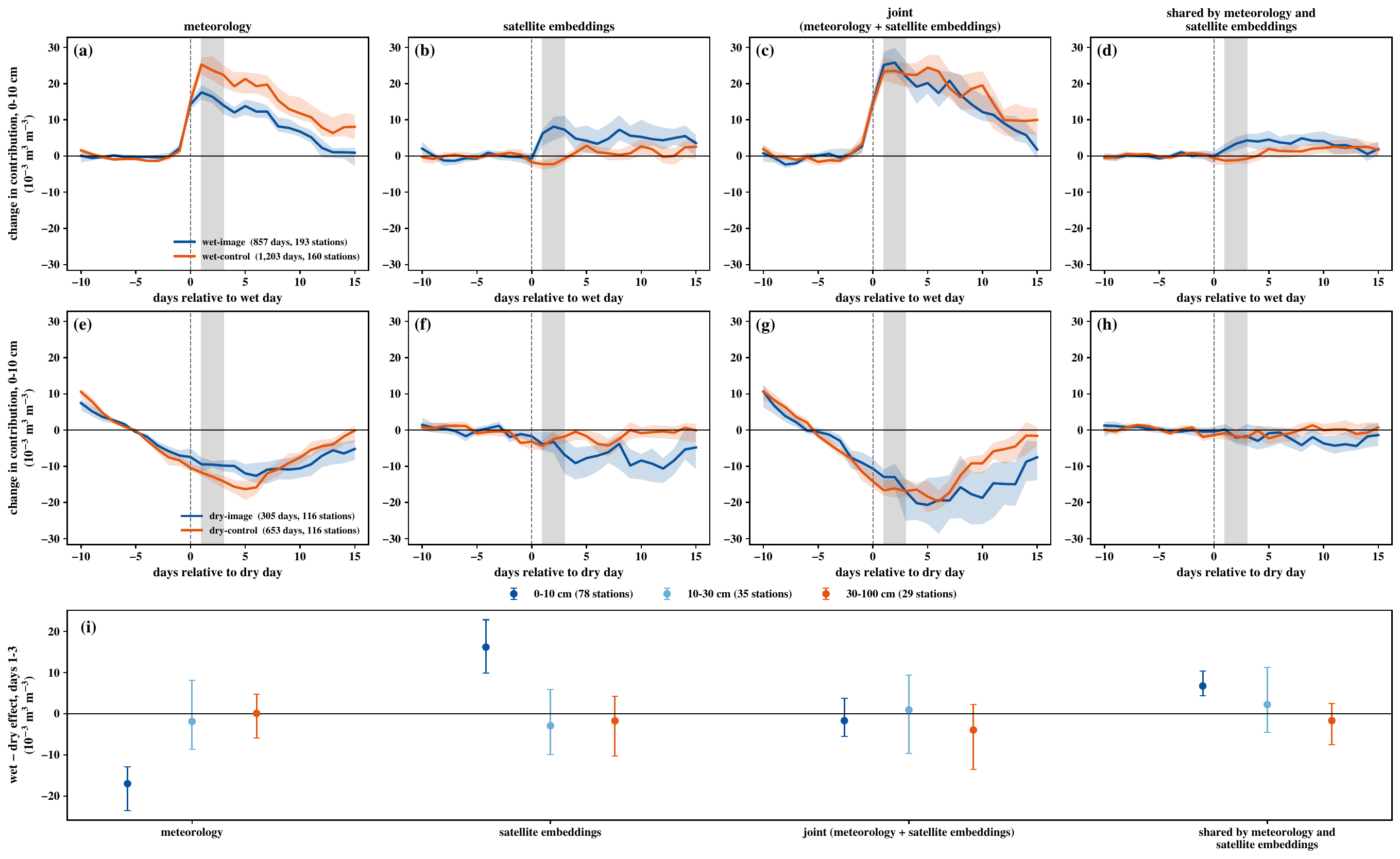}
\caption{Change in the contributions of meteorology and the satellite embeddings around wet and dry days in OOS. Panels (a--d) show the median over stations of the change at 0--10\,cm relative to the mean of the ten days before heavy-precipitation days above p90 (wet days), for the meteorology contribution (a), the satellite embedding contribution (b), their sum, the joint contribution (c), and the information shared by meteorology and the satellite embeddings (d). Dark blue marks the wet-image group, with an S1 image one to three days after the rain and no S2 image within three days, and orange the wet-control group, without any S1 or S2 image within three days. Panels (e--h) show the same for dry days and the dry-image and dry-control groups. Shading shows 95\,\% station bootstrap intervals, and the grey band marks days 1--3, over which the effects in (i) are averaged. All curve panels share one vertical axis. Panel (i) shows, for each quantity and depth, the difference between wet and dry days of the within-station difference between the image and control groups, at stations with all four groups, with 95\,\% station bootstrap intervals ($n = 2000$). Values are in 10$^{-3}$\,m$^3$\,m$^{-3}$.\label{fig:s_event_split}}\end{figure}

Figure~\ref{fig:s_event_split} shows the four quantities in its four columns, meteorology, embeddings, joint contribution and shared information. The upper row shows wet days and the middle row dry days, at 0--10\,cm. Each curve is the median, over all stations with that group, of the station curves, so the stations of the image and control groups partly differ. The bottom panel shows the wet minus dry difference of the image effect for each quantity and depth, at the stations with all four groups.

After heavy precipitation, the shared information increased in the wet-image group from the first day after the rain and stayed at the pre-event level in the wet-control group (Figure~\ref{fig:s_event_split}d), indicating that, once a new image was available, the embeddings and the precipitation forcing provided redundant information on the wetting of the soil. The embedding contribution in the wet-image group increased from the first day after the rain, when the new image became available, and remained above the pre-event level for the following two weeks (Figure~\ref{fig:s_event_split}b). In the wet-control group, it remained near the pre-event level during the first three days, because without a new acquisition the embeddings still represented the surface before the rain. The meteorology contribution increased in both groups from the day of the rain, as the precipitation entered the forcing, but less in the wet-image group (Figure~\ref{fig:s_event_split}a). The joint contribution increased by the same amount in both groups (Figure~\ref{fig:s_event_split}c), so the new image changed how the wetting was credited to the two groups but not the estimate.

Further, on dry days, the meteorology contribution decreased in both groups as the soil dried (Figure~\ref{fig:s_event_split}e). The embedding contribution decreased in the dry-image group from about three days after the dry day and remained near the pre-event level in the dry-control group (Figure~\ref{fig:s_event_split}f), so a new image registered the drying of the surface. The image minus control difference of the embedding contribution was $-0.004$\,m$^3$\,m$^{-3}$ on dry days, compared with $+0.014$\,m$^3$\,m$^{-3}$ after heavy precipitation. The joint contribution decreased by a similar amount in both groups (Figure~\ref{fig:s_event_split}g), and the shared information did not change (Figure~\ref{fig:s_event_split}h).

Finally, the wet minus dry difference removes the part of the image effect that also occurred without rain (Figure~\ref{fig:s_event_split}i). At 0--10\,cm, the differences of the meteorology and embedding contributions were nearly equal and opposite, and the difference of the joint contribution, $-0.002$\,m$^3$\,m$^{-3}$, was not significant. At 10--30 and 30--100\,cm, none of the four differences was significant, with fewer stations and wider bootstrap intervals than at 0--10\,cm.

\begin{table}[!htbp]
\centering
\caption{Number of events in the four groups of the heavy-precipitation event test in OOS at each depth, with the number of stations in brackets.}
\label{tab:s_event_counts}
\small\setlength{\tabcolsep}{4pt}
\begin{tabular}{@{}lrrrr@{}}
\toprule
Depth (cm) & Wet-image & Wet-control & Dry-image & Dry-control \\
\midrule
0--10 & 857 (193) & 1,203 (160) & 305 (116) & 653 (116) \\
10--30 & 505 (118) & 649 (99) & 141 (61) & 254 (65) \\
30--100 & 408 (97) & 567 (85) & 128 (52) & 231 (57) \\
\bottomrule
\end{tabular}
\end{table}

\suppsection{Embeddings in the gradient-boosted regression trees}{supp:trees}

\begin{table}[!htbp]
\centering
\caption{Added value of the embeddings in all hold-out sets. The table gives the ubRMSE, absolute bias ($|$bias$|$)
and squared Pearson correlation ($r^2$) of the four tree models (Table~\ref{tab:refest}), each the median over
stations, for the spatial (OOS), temporal (OOT) and spatio-temporal (OOST) hold-out sets. The ubRMSE and $|$bias$|$
are in m$^3$\,m$^{-3}$. The numbers under each set give the number of stations at 0--10, 10--30 and 30--100\,cm.
The superscript $a$ marks a significant difference from Trees-Met and the superscript $b$ a significant difference
from Trees-Met+Maps. A difference is significant if the 95\,\% confidence interval of the median per-station
difference (station bootstrap, $n = 2000$) does not include zero, so a mark can disagree in sign with the
difference between two medians. Bold marks the best value within a set.}
\label{tab:s_rq3}
\small\setlength{\tabcolsep}{4pt}
\resizebox{\linewidth}{!}{%
\begin{tabular}{@{}llrrrrrrrrr@{}}
\toprule
 & & \multicolumn{3}{c}{ubRMSE} & \multicolumn{3}{c}{$|$bias$|$} & \multicolumn{3}{c}{$r^2$} \\
\cmidrule(lr){3-5}\cmidrule(lr){6-8}\cmidrule(l){9-11}
Set & Tree model & 0--10 & 10--30 & 30--100 & 0--10 & 10--30 & 30--100 & 0--10 & 10--30 & 30--100 \\
\midrule
OOS & Trees-Met & 0.049 & 0.047 & 0.046 & 0.048 & 0.051 & 0.066 & 0.56 & 0.47 & 0.36 \\
(221/144/119) & Trees-Met+Maps & \textbf{0.044}$^{a}$ & \textbf{0.042}$^{a}$ & 0.039$^{a}$ & \textbf{0.041} & 0.046 & \textbf{0.053}$^{a}$ & 0.62$^{a}$ & \textbf{0.58}$^{a}$ & 0.44$^{a}$ \\
 & Trees-Met+Emb & 0.046$^{ab}$ & 0.044$^{a}$ & 0.039$^{ab}$ & 0.043 & 0.042$^{a}$ & 0.065 & 0.59$^{ab}$ & 0.54$^{a}$ & \textbf{0.47}$^{a}$ \\
 & Trees-Met+Maps+Emb & 0.044$^{a}$ & 0.043$^{a}$ & \textbf{0.039}$^{a}$ & 0.042 & \textbf{0.041}$^{ab}$ & 0.054$^{a}$ & \textbf{0.63}$^{a}$ & 0.56$^{a}$ & 0.46$^{a}$ \\
\addlinespace
OOT & Trees-Met & 0.053 & 0.050 & 0.051 & 0.042 & 0.042 & 0.051 & 0.57 & 0.54 & 0.44 \\
(362/316/262) & Trees-Met+Maps & \textbf{0.044}$^{a}$ & \textbf{0.040}$^{a}$ & 0.041$^{a}$ & 0.018$^{a}$ & \textbf{0.015}$^{a}$ & 0.014$^{a}$ & \textbf{0.66}$^{a}$ & 0.65$^{a}$ & 0.59$^{a}$ \\
 & Trees-Met+Emb & 0.045$^{a}$ & 0.041$^{a}$ & 0.041$^{a}$ & 0.018$^{a}$ & 0.015$^{a}$ & \textbf{0.014}$^{a}$ & 0.66$^{a}$ & 0.65$^{a}$ & 0.59$^{a}$ \\
 & Trees-Met+Maps+Emb & 0.045$^{a}$ & 0.041$^{a}$ & \textbf{0.041}$^{ab}$ & \textbf{0.018}$^{a}$ & 0.016$^{a}$ & 0.015$^{a}$ & 0.66$^{a}$ & \textbf{0.66}$^{a}$ & \textbf{0.60}$^{a}$ \\
\addlinespace
OOST & Trees-Met & 0.052 & 0.046 & 0.052 & 0.050 & 0.056 & 0.076 & 0.53 & 0.53 & 0.37 \\
(114/94/79) & Trees-Met+Maps & \textbf{0.048}$^{a}$ & \textbf{0.040}$^{a}$ & 0.040$^{a}$ & \textbf{0.042} & 0.044$^{a}$ & \textbf{0.049}$^{a}$ & \textbf{0.62}$^{a}$ & \textbf{0.64}$^{a}$ & \textbf{0.53}$^{a}$ \\
 & Trees-Met+Emb & 0.050$^{a}$ & 0.042$^{a}$ & 0.043$^{a}$ & 0.046 & \textbf{0.041} & 0.066 & 0.58$^{a}$ & 0.59$^{a}$ & 0.52$^{a}$ \\
 & Trees-Met+Maps+Emb & 0.048$^{ab}$ & 0.042$^{a}$ & \textbf{0.040}$^{a}$ & 0.047 & 0.042$^{a}$ & 0.055$^{a}$ & 0.59$^{a}$ & 0.61$^{a}$ & \textbf{0.53}$^{ab}$ \\
\bottomrule
\end{tabular}}
\end{table}
\begin{figure}[!htbp]\centering
\includegraphics[width=\linewidth,height=\figmaxh\textheight,keepaspectratio]{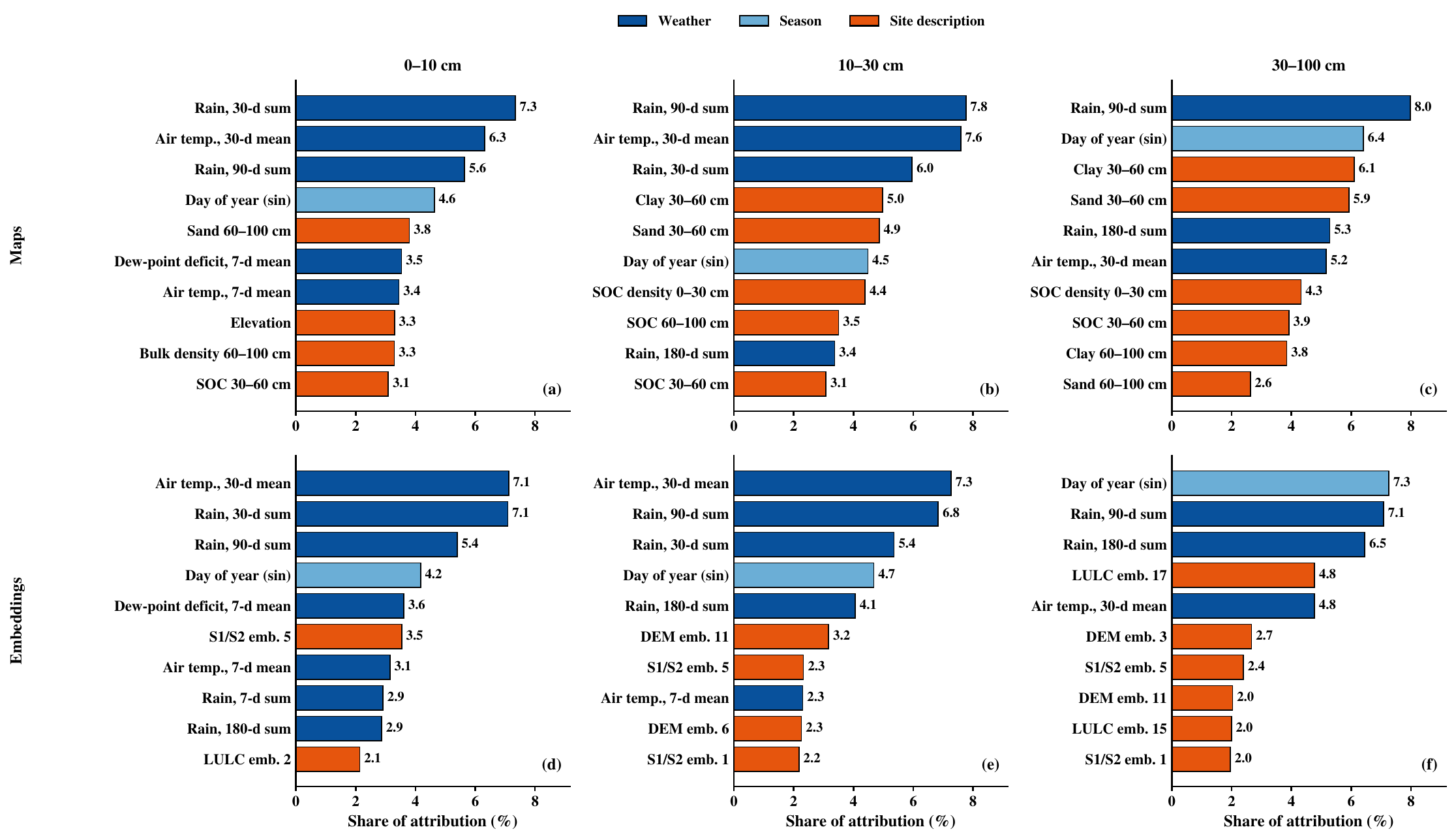}
\caption{Ten predictors with the largest share of the mean absolute TreeSHAP value in OOS for the
gradient-boosted regression trees with site maps (a--c) and with embeddings instead of site maps (d--f), at
0--10, 10--30 and 30--100\,cm. The colours distinguish weather predictors (ERA5-Land and its rolling sums and
means), season (day of year) and site description (soil, elevation, land cover or embeddings). Emb.\,$k$ denotes
the $k$-th principal component of the embeddings.\label{fig:s_shap_features}}\end{figure}

\FloatBarrier
\end{document}